\documentclass[10pt,a4paper]{article}
\usepackage[lmargin=.9in,rmargin=.9in,tmargin=1in,bmargin=1in]{geometry}

\usepackage{amsmath,amsthm,amssymb,comment,slashed,mathtools}
\usepackage[utf8]{inputenc}
\usepackage[T1]{fontenc}
\usepackage[english]{babel}
\usepackage{xcolor}
\usepackage{csquotes}
\usepackage[affil-it]{authblk}  
\usepackage{svg}

\usepackage[scr=rsfso]{mathalpha}
\usepackage{hyphenat}

\usepackage[protrusion=true]{microtype}
\UseMicrotypeSet[protrusion]{basicmath}

\usepackage{mathrsfs,dsfont}
\usepackage{enumitem}
\usepackage{upgreek}

\usepackage{tensor}

\usepackage{svg}
\usepackage{tikz-cd}
\usepackage{cancel}
\usepackage{graphicx}
\graphicspath{{images/}}

\usepackage{todonotes}

\newcommand{\R}{\mathbb{R}}

\usepackage{tikz}
\usetikzlibrary{calc,patterns}
\usepackage{float}

\usepackage[backend=biber,style=alphabetic,giveninits=true,doi=false,isbn=false,url=false,sorting=nyt,maxbibnames=99,maxalphanames=99,date=year]{biblatex}
\renewbibmacro{in:}{}
\usepackage{chngcntr}

\usepackage{varioref} 
\usepackage[%
bookmarks=true,
colorlinks=true,
linkcolor=black,
urlcolor=black,
citecolor=black,
plainpages=false,
pdfpagelabels,
final]{hyperref}
\usepackage[capitalise,nameinlink]{cleveref}

\numberwithin{equation}{section}

\theoremstyle{plain}
\newtheorem{thm}{Theorem}[section]
\newtheorem{prop}{Proposition}[section]
\newtheorem{lem}{Lemma}[section]

\newtheorem*{conj*}{Conjecture}

\theoremstyle{definition}
\newtheorem{defn}{Definition}[section]

\theoremstyle{remark}
\newtheorem{rk}{Remark}[section]
\crefname{thm}{Theorem}{Theorems} 
\crefname{defn}{Definition}{Definitions} 
\crefname{prop}{Proposition}{Propositions}
\crefname{lem}{Lemma}{Lemmas}
\crefname{cor}{Corollary}{Corollaries}
\crefname{conj}{Conjecture}{Conjectures}
\crefname{rk}{Remark}{Remarks}

\begin{document}

\title{Sharpness of the local mass-charge inequality \\ for extremal black hole formation}
\date{\today}

\author[1,2]{Christoph~Kehle\thanks{christoph.kehle@math.uzh.ch}}
\author[3]{Lucas~Melo de Oliveira\thanks{melo.lucas@columbia.edu}}
\affil[1]{\small University of Zurich, Institute of Mathematics,

Winterthurerstrasse 190, CH-8057 Zürich, Switzerland \vskip.1pc \
}
\affil[2]{\small  Massachusetts Institute of Technology, Department of Mathematics,

Building 2, 77 Massachusetts Avenue, Cambridge, MA 02139, United States of America \vskip.1pc \ 
}

 \affil[3]{\small  Columbia University, Department of Mathematics,
 
2990 Broadway, New York, NY 10027, United States of America \vskip.1pc \  
	}

\maketitle
\begin{abstract}
 
In this paper, we prove that for any Einstein--Maxwell--matter system satisfying a local mass-charge inequality, corresponding to $\mathfrak{m}^2 \geq \mathfrak{e}^2$ for massive charged dust, any solution arising in gravitational collapse from spherically symmetric data on $\R^3$ \emph{cannot} asymptotically settle down (in a strong sense) to an extremal Reissner--Nordström black hole. Within spherical symmetry, this generalizes a recent result of Reall \cite{R24}, who proved, using spinor methods, that extremal Reissner--Nordström \emph{cannot form in finite advanced time} if the matter satisfies the mass-charge inequality. Our proof is PDE-based and exploits the rigidity of a local extremality defect $\Delta\doteq \varpi - |Q|$, where $\varpi$ and $Q$ are respectively the (renormalized) Hawking mass and charge of symmetry spheres. 
Moreover, we prove the sharpness of the mass-charge inequality: for any $0<\mathfrak{m}^2<\mathfrak{e}^2$, we construct smooth, one-ended, asymptotically flat Cauchy data for the Einstein--Maxwell massive charged dust model whose maximal future development contains a black hole with an event horizon that becomes exactly extremal Reissner--Nordström at finite advanced times.
\end{abstract}

\clearpage
\setcounter{tocdepth}{2}
\tableofcontents
\clearpage
\section{Introduction}\label{section:introduction}
Extremal black holes are special solutions to the Einstein equations with the maximal spin or charge given their mass. According to black hole thermodynamics, extremal black holes have absolute zero temperature. In the recent work \cite{kehle_gravitational_2024,kehle_extremal_2024}, the first-named author and Unger showed that a subextremal black hole can become extremal in finite time, thereby disproving the third law of black hole mechanics \cite{BCH73,Israel86,Israel92}, see also \cite{Daf25} for an overview and discussion of these results and their implications. In particular, this shows that extremal black holes can arise dynamically in gravitational collapse from regular initial data on $\mathbb R^3$. This raises a natural question: \emph{Which properties of matter models determine whether the formation of extremal black holes is possible?} 

Using spinor techniques, Reall \cite{R24} showed, without assuming spherical symmetry, that supersymmetric black holes, in particular extremal Reissner--Nordström, \emph{cannot form in gravitational collapse in \underline{finite} advanced time} if the energy-momentum tensor $T$ satisfies the dominant energy condition and the charge current $J$ of the matter satisfies the local mass-charge inequality
\begin{equation}(J_\mu X^\mu)^2\leq - T_{\mu\nu}T^{\nu\lambda}X^\mu X_\lambda, \quad \label{eq:mass-charge-inequ-intro}  \text{ for every causal vector } X.\end{equation} 

The purpose of this paper is to extend Reall's result \cite{R24} in spherical symmetry to asymptotic extremal black hole formation, in a sense defined below, and to show that the local mass-charge inequality is sharp for massive charged dust.
We begin by presenting a \emph{PDE-based} alternative proof of the following theorem in \cite{R24}. 
\begin{thm}[Extremal black holes do not form in finite advanced time]
\label{thm:rough-main-1}
    	Let $(\mathcal{M},g,F)$ arise in gravitational collapse from smooth, spherically symmetric, one-ended asymptotically flat Cauchy data containing no antitrapped spheres, for an Einstein--Maxwell--matter system satisfying the dominant energy condition and the local mass-charge inequality \eqref{eq:mass-charge-inequ-intro}. Then no sphere of symmetry of $(\mathcal{M},g,F)$ is an extremal Reissner--Nordström horizon sphere. In particular, extremal Reissner--Nordström black holes do not form in finite advanced time.
\end{thm}
Moreover, the following local theorem (see  \cite{MR25}) holds:
\begin{thm}[Subextremal black holes do not become extremal in finite advanced time]\label{thm:rough-main-2}
    Let $(\mathcal{M},g,F)$ be a spherically symmetric Einstein--Maxwell--matter spacetime containing no antitrapped spheres, satisfying the dominant energy condition and the local mass-charge inequality \eqref{eq:mass-charge-inequ-intro}. Then subextremal Reissner--Nordström black holes do not become extremal in finite advanced time.
\end{thm}
 
An important hypothesis in \cref{thm:rough-main-1} is \emph{finite advanced time}, and the question of whether extremal Reissner--Nordström black holes can form asymptotically for matter models satisfying the mass-charge inequality has remained an open problem. 
In order to address this question, we will introduce the notions of weakly and strongly extremal black holes (see already \cref{defn:asymptotically-extremalRN} and also \cite[Section~3.6.6]{AKU26a}). We say that a spherically symmetric black hole spacetime is \emph{weakly extremal} if the asymptotic values of the horizon radius $r_{\mathcal H}$, charge $Q_{\mathcal H}$, and  renormalized Hawking mass $\varpi_{\mathcal H} $ satisfy
	\begin{equation}\label{eq:convergence-of-r-Q-M-intro} r_{\mathcal H} = |Q_{\mathcal H}|=   \varpi_{\mathcal H}. 
	\end{equation}
We say that the spacetime is \emph{strongly extremal} if, in addition to \eqref{eq:convergence-of-r-Q-M-intro}, the energy-momentum tensor $T$ of the matter field satisfies the gauge-invariant integrated decay condition
\begin{equation}\label{eq:integrability-intro}
    \int_{\mathcal H^+} \frac{r}{-\partial_u r} T(\partial_u, \partial_v) dv < \infty.
\end{equation}
We prove the following result regarding asymptotic extremal Reissner--Nordström black hole formation:
\begin{thm}[Extremal black holes do not form asymptotically]\label{thm:rough-main-3}
Let $(\mathcal{M},g,F)$ be as in \cref{thm:rough-main-1}. Then $(\mathcal{M},g,F)$ is not strongly extremal. 
\end{thm}
It remains an open problem whether there exist black holes arising from gravitational collapse for an Einstein--Maxwell--matter system satisfying \eqref{eq:mass-charge-inequ-intro} which are weakly but not strongly extremal.
In the case of a spherically symmetric massive charged Klein--Gordon field with parameters $\mathfrak m \geq |\mathfrak e|$, \cref{thm:rough-main-3} excludes the formation of extremal Reissner--Nordström whenever the decay rate of $\phi$ along the horizon satisfies 
\[ 
|\phi|\lesssim v^{-s}, \quad s>\frac 12
\]
in a time coordinate such that $-\Omega^2/\partial_ur \lesssim 1$. Indeed, in this case, 
\[ T_{uv} = \frac 14 \mathfrak m^2 \Omega^2 |\phi|^2, \quad\text{ and thus }\quad \frac{r T_{uv}}{-\partial_u r}  \lesssim v^{-2s} \in L^1\]
so that \eqref{eq:integrability-intro} is satisfied. In particular, if the scalar field decays according to the conjectured linear decay with $s\geq 5/6$ (see \cite{LMRT13} for the neutral case), then the black hole cannot be weakly extremal.

\begin{rk}For an interpretation of the integrated decay condition \eqref{eq:integrability-intro}, we note that the quantity 
\[ \kappa \doteq \frac 12 \Box_{g_\mathcal Q} r = \frac{1}{r^2} \left( \varpi - \frac{Q^2}{r}\right)  - \frac{ 2 r}{\Omega^2} T_{uv}\]
agrees with the usual surface gravity when evaluated on the event horizon of a Reissner--Nordström spacetime. If the horizon is weakly extremal, the first term tends to zero. The condition \eqref{eq:integrability-intro} ensures that the matter correction to $\kappa$ along the event horizon $\mathcal H$ is integrable with respect to the gauge-invariant measure $\frac{\Omega^2}{-\nu} dv$. The quantity $\kappa$ appears already in \cite{PI89}, and for an interpretation of $\kappa$ as a dynamical surface gravity in spherical symmetry we refer to \cite{Hayward98}. A related use of the integrability of $T_{uv}$ as in \eqref{eq:integrability-intro} also appears in \cite[Proposition 8.2]{DR16}. 
\end{rk}
Our final main result of this paper establishes the \emph{sharpness of the mass-charge inequality} for extremal black hole formation. In order to show this, we consider the spherically symmetric Einstein--Maxwell massive charged dust model \cite{Vickers1973,Ori90,ChoquetBruhat-Friedrich2006}, where the mass-charge inequality corresponds to the inequality $\mathfrak{m}^2\geq \mathfrak{e}^2$ for the parameters $\mathfrak{m}$ and $\mathfrak{e}$ that represent the mass and charge of the dust particles. \cref{thm:rough-main-1} asserts that extremal Reissner--Nordström black holes cannot form in gravitational collapse in finite time if $\mathfrak{m}^2\geq \mathfrak{e}^2$. (For related work on charged null dust, where $\mathfrak m =0$, we refer to \cite{Ori91} and the recent work \cite{Bick26}.)
With the following theorem, we show that the mass-charge inequality is sharp.
\begin{thm}[Sharpness of the mass-charge inequality for extremal black hole formation]
\label{thm:rough-main-4}
	Let $\mathfrak{m}>0$ and $\mathfrak{e}\neq 0$ violate the mass-charge inequality, i.e., $\mathfrak{m}^2<\mathfrak{e}^2$.  For any $M>0$, there exist smooth, spherically symmetric, one-ended asymptotically flat Cauchy data for Einstein--Maxwell massive charged dust with these parameters, containing no antitrapped spheres, whose maximal future development has a complete null infinity and an event horizon which is exactly extremal Reissner--Nordström with mass $M$ after finite advanced time.
\end{thm}
\begin{figure}[ht]
    \centering
    \def\svgwidth{0.8\linewidth}
    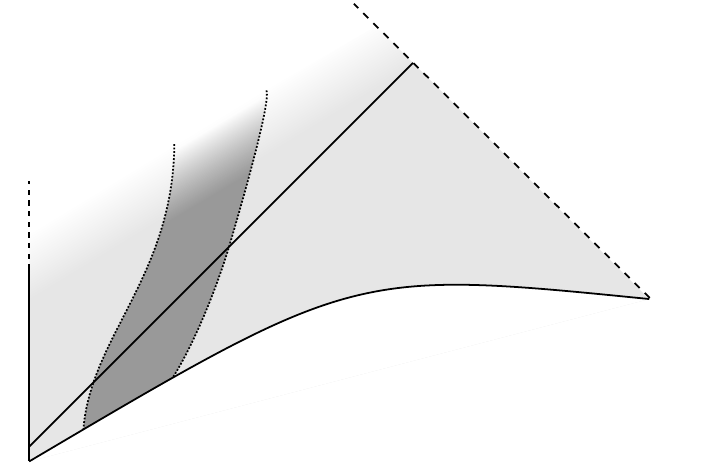
    \caption{Gravitational collapse to extremal Reissner--Nordström for massive charged dust with $0<\mathfrak{m}^2<\mathfrak{e}^2$. As the ratio $\tfrac{\mathfrak{m}^2}{\mathfrak{e}^2}$ approaches 1, the dust trajectories in our construction become more and more tangential to $\mathcal{H}^+$.}
    \end{figure}
The construction of one-ended Cauchy data for massive charged dust that leads to gravitational collapse to extremal Reissner--Nordström relies on a characteristic gluing argument based on \cite{kehle_gravitational_2024}, which builds on the work initiated by Aretakis, Czimek, and Rodnianski \cite{ACRa,ACRb,ACRc}.
We expect that \cref{thm:rough-main-4} can be further desingularized to Einstein--Maxwell--Vlasov, a model which avoids the well-known shell crossing singularities of dust \cite{Chr84,Smi26}.

It is interesting to compare \cref{thm:rough-main-4} to the recent work \cite{Lee26}, which shows that for the spherically symmetric Einstein--Maxwell--Klein--Gordon system, characteristic gluing from Minkowski space to an extremal Reissner--Nordström event horizon of mass $M$ is possible if and only if $(\mathfrak e^2 - \mathfrak m^2)M^2 > \frac 14$. For the massive charged dust in \cref{thm:rough-main-4}, there is no analogous restriction and $\mathfrak e^2 -\mathfrak m^2>0$ is sufficient, independently of the final mass $M$. 

The role of the matter model in extremal black hole formation has recently received much attention following  Reall's work, see \cite{MR25,S26,MRS26} and the numerical investigations \cite{GRS25,L26,MGM26,East26,MGLG26}. For considerations that also take quantum effects into account, we refer to the works \cite{G26,TW26,HP26b,HP26a,LR26}. In a related direction, Crump, Gadioux, Reall, and Santos \cite{CGRS26} have numerically constructed violations of the third law in vacuum gravity in five spacetime dimensions, and a construction in four spacetime dimensions is given in the recent manuscript \cite{C26}. For extremal black hole formation for a positive cosmological constant, we refer to \cite{TdM26}.

\subsection*{Overview of the proofs}
\paragraph{\cref{section:third-law}: Proofs of \cref{thm:rough-main-1,thm:rough-main-2,thm:rough-main-3}.}
For the finite advanced time argument of \cref{thm:rough-main-1,thm:rough-main-2}, we argue by contradiction. We suppose that a spherically symmetric spacelike hypersurface $\Sigma$, parametrized by $\Sigma= [\rho_0, \rho_1]$, exists for which $\rho_1$ corresponds to an extremal Reissner--Nordström horizon sphere with $r=Q=\varpi=M$, $T=0$, and for which $\rho_0$ is either a marginally trapped sphere or a regular center. This gives us that $\Delta\doteq\varpi-Q=0$ at $\rho_1$ and $\Delta\geq 0$ at $\rho_0$.
Assuming that the matter satisfies the local mass-charge inequality, we derive the propagation inequality
\begin{equation}\label{eq:spacelike-propagation-equation-intro}
    \partial_\rho\Delta\geq -\frac{rT_{uv}\partial_\rho r}{\lambda(-\nu)}\Delta,\qquad \lambda=\partial_vr>0, \nu=\partial_ur<0
\end{equation}
with which we conclude that $\Delta\geq 0$ on $[\rho_0,\rho_1]$.
Then, by studying the vanishing orders of $T_{uv}$, $T_{vv}$, and $\lambda$ at $\rho_1$, we conclude that $\tfrac{rT_{uv}\partial_\rho r}{\lambda(-\nu)}$ is bounded immediately to the left of $\rho_1$, and with similar considerations we show that $\lambda>0$ and $r<Q$ immediately to the left of $\rho_1$.
We set $\rho_\mathcal{A}\doteq\inf\{\rho\in[\rho_0,\rho_1):\lambda\vert_{(\rho,\rho_1)}>0\}$, and with the integrability of the coefficient in \eqref{eq:spacelike-propagation-equation-intro} we derive that $\Delta\equiv 0$ on $[\rho_\mathcal{A}, \rho_1]$, so by expanding $Q/r$ near $\rho_{\mathcal A}$, we conclude that $Q<r$ immediately to the right of $\rho_\mathcal{A}$.
We ultimately arrive at a contradiction by deriving from $\Delta|_{(\rho_\mathcal{A}, \rho_1)}\equiv 0$ and $\lambda|_{(\rho_\mathcal{A}, \rho_1)}>0$   that $\tfrac{Q}{r}-1$ does not change sign along $(\rho_\mathcal{A}, \rho_1)$.

In the above finite advanced time argument, the fact that $T$ vanishes at the extremal sphere $\rho_1$ makes the coefficient on the right-hand side of  \eqref{eq:spacelike-propagation-equation-intro} integrable, which is crucial for the argument. In the asymptotic case of \cref{thm:rough-main-3}, we replace the vanishing of $T$ at the extremal sphere with the integrability condition \eqref{eq:integrability-intro} along the event horizon. We also have to consider the case in which the event horizon emanates from a regular center and the case in which the event horizon intersects the initial data hypersurface.
Let us discuss the first case. Assuming that  $\varpi \to M$ and $Q\to M$ along the event horizon and that the matter satisfies the local mass-charge inequality, we will show that the extremality defect satisfies the following propagation inequality:
\begin{equation}
\label{eq:propagation-equation-intro}
\partial_v \Delta \geq - \frac{rT_{uv}}{-\nu} \Delta,\qquad  \nu = \partial_u r <0.\end{equation}
Thus, for $v\geq v_\ast$ we conclude  
\[ \Delta(v) \geq \Delta(v_\ast) \exp\left(- \int_{v_*}^v \frac{rT_{uv}}{-\nu} dv ' \right).\]
In particular, if the spacetime has a regular center, we show using \eqref{eq:propagation-equation-intro} that $\Delta \geq 0$ and hence, assuming $\Delta(v) \to 0$ along the horizon and the integrated decay condition \eqref{eq:integrability-intro}, we can conclude that $\Delta\equiv 0$ along the horizon. This establishes the first rigidity conclusion but does not yet prove the theorem since one still has to exclude the equality case $\varpi \equiv Q$ along the event horizon. To exclude this equality case, we use the rigidity identities associated with the propagation inequality to derive a further estimate for $1-Q/r$:
\begin{equation}\label{eq:intro-rigidity-estimate-2}
    \partial_v \left( 1- \frac{Q}{r}\right) \geq - \frac{r T_{uv}}{-\nu} \left( 1-\frac{Q}{r}\right).
\end{equation}
Since $r>Q$ near the center, we deduce from \eqref{eq:intro-rigidity-estimate-2} that $r>Q$ throughout the event horizon. Moreover, using once again the integrated decay condition \eqref{eq:integrability-intro}, integrating \eqref{eq:intro-rigidity-estimate-2} shows that $1-\frac{Q}{r}$ remains bounded away from zero, contradicting $r(v)\to M $ and $Q(v) \to M$.
In the second case when the event horizon intersects the initial data hypersurface, the spacelike propagation gives us that $\Delta \geq 0$. From that we can conclude that $\Delta \equiv 0$ along the event horizon and returning to the initial hypersurface, we obtain $1-Q/r> 0$ at the intersection. The same argument as above leads to a contradiction.
\bigskip

\paragraph{\cref{section:eRN-formation}: Proof of \cref{thm:rough-main-4}.}
Although we state the existence of \textit{Cauchy data} for massive charged dust that results in gravitational collapse to extremal Reissner--Nordström in finite advanced time, such Cauchy data are obtained implicitly from the construction of \textit{bifurcate characteristic initial data} for massive charged dust by means of a \emph{null gluing procedure} inspired by \cite{kehle_gravitational_2024}.
As in the setting of \cite{kehle_gravitational_2024}, we aim to glue a Minkowski light cone to an extremal Reissner--Nordström event horizon.
The gluing region shall be denoted by $C_{[0,1]}\doteq \{u=0\}\times [0,1]_v$ and the gluing procedure consists of constructing a set of functions $(\Omega^2, r,Q,k^u,\rho)$ along $C_{[0,1]}$ that interpolate between Minkowski data at $v=0$ and extremal Reissner--Nordström data at $v=1$, both in tangential and transversal directions, while guaranteeing that antitrapped surfaces do not form along $C_{[0,1]}$, i.e., $\partial_ur<0$.

Since the dust propagates along timelike curves, i.e.\ integral curves of $k$, we only need to ensure that the dust support is contained in the gluing region in order to guarantee---by Birkhoff's theorem---that the regions outside of the dust support are electro-vacuum. Note that this differs from the null gluing constructions in \cite{kehle_gravitational_2024}, where one additionally has to glue transverse derivatives of the scalar field. Indeed, this reflects the fact that the scalar field satisfies a wave equation while massive charged dust satisfies transport equations.
The quantities $(\Omega^2, r,Q,k^u,\rho)$ must satisfy null constraint equations along $C_{[0,1]}$, namely  Raychaudhuri's and Maxwell's equations, which in massive charged dust correspond to
\[\partial_v \left(\frac{\partial_vr}{\Omega^2} \right)=-\frac{1}{4}r\Omega^2\rho(k^u)^2, \qquad \partial_vQ=+\frac{1}{2}\mathfrak{e}r^2\Omega^2 \rho k^u.\]

We work in the gauge $\Omega^2\equiv 1$, so the free data consist of $\rho$ and $k^u$, and the fact that the null constraint equations have different scalings relative to the free data motivates the choice of an ansatz that allows us to treat the equations independently and with sufficient control.
Concretely, we introduce the ansatz
\[\rho=4\alpha\beta^2\psi,\qquad k^u=\beta^{-1},\]
where $\alpha$ and $\beta$ are positive scalars and $\psi$ is a nonnegative function normalized such that $\int_0^1\psi(v)dv=1$.
With such choices of a gauge and an ansatz, the Raychaudhuri and Maxwell equations reduce to
\begin{equation}\partial_v^2 r(v)=-\alpha\psi(v) r(v),\qquad \partial_vQ(v)=2\mathfrak{e}\alpha\beta\psi(v) r(v)^2.
\end{equation}
Minkowski parameters at $v=0$ amount to $r(0)>0$, $Q(0)=0$, and $\varpi(0)=0$, and extremal Reissner--Nordström parameters at $v=1$ amount to $r(1)=M$, $\partial_vr(1)=0$, $Q(1)=\textnormal{sgn}(\mathfrak{e})M$, and $\varpi(1)=M$.
We treat the requirements $r(1)=M$ and $\partial_vr(1)=0$ as initial data for the Raychaudhuri equation, so $r$ is uniquely determined along $C_{[0,1]}$ for every choice of $\alpha$ and $\psi$. Indeed, for $\alpha$ sufficiently small, namely $0<\alpha<1$, we have that $r(0)>0$ for every profile $\psi$ as above, and for every such choice of $\psi$ and $\alpha$, we set $\beta$ appropriately so as to achieve $Q(0)=0$ and $Q(1)=\textnormal{sgn}(\mathfrak{e})M$ without changes to $r$.

This scheme allows us to meet the boundary requirements for $r$ and $Q$, with freedom to choose $\psi$ and $\alpha$, with $\int_0^1\psi(v)dv=1$ and $0<\alpha<1$.
In order to guarantee that no antitrapped surfaces form along $C_{[0,1]}$, we shall select a particular profile $\psi\equiv 1$ for which $r$ and $Q$, determined by the procedure above, can be expressed explicitly.
Such explicit expressions allow us to analyze an identity for $\partial_u r$, where a dependence on $\mathfrak{m}^2/\mathfrak{e}^2$ plays a fundamental role. Provided that the mass-charge inequality is violated, that is, $\mathfrak{m}^2<\mathfrak{e}^2$, we are able to make $\sup_{C_{[0,1]}}\partial_ur$ arbitrarily negative by sending $\alpha\to 0^+$.
We then mollify $\psi\equiv 1$ to obtain a new profile that vanishes to infinite order at $v=0$ and $v=1$, that still meets $\partial_u r<0$ along $C_{[0,1]}$, and for which $r$ and $Q$, via the procedure above, meet all the desired boundary values, including $\varpi(0)=0$ and $\varpi(1)=M$, which concludes the construction of gluing data along $C_{[0,1]}$.

Finally, we impose extremal Reissner--Nordström data, automatically satisfying the corresponding null constraint equations, along an ingoing null hypersurface intersecting $C_{[0,1]}$ at $v=1$.
In principle, there are compatibility conditions that need to be satisfied to arbitrary orders at the bifurcation sphere coming from the forced Euler and divergence equations (see already \eqref{eq:euler-spherical-symmetry} and \eqref{eq:divergence-spherical-symmetry}), but those are automatically verified by making sure that $\rho$ vanishes to infinite order there.

Then, appealing to local existence results proved in the appendix for bifurcate characteristic initial data sets (\cref{prop:loc-ex-slab,prop:local-existence-small-rectangles}), we complete the proof of \cref{thm:rough-main-4}.

\bigskip

\paragraph{Appendix.} We establish general results for the spherically symmetric Einstein--Maxwell massive charged dust system.
We prove local well-posedness for bifurcate characteristic initial data (cf. the work of Choquet-Bruhat and Friedrich \cite{ChoquetBruhat-Friedrich2006} on the local well-posedness for the Cauchy problem), and show that it satisfies an \emph{extension principle}.
In contrast to the generalized extension principles for the Einstein--massless scalar field \cite{Chr93}, Einstein--massive Vlasov \cite{DR16}, Einstein--Maxwell--charged Klein--Gordon \cite{Kom13}, and Einstein--Maxwell--Vlasov \cite{kehle_extremal_2024} systems, additional assumptions on the dust are necessary to rule out shell-crossing singularities.
The results leading to local well-posedness are precise analogues of those proved in \cite{kehle_extremal_2024} for Einstein--Maxwell--Vlasov.

\subsection*{Acknowledgments} 
The authors thank Mihalis Dafermos, Lili Fehertoi-Nagy,  Elena Giorgi, Peter Hintz, Harvey Reall, and Ryan Unger for many helpful conversations and suggestions. 
LMdO acknowledges support from the Dr.\ Max Husmann-Stiftung and the Vontobel-Stiftung. This work was supported by the European Research Council (ERC) under the European Union's Horizon Europe programme (ERC Starting Grant CIBHS, Grant Agreement No. 101301990). Views and opinions expressed are however those of the authors only and do not necessarily reflect those of the European Union or the European Research Council Executive Agency. Neither the European Union nor the granting authority can be held responsible for them.

\subsection*{AI disclosure}
AI tools (ChatGPT and Claude) were used to proofread earlier versions of this paper. All mathematical content was developed by the authors, mostly in 2024 at ETH Zürich. The manuscript and the figures were written and created by the authors. 

\section{Spherically symmetric Einstein--Maxwell systems}\label{section:setup}
In this section, we introduce the general class of Einstein--Maxwell spacetimes under spherical symmetry and the subclass of Einstein--Maxwell massive charged dust spacetimes.
\subsection{Geometry and field equations}

\begin{defn}[Spherically symmetric spacetimes] 
  Let $(\mathcal{M},g)$ be a smooth, connected, time-oriented, four-dimensional Lorentzian manifold.
  We say that $(\mathcal{M},g)$ is \emph{spherically symmetric} with a (possibly empty) center of symmetry $\Gamma\subset \mathcal{M}$ if $\mathcal{M}\setminus \Gamma$ is diffeomorphic to $\mathcal{Q}^\circ\times S^2$, where $S^2$ denotes the standard two-sphere in $\R^3$, and $g=g_\mathcal{Q}+r^2\gamma$, where $\gamma$ denotes the standard metric on $S^2$, and  $(\mathcal{Q},g_\mathcal{Q})$ is a $(1+1)$-Lorentzian manifold with (possibly empty) boundary $\Gamma$, $\mathcal{Q}=\mathcal{Q}^\circ \cup \Gamma$, and $r:\mathcal{Q}\to [0,\infty)$ can be interpreted as the area radius of the orbits of the isometric action of $SO(3)$ on $(\mathcal{M},g)$. We assume that $\Gamma$ is a regular timelike center fixed by the $SO(3)$ action, with $r=0$ on $\Gamma$ and $r>0$ on $\mathcal{Q}^\circ$.

We assume that $(\mathcal{Q}, g_{\mathcal{Q}})$ admits a global double null coordinate system $(u,v)$ such that the metric $g$ takes the form
\begin{equation*}
    g=-\Omega^2 dudv+r^2\gamma,
\end{equation*}
where $\Omega^2\doteq-2g_\mathcal{Q}(\partial_u,\partial_v)$ is positive and $\partial_u$, $\partial_v$ are future-directed.
We define 
\begin{align*}
    \lambda& \doteq \partial_v r,\\
    \nu& \doteq \partial_u r.
\end{align*}
Furthermore, we assume that on the center of symmetry $\Gamma$, the coordinates $u$ and $v$ are respectively ingoing and outgoing, i.e., $\partial_ur\vert_\Gamma<0$ and $\partial_vr\vert_\Gamma>0$.
The \emph{Hawking mass} $m:\mathcal{M}\to \R$ is defined by
\[m\doteq \frac{r}{2}(1-g(\nabla r,\nabla r)),\]
and can be viewed as a function on $\mathcal{Q}$ according to
\begin{equation}\label{eq:defn-hawking}
m=\frac{r}{2}\left(1+4\frac{\partial_ur\partial_vr}{\Omega^2} \right)\doteq \frac{r\mu}{2}.
\end{equation}

\end{defn}

In this paper, we work with spherically symmetric Einstein--Maxwell spacetimes, also known as charged spacetimes. 
\begin{defn}[Spherically symmetric charged spacetimes]\label{defn:Einstein--Maxwell}
A triple $(\mathcal{M}, g,F)$ is said to be a spherically symmetric Einstein--Maxwell (or charged) spacetime if $(\mathcal{M},g)$ is spherically symmetric and solves the Einstein equation
\begin{equation*}
    \textnormal{Ric}(g)-\frac{1}{2}R(g)g=2\mathbf{T},
\end{equation*}
and $F$, representing the electromagnetic field, is a closed two-form taking the Coulomb form
\begin{equation*}
    F=-\frac{\Omega^2 Q}{2r^2}du\wedge dv,
\end{equation*}
where $Q:\mathcal{Q}\to 
\R$ denotes the electromagnetic charge enclosed in the sphere $S_{u,v}\subset \mathcal{M}$.
The full energy-momentum tensor 
$\mathbf{T}$ decomposes as
\begin{equation*}
    \mathbf{T}=T+T^\textnormal{EM},
\end{equation*}
where $T$ is the energy-momentum tensor of the underlying matter model and $T^\textnormal{EM}$ is the electromagnetic energy-momentum tensor. The latter is defined as
\begin{equation*}
    T^\textnormal{EM}_{\mu\nu}\doteq F_\mu^\alpha F_{\nu \alpha}-\frac{1}{4}g_{\mu \nu}F_{\alpha\beta}F^{\alpha\beta},
\end{equation*}
which, in spherical symmetry, is given by
\begin{equation*}
    T^{\textnormal{EM}}=\frac{\Omega^2 Q^2}{4r^4}(du \otimes dv+dv \otimes du)+ \frac{Q^2}{2r^4}\slashed{g},
\end{equation*}
where $\slashed{g}\doteq r^2\gamma$.
We define the \emph{renormalized Hawking mass}, denoted by $\varpi$, as 
\begin{equation}\label{eq:defn-varpi}
\varpi\doteq m+\frac{Q^2}{2r}.
\end{equation}
Smoothness at a regular center gives $m= O(r^3)$ and also $Q= O(r^3)$ and in particular $\varpi, Q\to 0$ as $r\to 0$. 
\end{defn}

In spherical symmetry, Einstein's equation reduces to wave equations for the geometry:
\begin{align*}
    \partial_u\partial_vr&=-\frac{\Omega^2}{2r^2}m+\frac{1}{4}r\Omega^4\mathbf{T}^{uv},\\
    \partial_u\partial_v\log \Omega^2&=\frac{\Omega^2m}{r^3}-\frac{1}{2}\Omega^4\mathbf{T}^{uv}-\Omega^2\mathbf{S},
\end{align*}
where \begin{equation*}\mathbf{S}\doteq \frac{1}{2}\slashed{g}^{AB}\mathbf{T}_{AB},
\end{equation*}
and Raychaudhuri's equations:
\begin{align}
    \partial_u \left(\frac{\partial_ur}{\Omega^2}\right)&=-\frac{1}{4}r\Omega^2\mathbf{T}^{vv},\\
    \partial_v\left(\frac{\partial_vr}{\Omega^2}\right)&=-\frac{1}{4}r\Omega^2\mathbf{T}^{uu}.
\end{align}
From Einstein's equation, we may derive the following equations for the Hawking mass:
\begin{align*}
    \partial_um&=\frac{1}{2}r^2\Omega^2(\mathbf{T}^{uv}\partial_ur-\mathbf{T}^{vv}\partial_vr),\\
    \partial_vm&=\frac{1}{2}r^2\Omega^2(\mathbf{T}^{uv}\partial_vr-\mathbf{T}^{uu}\partial_ur).
\end{align*}
Maxwell's equations are given in terms of the charge current $J_\nu$ by
\begin{equation}\label{eq:maxwell-current-sph-sym}
    \nabla^\mu F_{\nu\mu}=J_\nu, 
\end{equation}
which, in spherical symmetry, reduce to the following two equations:
\begin{align}
    \partial_uQ&=-\frac{1}{2}r^2\Omega^2J^v,\label{eq:maxwell-u-sph-sym}\\
    \partial_vQ&=+\frac{1}{2}r^2\Omega^2J^u\label{eq:maxwell-v-sph-sym}.
\end{align}
From Einstein's and Maxwell's equations, we can deduce the following equations for $\varpi$:
\begin{align*}
    \partial_u\varpi&=\frac{2r^2}{\Omega^2}(T_{uv}\partial_ur -T_{uu }\partial_vr)+rQJ_u,\\
    \partial_v\varpi&=\frac{2r^2}{\Omega^2}(T_{uv}\partial_vr-T_{vv}\partial_ur)-rQJ_v.
\end{align*}
For our discussion of extremal black hole formation, we define a local extremality defect:
\begin{equation}\label{eq:defn-Delta-pm}
    \Delta^\pm \doteq \varpi\pm Q.
\end{equation}
Moreover, $\Delta^\pm$ verifies the following propagation equations:
\begin{align}
    \partial_u \Delta^\pm = 2 r^2 \Omega^{-2} \left(T_{uv} \nu - T_{uu} \lambda \right) + r^2 \left(\frac{Q}{r} \pm 1 \right)J_u, \label{eq:Delta-propagation-equation-u}\\\partial_v \Delta^\pm = 2 r^2 \Omega^{-2} \left(T_{uv} \lambda - T_{vv} \nu \right) - r^2 \left(\frac{Q}{r} \pm  1 \right)J_v. \label{eq:Delta-propagation-equation}
\end{align}

\subsection{Massive charged dust}
The Einstein--Maxwell massive charged dust model describes a spherically symmetric charged spacetime that idealizes matter as a pressureless fluid whose particles interact both gravitationally and electromagnetically.
The model comprises a charged spacetime $(\mathcal{M},g,F)$, a spherically symmetric, future-directed, timelike vector field $k$ that represents the momentum of the dust particles, and a scalar function $\rho:\mathcal{M}\to \R_{\geq 0}$ that represents the density of the dust matter.

In addition to Einstein's and Maxwell's equations, we require that the model satisfy a forced pressureless Euler (Lorentz force law) equation, that the dust current be divergence-free, and that the particles have electromagnetic charge $\mathfrak{e}\neq 0$ and mass $\mathfrak{m}> 0$.
The momentum $k$ can be expressed in double null coordinates as
\begin{equation*}
    k=k^u\partial_u+k^v\partial_v
\end{equation*}
and satisfies the massive constraint
\begin{equation*}
    g(k,k)=-\mathfrak{m}^2,
\end{equation*}
which yields the identity
\begin{equation}\label{eq:mass}
k^uk^v=\frac{\mathfrak m ^2}{\Omega^2}> 0.
\end{equation}
Moreover, since $k$ is timelike and future-directed, it follows that $k^u, k^v > 0$.
Note that the dust momentum $k$ is part of the matter variables only on $\mathrm{supp}\, \rho $. 
In massive charged dust, the charge current is given by 
\begin{equation*}
    J^\nu\doteq \mathfrak{e}\rho k^\nu.
\end{equation*}
The equations of the model are:
\begin{itemize}
    \item Einstein's equation:
\begin{equation*}
\textnormal{Ric}-\frac{1}{2}Rg=2(T^{\textnormal{EM}}+T^\textnormal{dust})=2\mathbf{T},
\end{equation*}
where 
$T^{\textnormal{dust}}_{\mu \nu}=\rho k_\mu k_\nu$ denotes the energy-momentum tensor of the dust matter.
Einstein's equation splits into wave equations for the geometry,
\begin{align}
    \partial_u \partial_v r&= -\frac{\Omega^2}{2r^2}m+\frac{1}{4}r\Omega^4\mathbf{T}^{uv}=-\frac{\Omega^2}{2r^2}\left( m -\frac{Q^2}{2r}\right)+ \frac{\mathfrak m^2}{4}r\Omega^2 \rho,\label{eq:partial_upartial_vr}\\
    \partial_u\partial_v \log \Omega^2&=\frac{\Omega^2m}{r^3}-\frac{1}{2}\Omega^4 \mathbf{T}^{uv}-\Omega^2 \mathbf{S}=\frac{\Omega^2}{r^3}\left(m-\frac{Q^2}{r}\right)    -\frac{\mathfrak m^2}{2}\Omega^2\rho ,\label{eq:partial_upartial_vOmega}
\end{align}
together with the Raychaudhuri equations,
\begin{align}
    \partial_u \left(\frac{\partial_u r}{\Omega^2} \right)&=-\frac{1}{4}r\Omega^2 \mathbf{T}^{vv}=-\frac{1}{4}r\Omega^2\rho (k^v)^2,\label{eq:ray-u}\\
    \partial_v \left(\frac{\partial_vr}{\Omega^2} \right)&=-\frac{1}{4}r\Omega^2 \mathbf{T}^{uu}=-\frac{1}{4}r\Omega^2\rho(k^u)^2\label{eq:ray-v}.
\end{align}

\item Maxwell's equations:
\begin{equation*}
    \nabla_\mu F^{\nu \mu}=\mathfrak e \rho k^\nu,
\end{equation*}
which reduce to
\begin{align}
    \partial_uQ&=-\frac{1}{2}\mathfrak{e}r^2\Omega^2\rho k^v,\label{eq:maxwell-u}\\
    \partial_vQ&=+\frac{1}{2}\mathfrak{e}r^2\Omega^2 \rho k^u\label{eq:maxwell-v}.
\end{align}

\item The forced Euler equation (Lorentz force law):
\begin{equation*}
    k^\mu \nabla_\mu k^\nu=\mathfrak eF^\nu_{\phantom{\nu}\alpha}k^\alpha,
\end{equation*}
which can be expressed as
\begin{equation} \label{eq:euler-spherical-symmetry}
k^v\partial_vk^u+k^u\partial_uk^u+(k^u)^2\partial_u \log\Omega^2=-\frac{\mathfrak e Q k^u}{r^2}.
\end{equation}
Observe that from \eqref{eq:mass}, this equation can be equivalently written as the following equation for $k^v$,
\begin{equation}\label{eq:euler-spherical-symmetry-kv}
k^u\partial_uk^v+k^v\partial_vk^v+(k^v)^2\partial_v \log\Omega^2=\frac{\mathfrak e Q k^v}{r^2}.
\end{equation}

    \item The divergence equation:
    \begin{equation*}
    \nabla_\mu (\rho k^\mu)=0,
\end{equation*}
which can be expressed as
\begin{equation}\label{eq:divergence-spherical-symmetry}
    \partial_u(\rho k^u)+\partial_v(\rho k^v)+\rho k^u\partial_u(\log(\Omega^2r^2))+\rho k^v\partial_v(\log(\Omega^2r^2))=0,
\end{equation}
    or more concisely as
    \begin{equation}\label{eq:divergence-sph-symmetry-equiv}
        \partial_u(\Omega^2 r^2\rho k^u)+\partial_v(\Omega^2r^2\rho k^v)=0.
    \end{equation}
\end{itemize}

In deriving the equations above, we used that $T^\textnormal{dust}$ does not have angular components in spherical symmetry to write
\begin{equation*}\mathbf{S}=\frac{1}{2}\slashed{g}^{AB}\mathbf{T}_{AB}=\frac{1}{2}\slashed{g}^{AB}T_{AB}^{\textnormal{EM}}=\frac{1}{2}\frac{Q^2}{2r^4}\slashed{g}^{AB}\slashed{g}_{AB}=\frac{Q^2}{2r^4},
\end{equation*}
and
\begin{equation*}
    (T^\textnormal{EM})^{uv}=(T^\textnormal{EM})^{vu}=\frac{Q^2}{\Omega^2r^4},\quad
    (T^\textnormal{EM})^{\theta\theta}=\frac{Q^2}{2r^6},\quad (T^\textnormal{EM})^{\phi\phi}=\frac{Q^2}{2r^6\sin^2\theta},
\end{equation*}
while the remaining components vanish.

The following equations for the Hawking mass and the renormalized Hawking mass follow from Einstein's and Maxwell's equations together with identity \eqref{eq:mass}:
\begin{align*}
    \partial_um&=\frac{\mathfrak{m}^2}{2}\rho r^2\partial_ur-\frac{r^2\Omega^2}{2}\rho (k^v)^2\partial_vr+\frac{Q^2}{2r^2}\partial_ur,\\
    \partial_vm&=\frac{\mathfrak{m}^2}{2}\rho r^2 \partial_vr-\frac{r^2\Omega^2}{2}\rho (k^u)^2\partial_ur+\frac{Q^2}{2r^2}\partial_vr,
\end{align*}
and
\begin{align*}
    \partial_u\varpi&=\frac{\mathfrak{m}^2}{2}\rho r^2\partial_ur-\frac{r^2\Omega^2}{2}\rho(k^v)^2\partial_vr-\frac{\mathfrak{e}}{2}\Omega^2rQ\rho k^v,\\
    \partial_v\varpi&=\frac{\mathfrak{m}^2}{2}\rho r^2\partial_vr -\frac{r^2\Omega^2}{2}\rho (k^u)^2\partial_ur+\frac{\mathfrak{e}}{2}\Omega^2rQ\rho k^u.
\end{align*}
Also, from the definition of the Hawking mass $m$ and equation \eqref{eq:partial_upartial_vr} for the geometry, we derive the following equation,
\begin{equation}\label{eq:partial(rpartial r)}
    \partial_u(r\partial_vr)=\partial_v(r\partial_ur)=\frac{\Omega^2}{4}\left(\frac{Q^2}{r^2}+r^2\rho\mathfrak{m}^2-1\right).
\end{equation}

\section{The third law under the local mass-charge inequality}\label{section:third-law}
  We now present an alternative proof under spherical symmetry to that of Reall \cite{R24} of the third law of black hole mechanics under the assumption of the same local mass-charge inequality, which goes back to \cite{GH82} and \cite{GHHP83}, and consists of a stronger version of the dominant energy condition. 
  \begin{defn}[Mass-charge inequality]\label{defn:mass-charge-ineq}
      Let $(\mathcal{M},g,F)$ be a spherically symmetric Einstein--Maxwell spacetime.
      We say that a matter model satisfies the local mass-charge inequality if the energy-momentum tensor $T$ satisfies the dominant energy condition and the current $J$ satisfies
      \begin{equation}\label{eq:mass-charge-ineq}
          (J_\mu X^\mu)^2\leq- T_{\mu\nu}T^{\nu\lambda}X^\mu X_\lambda
      \end{equation}
      for all causal vectors 
      $X$.
  \end{defn}
  
\begin{defn}[Weakly and strongly asymptotically extremal Reissner--Nordström black holes]\label{defn:asymptotically-extremalRN}
	We say that a spherically symmetric, asymptotically flat Einstein--Maxwell spacetime $(\mathcal{M}, g,F)$ is \textbf{weakly} asymptotically extremal Reissner--Nordström if there exists an event horizon $\mathcal{H}$ parametrized by $v\in [v_0,v_1)$ and $M>0$ such that
	\begin{equation}\label{eq:convergence-of-r-Q-M} \lim_{v\to v_1}r(v)=M, \quad \lim_{v\to v_1}|Q(v)|=M,\text{ and}\quad  \lim_{v\to v_1}\varpi(v)=M.
	\end{equation}    
    We say that $(\mathcal{M},g,F)$ is \textbf{strongly} asymptotically extremal Reissner--Nordström if, in addition to \eqref{eq:convergence-of-r-Q-M}, the following integrability condition holds:
       \begin{equation}\label{eq:integrability-assumption} \int_{\mathcal H^+} \frac{r}{-\nu} T(\partial_u, \partial_v) \, dv <\infty. \end{equation}
\end{defn}
\subsection{Propagation of the extremality defect}
  We consider a spherically symmetric Einstein--Maxwell system (\cref{defn:Einstein--Maxwell}) coupled with a matter model satisfying the local mass-charge inequality (\cref{defn:mass-charge-ineq}).
  Then, we have the following propagation equations for the renormalized Hawking mass and charge in double null coordinates:
  \begin{align*}
  \partial_v \varpi &= 2 r^2 \Omega^{-2} \left(T_{uv} \lambda - T_{vv} \nu \right) - r Q J_v ,\\
  \partial_u \varpi &= 2 r^2 \Omega^{-2} \left(T_{uv} \nu - T_{uu} \lambda \right) + r Q J_u,\\ 
  \partial_v Q &= -r^2 J_v,\\
  \partial_u Q & = +r^2 J_u.
  \end{align*}
  Introducing the variables
  \begin{equation*}
      \tau\doteq v+u,\quad \rho\doteq v-u,
  \end{equation*}
  we may compute the following propagation equations in spacelike coordinates
  \begin{align}
      \partial_\tau \varpi&=r^2\Omega^{-2}(T_{uv}(\lambda+\nu)-T_{uu}\lambda-T_{vv}\nu ) -rQJ_{\rho},\\
      \partial_\rho \varpi&=r^2\Omega^{-2}(T_{uv}(\lambda-\nu)+T_{uu}\lambda-T_{vv}\nu)-rQJ_\tau,\\
      \partial_\tau Q&=-r^2J_\rho,\\
      \partial_\rho Q&=-r^2J_\tau\label{eq:Maxwell-rho}.
  \end{align}
  Therefore, we have the following propagation equations for the local extremality defect $\Delta^\pm$ defined in \eqref{eq:defn-Delta-pm}:
  \begin{align}
      \partial_\tau\Delta^\pm&=r^2\Omega^{-2}(T_{uv}(\lambda+\nu)-T_{uu}\lambda-T_{vv}\nu )-r^2\left(\frac{Q}{r}\pm 1\right)J_\rho,\\
      \partial_\rho \Delta^\pm&=r^2\Omega^{-2}(T_{uv}(\lambda-\nu)+T_{uu}\lambda-T_{vv}\nu)-r^2\left(\frac{Q}{r}\pm 1\right)J_\tau\label{eq:partial_rho-Delta}.
  \end{align}

  \begin{prop}\label{prop:Delta-propagation}
      Consider a spherically symmetric Einstein--Maxwell system satisfying the local mass-charge inequality from  \cref{defn:mass-charge-ineq}. Then, the following inequalities hold:
\begin{align}\label{eq:Delta-horizon-ineq-1}
    \partial_v \Delta^\pm (u,v) &\geq -\frac{r T_{uv}}{-\nu} \,\Delta^\pm(u,v),  \text{ if } \nu(u,v) <0,\\ 
    \partial_u \Delta^\pm (u,v) &\leq \frac{r T_{uv}}{\lambda}\, \Delta^\pm(u,v),  \text{ if } \lambda(u,v) > 0.\label{eq:Delta-horizon-ineq-2}
\end{align}
Furthermore, if both $\lambda(u,v)> 0$ and $\nu(u,v)< 0$, the following inequality holds:
\begin{equation}\label{eq:Delta-horizon-ineq-rho}
    \partial_\rho \Delta^\pm\geq -\frac{rT_{uv}\partial_\rho r}{\lambda(-\nu)}\,\Delta^\pm.
\end{equation}
Moreover,
\begin{enumerate}[label=(\roman*)]
    \item If $\Delta^\pm(u,\cdot)\equiv 0$ and $\nu<0$, the following rigidity identities hold:
    \begin{equation}\label{eq:rigidity-v}
    \begin{split}
        -\nu T_{vv}&=\lambda T_{uv},\\
        J_v^2&=4\Omega^{-2}\frac{\lambda}{-\nu}T_{uv}^2.
    \end{split}
    \end{equation}
    \item If $\Delta^\pm(\cdot, v)\equiv 0$ and $\lambda> 0$, the following rigidity identities hold:
    \begin{equation*}
    \begin{split}
        \lambda T_{uu}&=-\nu T_{uv},\\
        J_u^2&=4\Omega^{-2}\frac{-\nu}{\lambda}T_{uv}^2.
    \end{split} 
    \end{equation*}
\end{enumerate}
  \end{prop}
  \begin{proof}
   In order to prove inequality \eqref{eq:Delta-horizon-ineq-1}, we use the mass-charge inequality \eqref{eq:mass-charge-ineq} with $X=\partial_v$ to obtain
  \begin{equation}\label{eq:J_v}
    J_v^2 \le 4 \Omega^{-2} T_{vv} T_{uv}.
  \end{equation}
  We now consider the second summand in \eqref{eq:Delta-propagation-equation}. Assuming that $\nu<0$, we estimate it using \eqref{eq:J_v} and Young's inequality to obtain 
  \begin{equation}\label{eq:J_v-ineq}
  \begin{split}
  r^2 \left| \frac{Q}{r}\pm 1 \right| |J_v| & \leq r^2 \left| \frac{Q}{r}\pm1 \right| 2 \sqrt{T_{vv} \Omega^{-2} T_{uv}}\\
& \leq -2 \nu \Omega^{-2} r^2 T_{vv} + \frac{1}{-2\nu} r^2 \left( \frac{Q}{r}\pm 1\right)^2 T_{uv}.
  \end{split}
  \end{equation}
  Plugging \eqref{eq:J_v-ineq} into \eqref{eq:Delta-propagation-equation}, we obtain
  \begin{align}
    \partial_v \Delta^\pm &=2 r^2 \Omega^{-2} \left(T_{uv} \lambda - T_{vv} \nu \right) - r^2 \left(\frac{Q}{r} \pm  1 \right)J_v \\
    \nonumber&\geq 2 r^2 \Omega^{-2} \left(T_{uv} \lambda - T_{vv} \nu \right) +2 \nu \Omega^{-2} r^2 T_{vv} - \frac{1}{-2\nu} r^2 \left( \frac{Q}{r}\pm 1\right)^2 T_{uv}\\
   & = 2 r^2 \Omega^{-2} T_{uv} \lambda  - \frac{1}{-2\nu} r^2 \left( \frac{Q}{r}\pm1\right)^2 T_{uv}.\label{eq:Delta-horizon-inequality}
  \end{align}
  Note that the following identity is satisfied in general for spherically symmetric Einstein--Maxwell spacetimes and follows from the definition of the renormalized Hawking mass:
  \begin{equation}\label{eq:(|Q|/r-1)-Delta}
  \left( \frac{Q}{r} \pm 1 \right)^2 = 1-\mu + \frac{2\Delta^\pm}{r} =  - 4 \Omega^{-2} \lambda \nu + \frac{2\Delta^\pm}{r} .
  \end{equation}
  Inserting \eqref{eq:(|Q|/r-1)-Delta} back into \eqref{eq:Delta-horizon-inequality}, we obtain
  \begin{equation}\label{eq:Delta-horizon-ineq-1-derivation}
      \partial_v\Delta^\pm\geq 2r^2\Omega^{-2}T_{uv}\lambda-\frac{1}{-2\nu}r^2\left(-4\Omega^{-2}\lambda\nu+\frac{2\Delta^\pm}{r}\right)T_{uv}=-\frac{r T_{uv}}{-\nu}\,\Delta^\pm,
  \end{equation}
  which concludes the derivation of \eqref{eq:Delta-horizon-ineq-1}.

  For the rigidity identities of \eqref{eq:rigidity-v}, if $\Delta^\pm(u,\cdot)\equiv 0$, the inequality in \eqref{eq:Delta-horizon-ineq-1-derivation} is in fact an equality. This implies that \eqref{eq:J_v} and \eqref{eq:J_v-ineq} are also equalities.
  From the rigidity of Young's inequality \eqref{eq:J_v-ineq}, we conclude that
  \begin{equation*}
      -\nu T_{vv}=\lambda T_{uv},\quad J_v^2=4\Omega^{-2}\frac{\lambda}{-\nu}T_{uv}^2.
  \end{equation*}
  
  We apply an analogous argument to derive \eqref{eq:Delta-horizon-ineq-2}.
  The mass-charge inequality with $X=\partial_u$ yields
  \begin{equation*}
      J_u^2\leq 4\Omega^{-2}T_{uu}T_{uv}.
  \end{equation*}
  Assuming that $\lambda>0$, by considering the propagation equation $\partial_u\Delta^\pm$ and repeating the argument with Young's inequality, we derive that
  \begin{align*}
      \partial_u\Delta^\pm&=2r^2\Omega^{-2}(T_{uv}\nu-T_{uu}\lambda)+r^2\left(\frac{Q}{r}\pm 1\right)J_u\\
      &\leq 2r^2\Omega^{-2}(T_{uv}\nu)+\frac{1}{2\lambda}r^2\left( \frac{Q}{r}\pm 1\right)^2T_{uv}\\
      &=2r^2\Omega^{-2}(T_{uv}\nu)+\frac{1}{2\lambda}r^2\left(- 4 \Omega^{-2} \lambda \nu + \frac{2\Delta^\pm}{r} \right)T_{uv}\\
      &=\frac{rT_{uv}}{\lambda}\,\Delta^\pm.
  \end{align*}
  As before, if $\Delta^\pm(\cdot, v)\equiv 0$, then
  \[\lambda T_{uu}=-\nu T_{uv},\quad J_u^2=4\Omega^{-2}\frac{-\nu}{\lambda}T_{uv}^2.\]
  
  By combining the inequalities above assuming $\lambda>0$ and $\nu<0$, we also obtain
  \begin{align}
      \partial_\rho\Delta^\pm&\geq r^2\Omega^{-2}T_{uv}(\lambda-\nu)-r^2\left(\frac{Q}{r}\pm 1\right)^2\frac{T_{uv}}{4}\left(\frac{1}{\lambda}-\frac{1}{\nu}\right)\\
      &=r^2\Omega^{-2}T_{uv}(\lambda-\nu)-r^2\left(- 4 \Omega^{-2} \lambda \nu + \frac{2\Delta^\pm}{r} \right)\frac{T_{uv}}{4}\left(\frac{1}{\lambda}-\frac{1}{\nu}\right)\label{eq:Delta-spacelike-ineq-1},
  \end{align}
  which ultimately yields
  \begin{equation}\label{eq:delta-monotonicity}
    \partial_\rho \Delta^\pm = \tfrac12(\partial_v - \partial_u)\Delta^\pm
      \ge \frac{r T_{uv}\Delta^\pm}{2}\left(\frac{1}{\nu} - \frac{1}{\lambda}\right)
      =- \frac{r T_{uv}(\lambda-\nu)}{2\lambda(-\nu)}\,\Delta^\pm
      = -\frac{r T_{uv}\,\partial_\rho r}{\lambda(-\nu)}\,\Delta^\pm.
  \end{equation}
\end{proof}
\subsection{Obstruction to extremality in finite advanced time}
\begin{thm}[Detailed version of \cref{thm:rough-main-1,thm:rough-main-2}]\label{thm:no-extremal-spacelike}
      Let $(\mathcal{M},g,F)$ be a spherically symmetric Einstein--Maxwell--matter system that satisfies the dominant energy condition and the local mass-charge inequality of \cref{defn:mass-charge-ineq}. Assume further that it contains no antitrapped spheres of symmetry, i.e., $\nu<0$ and that there exists a spacelike hypersurface $\Sigma$ parametrized by $\rho\in [\rho_0,\rho_1]$, where $\rho_1$ corresponds to an extremal horizon sphere in the sense that for some $M>0$
      \[   \lambda(\rho_1)=0,\quad r(\rho_1)=M,\quad Q(\rho_1)=\pm M,\quad \text{and}\quad \varpi(\rho_1)=M. \]
      Then, this hypersurface $\Sigma$ contains no marginally trapped spheres for $\rho \in [\rho_0, \rho_1)$ and cannot have a regular center at $\rho_0$.
  \end{thm}
  \begin{proof}
  We assume without loss of generality that $Q(\rho_1)=M$ and set  $\Delta=\Delta^-$.
  Indeed, if $Q(\rho_1)=-M$, we set $\Delta=\Delta^+$ and an analogous argument applies.
  We fix our double null gauge so that $\Sigma$ is given by $\tau=\mathrm{const}$, and hence, differentiation along $\Sigma$ is given by $\partial_\rho=\tfrac12(\partial_v-\partial_u)$.

  Assume, for a contradiction, that $\Sigma$ contains a marginally trapped sphere with $\rho<\rho_1$ or has a regular center at $\rho_0$. 
  In the first case, we consider a segment of $\Sigma$ from such a sphere to $\rho_1$ and denote its left endpoint again by $\rho_0$. Thus, either $\lambda(\rho_0)=0$ and $r(\rho_0)>0$, or $\rho_0$ is a regular center. In the first case, \eqref{eq:(|Q|/r-1)-Delta} gives that
  \[
      \Delta(\rho_0) = \frac{(r(\rho_0)-Q(\rho_0))^2}{2r(\rho_0)} \geq 0,
  \]
  while in the second case $\Delta(\rho_0)=0$.

  We will first show that $\Delta \geq 0$ on the interval $[\rho_0,\rho_1]$. If $\Delta$ were negative somewhere, consider a connected component of the set $\{\rho\in(\rho_0,\rho_1):\Delta(\rho)<0\}$. Using the equation \eqref{eq:(|Q|/r-1)-Delta} and the fact that $\nu<0$, we conclude that $\lambda>0$ on this component. Therefore, \eqref{eq:Delta-horizon-ineq-rho} implies that $\partial_\rho\Delta\geq 0$ there. Since $\Delta$ vanishes at the left endpoint of the component by continuity and $\Delta(\rho_0)\geq 0$, this gives a contradiction.

  Since $\Delta\geq 0$ on $[\rho_0,\rho_1]$ and $\Delta(\rho_1)=0$, we have that $\partial_\rho\Delta(\rho_1)\leq 0$. On the other hand, computing \eqref{eq:partial_rho-Delta} at $\rho_1$ gives
  \[
      0\geq\partial_\rho\Delta(\rho_1)=\left.r^2\Omega^{-2}(-\nu)(T_{vv}+T_{uv})\right|_{\rho_1}\geq 0.
  \]
  Thus, $T_{vv}(\rho_1)=T_{uv}(\rho_1)=0$. The local mass-charge inequality then also gives $J_u(\rho_1)=J_v(\rho_1)=0$, so Maxwell's equations and the propagation equation for $\varpi$ give
  \[  \partial_\rho Q(\rho_1)=\partial_\rho\varpi(\rho_1)=0. \]
  Since $T_{uv}$ and $T_{vv}$ are smooth and nonnegative in a spacetime neighborhood of $\rho_1$, their first derivatives vanish at $\rho_1$. Thus, we obtain the expansions
  \begin{equation}
      \label{eq:vanishing-of-T}
      T_{uv}(\rho)=O((\rho-\rho_1)^2),\quad T_{vv}(\rho)=O((\rho-\rho_1)^2) \quad \text{near }\rho_1.
    \end{equation}

  In order to determine the order of vanishing for $\lambda$ at $\rho_1$, we use Raychaudhuri's equation with the wave equation for $r$ to compute
  \[
      \partial_\rho\lambda=\frac{\lambda}{2}\partial_v\log\Omega^2+\frac{\Omega^2}{4r^2}\left(\varpi-\frac{Q^2}{r}\right)-\frac r2(T_{uv}+T_{vv}).
  \]
  At $\rho_1$, this gives $\partial_\rho\lambda(\rho_1)=0$. Differentiating once more and using the above identities, we obtain
  \[\partial_\rho^2\lambda(\rho_1)=\frac{\Omega^2(\rho_1)}{4M^2}\partial_\rho r(\rho_1)=\frac{\Omega^2(\rho_1)(-\nu(\rho_1))}{8M^2}>0.
  \]
Hence, we obtain
  \[  \lambda(\rho)=\frac{\Omega^2(\rho_1)(-\nu(\rho_1))}{16M^2}(\rho-\rho_1)^2+O((\rho-\rho_1)^3), \]
  so $\lambda>0$ immediately to the left of $\rho_1$, and in view of \eqref{eq:vanishing-of-T}, we have that
  \[ \frac{rT_{uv}\partial_\rho r}{\lambda(-\nu)}\] is bounded there. Also, $\partial_\rho Q(\rho_1)=0$ and $\partial_\rho r(\rho_1)=-\nu(\rho_1)/2>0$ imply that $r<Q$ immediately to the left of $\rho_1$.
  
  We now define
  \[\rho_\mathcal{A}\doteq\inf\{\rho\in[\rho_0,\rho_1):\lambda\vert_{(\rho,\rho_1)}>0\}.\]
  By continuity, either $\rho_\mathcal{A}$ corresponds to a marginally trapped sphere, or $\rho_\mathcal{A}=\rho_0$ is a regular center. For every $\bar\rho_0\in(\rho_\mathcal{A},\rho_1)$, the coefficient in \eqref{eq:Delta-horizon-ineq-rho} is integrable on $[\bar\rho_0,\rho_1)$. Hence,
  \begin{align*}
      \frac{d}{d\rho}\left[\exp\left(\int_{\bar\rho_0}^{\rho}\frac{rT_{uv}\partial_\rho r}{\lambda(-\nu)}d\bar \rho\right)\Delta(\rho)\right]&\geq 0,\\
      \lim_{\rho\to\rho_1}\exp\left(\int_{\bar\rho_0}^{\rho}\frac{rT_{uv}\partial_\rho r}{\lambda(-\nu)}d\bar\rho\right)\Delta(\rho)&=0.
  \end{align*}
  Since $\bar\rho_0$ is arbitrary, this gives $\Delta\leq 0$ on $(\rho_\mathcal{A},\rho_1)$. Together with the nonnegativity, we obtain that $\Delta\equiv 0$  on $[\rho_\mathcal A, \rho_1]$. 
  If $\rho_\mathcal{A}$ corresponds to a marginally trapped sphere, then $\Delta(\rho_\mathcal{A})=\lambda(\rho_\mathcal{A})=0$ yields that $Q=\varpi=r$ there and that $\Delta$ satisfies
\begin{equation*}
    \partial_\rho \Delta = \frac 12 (\partial_v - \partial_u)\Delta  = r^2 \Omega^{-2} (-\nu) (T_{vv} + T_{uv})=0  
\end{equation*}
at $\rho_\mathcal{A}$. Thus, $T_{vv}(\rho_\mathcal{A})=T_{uv}(\rho_\mathcal{A})=0$, and the mass-charge inequality gives $J_v(\rho_\mathcal{A})=J_u(\rho_\mathcal{A})=0$. Therefore, $\partial_\rho Q(\rho_\mathcal{A})=0$, whereas $\partial_\rho r(\rho_\mathcal{A})=-\tfrac{\nu(\rho_\mathcal{A})}{2}>0$, so $Q/r-1<0$ immediately to the right of $\rho_\mathcal{A}$. If instead $\rho_\mathcal{A}=\rho_0$ is a regular center, then $Q/r \to 0$ as $\rho \to \rho_0$, which gives the same sign near the left endpoint.

  On $(\rho_\mathcal{A},\rho_1)$, we have from \eqref{eq:(|Q|/r-1)-Delta} that
  \[\left(\frac Qr-1\right)^2=-4\Omega^{-2}\lambda\nu>0.\]
  In particular, $Q/r-1$ cannot change sign. This, however, contradicts $Q>r$ near $\rho_1$ and excludes a marginally trapped sphere with $\rho<\rho_1$ as well as a regular center at $\rho_0$.
  \end{proof}

\subsection{Obstruction to strong asymptotic extremality}

\begin{thm}[Detailed version of \cref{thm:rough-main-3}]\label{thm:no-extremal-horizon-formation}
    Let $(\mathcal M = \mathcal Q^+\times_r S^2, g_{\mu\nu}, \dots)$  denote the maximal future development of smooth spherically symmetric asymptotically flat initial data with one end for an Einstein--Maxwell--matter system containing no antitrapped spheres of symmetry, where $r: \mathcal Q^+ \to [0,\infty)$ is the area radius. If the Einstein--Maxwell--matter system satisfies the mass-charge inequality of \cref{defn:mass-charge-ineq}, then the spacetime $(\mathcal M = \mathcal Q^+\times_r S^2, g_{\mu\nu},\dots)$ \textbf{is not} a strongly asymptotically extremal Reissner--Nordström black hole in the sense of \cref{defn:asymptotically-extremalRN}.
\end{thm}

\begin{proof}
   We work on the event horizon $\mathcal H$, which is parametrized in double null coordinates $(u,v)$ by $\mathcal{H} = \{u=0\}\times[v_0,v_1)$ for some $v_0\in \mathbb R$ and $v_0 < v_1 \leq \infty$. Since the initial data are asymptotically flat and contain no antitrapped spheres, we have that $\nu <0$.
   As in the proof of \cref{thm:no-extremal-spacelike}, we assume $Q(v)\to M$ as $v\to v_1$ and consider $\Delta\doteq\Delta^-$. For the case in which $Q(v)\to -M$, we consider $\Delta\doteq\Delta^+$ and the same argument applies.

  {\scshape{Case 1:} $v_0$ corresponds to a regular center.}
If $v_0$ corresponds to the regular center, then $\Delta(v_0)=0$ and by re-expressing \eqref{eq:Delta-horizon-ineq-1} via an integrating factor as
\begin{equation*}
    \frac{d}{dv}\left(\exp \left(\int_{v_0}^v\frac{r}{-\nu}T_{uv}dv\right)\Delta(v)\right)\geq 0,
\end{equation*}
we readily derive that $\Delta(v)\geq 0$ for all $v \geq v_0$.
Therefore, $\exp\left(\int_{v_0}^v\frac{r}{-\nu}T_{uv}dv\right)\Delta(v)$ is non-decreasing and non-negative.
However, since $\Delta(v)\to 0$ as $v\to v_1$ and $\int_{v_0}^{v_1}\tfrac{rT_{uv}}{-\nu}dv<\infty$, we obtain that
\[  \exp\left(\int_{v_0}^v \frac{r T_{uv}}{-\nu} \, dv\right) \Delta(v)\leq 0.\]
Then, we conclude
\[ \Delta \equiv 0\quad \text{along }\mathcal{H}.\]

Define 
\[ v_{\mathcal A} \doteq \sup\{v\in [v_0,v_1): \lambda(v)>0\}\]
and note that  $v_{\mathcal A}> v_0$ since $v_0$ is a regular center by assumption.
If $v_\mathcal{A}<v_1$, then we conclude from Raychaudhuri's equation that $\lambda\equiv 0$ on $[v_\mathcal{A}, v_1)$, so $r(v_\mathcal{A})=M$.
Then, from the identity \eqref{eq:(|Q|/r-1)-Delta}
and the fact that both $\Delta$ and $\lambda$ vanish on $[v_\mathcal{A}, v_1)$, we see that $\varpi=Q=r$ everywhere on $[v_\mathcal{A}, v_1)$, so if $v_\mathcal{A}<v_1$, we would have an extremal horizon sphere at $v_\mathcal{A}$.
Thus, we may assume without loss of generality that $\lambda\vert_{[v_0,v_1)}>0$, i.e., there are no marginally trapped spheres.
Therefore, from equation \eqref{eq:(|Q|/r-1)-Delta} we conclude that $1-\frac{Q}{r}>0$ along $\mathcal{H}$ since $\frac{Q}{r}$ vanishes at the regular center.
Given that $\Delta\equiv 0$, from the rigidity case of inequality \eqref{eq:rigidity-v}, we have that
\[|J_v|=2T_{uv}\sqrt{\frac{\lambda}{-\nu\Omega^2}},\quad \lambda=\frac{\Omega^2}{-4\nu}\left( 1-\frac{Q}{r}\right)^2.\]
The former identity together with Maxwell's equation \eqref{eq:maxwell-v-sph-sym}  implies
\[|\partial_vQ|=2r^2T_{uv}\sqrt{\frac{\lambda}{-\nu\Omega^2}}.\]
Together with the latter rigidity identity for $\lambda$, this allows us to write
\begin{align*}
    \partial_v\left(1-\frac{Q}{r}\right)&=\frac{-r\partial_vQ+\lambda Q}{r^2}\geq \frac{-r|\partial_vQ|+\lambda Q}{r^2}\\
    &=\frac{- 2r^3T_{uv}\sqrt{\frac{\lambda}{-\nu \Omega^2}}+\lambda  Q}{r^2}\\
    &=-\frac{rT_{uv}}{-\nu}\left(1-\frac{Q}{r}\right)+\left(1-\frac{Q}{r}\right)^2\frac{\Omega^2Q}{-4\nu r^2}.
\end{align*}
Since $\Delta\equiv0$, we have that $Q=\varpi\geq 0$, so we may estimate
\begin{equation*}
    \partial_v \log \left(1-\frac{Q}{r}\right)\geq \left(1-\frac{Q}{r}\right)\frac{\Omega^2Q}{-4\nu r^2}-\frac{rT_{uv}}{-\nu }\geq -\frac{rT_{uv}}{-\nu}.
\end{equation*}
Integrating in the $v$-direction, using that $Q/r \to 0$ at the center, as well as using the integrated decay condition \eqref{eq:integrability-assumption}, we obtain
\[\lim_{v\to v_1} \log\left(1-\frac{Q(v)}{r(v)}\right)\geq  -\int_{v_0}^{v_1}\frac{rT_{uv}}{-\nu}dv>-\infty,\]
which contradicts the fact that $\tfrac{Q}{r}(v)\to 1$ as $v\to v_1$.

\bigskip

{\scshape{Case 2:} $v_0$ corresponds to the intersection with the initial data hypersurface.}
Consider a parametrization of the initial data hypersurface $\Sigma$ by $\rho_0\leq\rho\leq \rho_1$, and suppose that $\Sigma$ intersects $\mathcal{H}$ at $\rho_1$.
Moreover, let $\mathcal{H}$ be parametrized by $\mathcal{H}=\{u=0\}\times [v_0,v_1)$ as in the previous case and with $v_0$ corresponding to the intersection with $\Sigma$.
As in Case 1, we may assume that $\lambda\vert_{[v_0,v_1)}>0$, which, together with \eqref{eq:integrability-assumption}, implies that $\Delta\leq 0$ along $\mathcal{H}$. On the other hand, $\Delta(\rho_0)=0$ at the regular center. The same argument as in the proof of \cref{thm:no-extremal-spacelike} gives $\Delta\geq 0$ along $\Sigma$.
   
 Given that $\Delta\vert_\Sigma\geq 0$, we may argue as before to conclude that $\Delta\vert_\mathcal{H}\equiv 0$, since in particular $\Delta(v_0)\geq 0$.
  Together with equation \eqref{eq:(|Q|/r-1)-Delta} and the assumption that $\lambda\vert_{\mathcal{H}}>0$, we conclude that \emph{$1-\tfrac{Q}{r}$ does not change sign along $\mathcal{H}$}.
  
  We consider two cases to determine that $1-\tfrac{Q}{r}\vert_\mathcal{H}>0$.
  (i) If no marginally trapped spheres form along $\Sigma$, we conclude from \eqref{eq:(|Q|/r-1)-Delta}  that $1-\tfrac{Q}{r}$, which is positive at the regular center, remains positive throughout $\Sigma$ and $\mathcal{H}$.
  (ii) If marginally trapped spheres form along $\Sigma$, since $\lambda(\rho_1)>0$ we let $\rho_0<\rho_{\mathcal{A}_L}<\rho_1$ be the last marginally trapped sphere along $\Sigma$, i.e.,
  \[\rho_{\mathcal{A}_L}\doteq \inf \{\rho \in [\rho_0, \rho_1]: \lambda\vert_{[\rho, \rho_1]}>0\}\]
  so that $\lambda(\rho_{\mathcal{A}_L})=0$.
  Then, equation \eqref{eq:Delta-horizon-ineq-rho} of \cref{prop:Delta-propagation} yields that $\Delta\vert_{[\rho_{\mathcal{A}_L}, \rho_1]}\equiv 0$.
  Thus, $\partial_\rho\Delta(\rho_{\mathcal{A}_L})=0$ and $r(\rho_{\mathcal{A}_L})=Q(\rho_{\mathcal{A}_L})=\varpi(\rho_{\mathcal{A}_L})$.
  As in the proof of \cref{thm:no-extremal-spacelike}, $\partial_\rho Q(\rho_{\mathcal{A}_L})=0$ while $\partial_\rho r(\rho_{\mathcal{A}_L})=-\tfrac{\nu}{2}>0$, hence $1-\tfrac{Q}{r}\vert_{(\rho_{\mathcal{A}_L},\rho_1]}>0$ and, as a result,  $1-\frac{Q}{r}\vert_\mathcal{H}>0$, which leads to a contradiction as in Case 1.
\end{proof}

\section{Extremal black hole formation in Einstein--Maxwell massive charged dust for \texorpdfstring{$\mathfrak{m}^2<\mathfrak{e}^2$}{m2 < e2}}\label{section:eRN-formation}
In this section we prove that extremal Reissner--Nordström black holes arise in gravitational collapse in massive charged dust if the mass-charge inequality of \cref{defn:mass-charge-ineq} is violated, namely when $\mathfrak{m}^2<\mathfrak{e}^2$.
More precisely, we prove in \cref{thm:main-gluing} that whenever the mass-charge inequality does not hold, there exist gravitational collapse Cauchy initial data for massive charged dust whose development features a region that is isometric to extremal Reissner--Nordström.
The construction of such Cauchy initial data is done a posteriori through a characteristic gluing procedure.
In what follows, we introduce characteristic initial data for massive charged dust and the null constraints that they must satisfy, and subsequently we construct characteristic initial data for massive charged dust that lead to the formation of extremal Reissner--Nordström black holes.

\subsection{Characteristic initial data and local existence}
Let $U_0<U_1$ and $V_0<V_1$, and define the bifurcate hypersurface $\mathcal{C}(U_0,U_1,V_0,V_1)$ as follows,
\begin{align*}
    \mathcal{C}(U_0,U_1,V_0,V_1)&\doteq \{U_0\}\times [V_0,V_1]\cup [U_0,U_1]\times \{V_0\}.
\end{align*}
\begin{defn}[Characteristic initial data for massive charged dust]\label{defn:data}
    A 5-tuple of functions from $\mathcal{C}(U_0,U_1,V_0,V_1)$ to $\R$, denoted $(\mathring{\Omega}^2, \mathring{r}, \mathring{Q}, \mathring{k}^u, \mathring{\rho})$, is said to be an initial data set over $\mathcal{C}(U_0,U_1,V_0,V_1)$ for spherically symmetric massive charged dust with parameters $\mathfrak{m}> 0$ and $\mathfrak{e}\neq 0$ if 
    \begin{enumerate}[label=(\roman*)]
        \item The functions $(\mathring{\Omega}^2, \mathring{r}, \mathring{Q}, \mathring{k}^u, \mathring{\rho})$, seen as functions over $\R$, are smooth over $\{U_0\}\times [V_0,V_1]$ and $[U_0,U_1]\times \{V_0\}$; 
        \item Raychaudhuri's and Maxwell's equations are satisfied over $\mathcal{C}(U_0,U_1,V_0,V_1)$, that is, \eqref{eq:ray-u} and \eqref{eq:maxwell-u} are satisfied over $[U_0,U_1]\times \{V_0\}$ and \eqref{eq:ray-v} and \eqref{eq:maxwell-v} are satisfied over $\{U_0\}\times [V_0,V_1]$;
        \item The functions $(\mathring{\Omega}^2, \mathring{r}, \mathring{Q}, \mathring{k}^u, \mathring{\rho})$ agree at the corner $(U_0,V_0)$ and satisfy the compatibility requirements imposed by \eqref{eq:euler-spherical-symmetry} and \eqref{eq:divergence-spherical-symmetry} to all orders;
        \item $\mathring{k}^u$, $ \mathring{\Omega}^2$, and $\mathring{r}$ are positive, and $\mathring{\rho}$ is nonnegative over $\mathcal{C}(U_0,U_1,V_0,V_1)$.
    \end{enumerate} 
\end{defn}
\begin{rk}[Seed data]
    Once $\mathring{\Omega}^2$, $\mathring{\rho}$, and $\mathring{k}^u$ are prescribed along the null pieces $\{U_0\}\times [V_0,V_1]$ and $[U_0,U_1]\times \{V_0\}$, and $\mathring{r}$, $\partial_u\mathring{r}$, $\partial_v\mathring{r}$, and $\mathring{Q}$ are assigned at the corner $(U_0,V_0)$ so that the constraint (iii) of \cref{defn:data} is formally satisfied, the Raychaudhuri equations \eqref{eq:ray-u}, \eqref{eq:ray-v} as well as Maxwell's equations \eqref{eq:maxwell-u} and \eqref{eq:maxwell-v} uniquely determine $(\mathring{\Omega}^2, \mathring{r}, \mathring{Q}, \mathring{k}^u, \mathring{\rho})$ along $\mathcal{C}(U_0,U_1,V_0,V_1)$, which meets the requirements of \cref{defn:data}, but possibly violating $\mathring{r}>0$.
    We refer to such an assignment of $\mathring{\rho}$ and $\mathring{k}^u$ as \emph{seed data} for massive charged dust. If for such an assignment it holds that $\mathring{r}>0$, then it gives rise to characteristic initial data in the sense of \cref{defn:data}.
\end{rk}

The extremal black hole formation results we prove in the regime $\mathfrak{m}^2<\mathfrak{e}^2$ rely on the following local well-posedness result that allows one to extend bifurcate characteristic data for massive charged dust.
\begin{prop}[Local existence: characteristic slabs]\label{prop:loc-ex-slab}
    Given a smooth characteristic initial data set in the sense of \cref{defn:data} $(\mathring{\Omega}^2, \mathring{r}, \mathring{Q}, \mathring{k}^u,\mathring{\rho})$ over $\mathcal{C}(U_0,U_1,V_0,V_1)$ for spherically symmetric massive charged dust with particle mass and charge parameters respectively $\mathfrak{m}>0$ and $\mathfrak{e}\neq 0$, there exist $\epsilon_\textnormal{slab}>0$ and a unique smooth solution $(\Omega^2, r, Q,k^u, \rho)$ to the spherically symmetric massive charged dust system over
    \begin{equation*}
        \mathcal{R}\doteq \mathcal{R}(U_0, U_0+\epsilon_\textnormal{slab}, V_0,V_1)\cup \mathcal{R}(U_0,U_1,V_0,V_0+\epsilon_\textnormal{slab})
    \end{equation*}
    extending the initial data over $\mathcal{C}(U_0,U_1,V_0,V_1)$, that is,
    \begin{equation*}
        (\Omega^2, r, Q, k^u, \rho)\vert_\mathcal{C}=(\mathring{\Omega}^2, \mathring{r}, \mathring{Q}, \mathring{k}^u,\mathring{\rho}).
    \end{equation*}
\end{prop}
The proof of \cref{prop:loc-ex-slab} is presented in the appendix and is based on the proof of an analogous local well-posedness result for bifurcate characteristic initial data in spherically symmetric Einstein--Maxwell--Vlasov presented in \cite{kehle_extremal_2024}.
We follow the general outline of the argument in \cite{kehle_extremal_2024}, but multiple adaptations have to be made to translate the proof to the setting of massive charged dust.

The construction of gluing data interpolating between a sphere in Minkowski space and a sphere in an extremal Reissner--Nordström horizon lies at the core of the proof of \cref{thm:rough-main-4}.
Beyond the gluing region
\[C_{[0,1]}\doteq \{u=0\}\times [0,1]_v\subset C\doteq \{u=0\}\times [v_{\mathrm{center}}, \infty),\] we shall prescribe exact Minkowski and extremal Reissner--Nordström initial data which together with well-posedness results proved later in the paper will lead to the desired gravitational collapse result.

\subsection{Null constraints and gluing conditions}\label{subsection:formation-parameters}
By a reparametrization of the coordinates, we may work with the gauge assumption that $\Omega^2\vert_{C}\equiv 1$.
The first step in our program is to construct admissible gluing data on $C$ such that $C\cap\{v\leq 0\}$ corresponds to a Minkowski cone and $C\cap\{v\geq 1\}$ is an extremal Reissner--Nordström horizon.
Since we aim to construct exact Minkowski and extremal Reissner--Nordström data beyond $C_{[0,1]}$, we require that $\rho$ be supported on $C_{[0,1]}$, and for the behavior at $C\cap\{v=0\}$ and $C\cap \{v=1\}$ we impose for $M>0$:
\begin{equation*}
    Q(0,0)=0,\quad \varpi (0,0)=0, \quad r(0,0)>0,
\end{equation*}
and
\begin{equation*}
    Q(0,1)=\mathrm{sgn}(\mathfrak{e})M, \quad \varpi(0,1)=M, \quad r(0,1)=M,
\end{equation*}
and that the following trapping requirements are verified:
\begin{itemize}
    \item $\partial_vr\geq0$ on $\{0\}\times [0,1]$, $\partial_vr=0$ at $(0,1)$,
    \item $\partial_ur <0$ on $\{0\}\times [0,1]$.
\end{itemize}
The initial data must verify the following along $C$:
\begin{itemize}
\item Raychaudhuri's equation:
\begin{equation}\label{eq:raychaudhuri-gauge}
    \partial_v^2r=-\frac{1}{4}r\rho (k^u)^2,
\end{equation}
    \item Maxwell's equation:
    \begin{equation}\label{eq:maxwell-gauge}
        \partial_v Q=+\frac{1}{2}\mathfrak e\rho r^2k^u,
    \end{equation}
    \item The evolution equation for the renormalized Hawking mass:
\begin{equation}\label{eq:re-hawking}
    \partial_v\varpi=\frac{1}{2}r^2 \left(\rho \mathfrak m^2\partial_v r-\rho (k^u)^2\partial_u r\right)+\frac{1}{2}\mathfrak e r Q\rho k^u,
\end{equation}
    \item A support condition for $\rho$, seen as a function $\rho:C\to \R$:
    \[\textnormal{supp} (\rho)\subseteq C_{[0,1]}.\]
\end{itemize}
The following equation does not impose further constraints but is useful in establishing the requirement that $\partial_ur<0$.
From the definition of the Hawking mass, i.e., $\frac{2m}{r}-1=4\partial_ur\partial_vr$, and that of the renormalized Hawking mass, namely $m=\varpi-\frac{Q^2}{2r}$, we can derive the following expression for $\partial_ur$:
\begin{equation}\label{eq:partial_ur}
    \partial_ur\partial_vr=-\frac{1}{4}\left(1-\frac{2\varpi}{r}+\frac{Q^2}{r^2}\right).
\end{equation}

\subsection{Construction of gluing initial data}
We consider the null constraint equations along $C$, so that all related functions are seen as functions of $v$. The free data in this particular setting correspond to functions $\rho$ and $k^u$. 
In order to construct such functions,
we introduce scalars $\alpha,\ \beta> 0$ 
and let $\rho$ and $k^u$ be given by
\begin{equation}\label{ansatz}
    \begin{cases}
        \rho(v)=4\alpha\beta^2\psi(v)\\
        k^u(v)=\frac{1}{\beta}
    \end{cases},
\end{equation}
where $\psi\geq0$ and 
\[\int_0^1\psi dv=1.\]
Below we present general construction results for $\psi\in C^\infty(C_{[0,1]})$, though later we work only with profiles $\psi$ that vanish to infinite order at the endpoints $v=0,1$ whose extensions by zero belong to $C^\infty(C)$ and are supported on $C_{[0,1]}$.

In what follows, we demonstrate a procedure to construct $\alpha$, $\beta$, and $\psi$ so that the conditions discussed in \cref{subsection:formation-parameters} are met for defining parameters $M,\mathfrak{m},\mathfrak{e}$ satisfying $0<\mathfrak{m}^2<\mathfrak{e}^2$.
\begin{prop}\label{prop:solve-r}
    Consider the null constraint equations along $C$ in the gauge $\Omega^2\vert_C\equiv 1$. Let $\rho$ and $k^u$ be given in terms of $\alpha,\beta,$ and $\psi$ as in \eqref{ansatz}.
    For every profile $\psi\in C^\infty(C_{[0,1]})$ with $\int_0^1\psi=1$ and $\psi\geq 0$, let $r_\alpha:C_{[0,1]}\to \R$ be the solution to the Raychaudhuri equation \eqref{eq:raychaudhuri-gauge} with the following initial data at $v=1$:
    \begin{equation*}
        r_\alpha (1)=M\quad \text{and }\partial_vr_\alpha(1)=0.
    \end{equation*}
    Then, the following statements hold:
    \begin{enumerate}[label=(\roman*)]
        \item $r_\alpha$ is invariant under the choice of $\beta$,
        \item $r_\alpha(0)>0$ for $0<\alpha<1$,
        \item $\partial_vr_\alpha(v)\geq 0$ and vanishes at $v=1$ for $0<\alpha<1$.
    \end{enumerate}
\end{prop}
\begin{proof}
    \textit{(i)}  By the ansatz \eqref{ansatz}, the Raychaudhuri equation \eqref{eq:raychaudhuri-gauge} simplifies to 
    \begin{equation}\label{eq:raychaudhuri-ansatz}
    \partial_v^2 r_\alpha(v)=-\alpha\psi(v) r_\alpha(v),
    \end{equation}
    which is indeed independent of $\beta$.
    
    \textit{(ii)} We argue as in \cite{kehle_gravitational_2024} by appealing to the monotonicity properties of the Raychaudhuri equation \eqref{eq:raychaudhuri-gauge}.
    Observe that since $\partial_vr_\alpha(1)=0$ and $r_\alpha(1)=M$, given the negativity of the right-hand side of \eqref{eq:raychaudhuri-gauge}, we have that $\partial_vr_\alpha(v)\geq 0$ and $r_\alpha(v)\leq M$ for $v\in[0,1]$.
    Moreover, by integrating \eqref{eq:raychaudhuri-ansatz} we obtain
    \begin{equation*}
        \partial_vr_\alpha(v)=\alpha \int_v^1\psi(s)r_\alpha(s)ds.
    \end{equation*}
    We now integrate $\partial_v r_\alpha$ to obtain 
    \begin{equation*}
        M-r_\alpha(0)=\alpha \int_0^1\int_v^1\psi(s)r_\alpha(s)ds dv \leq \alpha M\int_0^1\int_v^1\psi(s)ds dv\leq \alpha M.
    \end{equation*}
    Thus, $M-\alpha M\leq r_\alpha(0)\leq M$, which yields the result.
\end{proof}

\begin{prop}\label{prop:beta}
    Consider the null constraint equations along $C$ in the gauge $\Omega^2\vert_C\equiv 1$. Let $\psi\in C^\infty(C_{[0,1]})$ with $\int_0^1\psi(v)dv=1$ and $\psi\geq 0$, $1>\alpha>0$, and let $r$ be given by \cref{prop:solve-r}. Then, there exists a unique $\beta\in\R $ such that for $\rho$ and $k^u$ as in the ansatz \eqref{ansatz} the following holds:
    \begin{enumerate}[label=(\roman*)]
    \item $Q$ satisfies Maxwell's equation  \eqref{eq:maxwell-gauge},
    \item $Q(0)=0$ and $Q(1)=\mathrm{sgn}(\mathfrak{e})M$.
    \end{enumerate}
    \end{prop}
\begin{proof}
Along $C_{[0,1]}$, $Q$ must verify Maxwell's equation \eqref{eq:maxwell-gauge}, which in the ansatz \eqref{ansatz} reads
    \begin{equation*}
        \partial_vQ(v)=2\mathfrak{e}\alpha\beta r^2_\alpha (v) \psi(v).
    \end{equation*}
    By setting $Q(0)=0$, $Q$ can be determined along $C_{[0,1]}$ by integrating this equation.
    Hence,
    \begin{equation*}
        Q(1)=2\mathfrak{e}\alpha\beta\int_0^1r^2_\alpha (v)\psi(v)dv.
    \end{equation*}
    Therefore, for each $\psi\in C^\infty(C_{[0,1]})$, $\mathfrak{e}\neq 0$, and $\alpha>0$ verifying the conditions of \cref{prop:solve-r}, there is a unique $\beta$ such that $Q(0)=0$ and $Q(1)=\mathrm{sgn}(\mathfrak{e})M$, and it is given by
    \begin{equation}\label{eq:beta}
        \beta\doteq\frac{M}{2|\mathfrak{e}|\alpha\int_0^1r^2_\alpha (v)\psi(v)dv}.
    \end{equation}
\end{proof}
In summary, for every fixed $\psi\in C^\infty(C_{[0,1]})$ with $\int_0^1\psi(v)dv=1$, $\psi\geq 0$, and $1>\alpha>0$, there exists a function $r:[0,1]\to \R$ satisfying the Raychaudhuri equation as in \cref{prop:solve-r}, for which the following holds:
\begin{equation*}
    r(0)>0,\quad r(1)=M,\quad \partial_vr(1)=0.
\end{equation*}
Then, by making an appropriate choice of $\beta$, we have guaranteed that $Q$ verifies Maxwell's equation \eqref{eq:maxwell-gauge} and
\begin{equation*}
    Q(0)=0,\quad Q(1)=\mathrm{sgn}(\mathfrak{e})M.
\end{equation*}
Moreover, we still have freedom in choosing $\alpha>0$ as long as $\alpha<1$.

Provided that we set $m(0)=0$ and guarantee that $\partial_ur<0$ on $[0,1]$, the desired boundary values for the initial data are met.
Indeed, if $m(0)=0$, then $\varpi(0)=0$, since we already have that $Q(0)=0$.
If $\partial_ur<0$ on $[0,1]$, since $\partial_vr(1)=0$, it follows from the construction of $r$ and $Q$ that $r(1)=M$, $Q(1)=\mathrm{sgn}(\mathfrak{e})M$, $m(1)=M/2$, and $\varpi(1)=M$.
Therefore, we are left to appropriately choose $\alpha>0$ to guarantee the negativity of  $\partial_ur$ on $[0,1]$.

In order to do so, we introduce some useful identities and then meet the requirements with a \emph{rough profile} $\psi$ along $C$.
\begin{lem}\label{lem:identity-r-partial_u-r}
Consider the null constraint equations along $C$ in the gauge $\Omega^2\vert_C\equiv 1$. Let $\psi\in C^\infty(C_{[0,1]})$ with $\int_0^1\psi(v)dv=1$ and $\psi\geq 0$ as in \eqref{ansatz}.
For $1>\alpha>0$, $m(0)=0$, $r$ given by \cref{prop:solve-r}, and $\beta$ chosen as in \cref{prop:beta},
the following identity holds along $C_{[0,1]}$:
    \begin{equation*}
(r\partial_ur)(v)=-\frac{r(0)}{4\alpha}\frac{1}{\int_0^1r\psi}-\frac{v}{4}+
\frac{M^2}{4}\int_0^v\frac{\left(\int_0^sr^2\psi\right)^2}{r^2\left(\int_0^1r^2\psi\right)^2}ds+
\frac{M^2\mathfrak{m}^2}{4\mathfrak{e}^2\alpha}\frac{\int_0^vr^2\psi ds}{\left(\int_0^1r^2\psi\right)^2}.
\end{equation*}
Moreover, at $v=1$ the identity reads
\begin{equation}\label{eq:r(1)partial_ur(1)}
    (r\partial_ur)(1)=\frac{M^2\mathfrak{m}^2}{4\alpha\mathfrak{e}^2}\frac{1
    }{\int_0^1r^2\psi}-\frac{r(0)}{4\alpha}\frac{1}{\int_0^1r\psi}+\frac{M^2}{4}\int_0^1\frac{(\int_0^sr^2\psi)^2}{r^2(s)\left(\int_0^1r^2\psi\right)^2}ds-\frac{1}{4}.
\end{equation}
\end{lem}

\begin{proof}
    Note that under the gauge choice $\Omega^2\vert_C\equiv 1$, equation \eqref{eq:partial(rpartial r)} reads    \begin{equation}\label{eq:gauge-partial(rpartial r)}
    \partial_v(r\partial_ur)=-\frac{1}{4}+\frac{Q^2}{4r^2}
        +\frac{1}{4}r^2\rho\mathfrak m^2.
    \end{equation}
    Since  $m(0)=0$, it follows from the definition of the Hawking mass that
\begin{equation*}
\partial_ur(0)=-\frac{1}{4\partial_vr(0)}.
\end{equation*}
Then, by combining this identity with \eqref{eq:gauge-partial(rpartial r)},
    the following identity holds
    \begin{equation}\label{eq:rpartial_ur}
        (r\partial_ur)(v)=-\frac{r(0)}{4\partial_vr(0)}-\frac{v}{4}+\frac{1}{4}\int_0^v\frac{Q(s)^2}{r(s)^2}ds+\alpha \beta^2\mathfrak{m}^2\int_0^v
    r(s)^2\psi(s)ds.
    \end{equation}
We aim to write this quantity solely in terms of the free data in the ansatz and $r$, so we rewrite $\partial_vr(0)$ and $Q(v)$ as follows: 
    \begin{align*}
        &\partial_vr(0)=\alpha\int_0^1r(s)\psi(s)ds\\
        &Q(v)=\mathrm{sgn}(\mathfrak{e})M\frac{\int_0^vr^2(s)\psi(s)ds }{\int_0^1r^2(s)\psi(s)ds},
        \end{align*}
where the first identity follows from integrating the Raychaudhuri equation \eqref{eq:raychaudhuri-ansatz} and the second identity follows from integrating Maxwell's equation \eqref{eq:maxwell-gauge} and using the choice of $\beta$ made in \eqref{eq:beta}.
The lemma follows by employing these identities and the definition of $\beta$ to rewrite \eqref{eq:rpartial_ur}.

\end{proof}

\subsubsection*{Construction of rough gluing initial data}
\begin{prop}[Rough data]\label{prop:rough-data}
	Consider the null constraint equations along $C$ in the gauge $\Omega^2\vert_C\equiv 1$.
    For every $\mathfrak{m}>0$ and $\mathfrak{e}\neq 0$ such that $\mathfrak{m}^2< \mathfrak{e}^2$, $\alpha>0$ sufficiently small, and $\psi: C_{[0,1]}\to \R$ given by $\psi\equiv 1$, the initial data over $C_{[0,1]}$ constructed by \cref{prop:solve-r,prop:beta} verify the constraints outlined in \cref{subsection:formation-parameters}. We say that such data are rough since they do not extend smoothly to $C$ while being supported on $C_{[0,1]}$.
\end{prop}
With the rough profile $\psi$ as above, $r$ is given by a closed formula that allows us to directly analyze $\partial_ur$.
\begin{proof}
	Under the conditions of the statement, since \eqref{eq:raychaudhuri-ansatz} simplifies to the second-order ODE with constant coefficients
	\[\partial_v^2r(v)=-\alpha r(v),\]
	the solution $r:C_{[0,1]}\to \R$ to the Raychaudhuri equation \eqref{eq:raychaudhuri-ansatz} with initial data $\partial_vr(1)=0$ and $r(1)=M$ provided by \cref{prop:solve-r} can be expressed explicitly as
    \begin{equation}\label{eq:r-rough}
        r(v)=M\cos \left(\sqrt{\alpha}(1-v)\right).
    \end{equation}
    Therefore, $r\vert_{C_{[0,1]}}>0$ provided that $\alpha\in (0,\pi^2/4)$.
    Moreover, we have
\begin{align*}(r\partial_ur)(v)&=\frac{\mathfrak{m}^2}{\mathfrak{e}^2}
\frac{M^2}{4\alpha}\frac{\int_0^vr^2 }{\left(\int_0^1r^2 \right)^2}-\frac{r(0)}{4 \alpha}\frac{1}{\int_0^1r}+
\frac{M^2}{4}\int_0^v\frac{\left(\int_0^sr^2 \right)^2}{r^2(s)\left(\int_0^1r^2\right)^2}ds-\frac{v}{4}\\
&\leq \frac{\mathfrak{m}^2}{\mathfrak{e}^2}
\frac{M^2}{4\alpha}\frac{1}{\int_0^1r^2 }-\frac{r(0)}{4\alpha}\frac{1}{\int_0^1r}+
\frac{M^2}{4}\int_0^1\frac{\left(\int_0^sr^2 \right)^2}{r^2(s)\left(\int_0^1r^2\right)^2}ds-\frac{v}{4}\\
&=\frac{\mathfrak{m}^2}{\mathfrak{e}^2}\frac{1}{2\alpha+\sqrt{\alpha}\sin(2\sqrt{\alpha})}-\frac{1}{4\sqrt{\alpha}\tan\left(\sqrt{\alpha}\right)}+\frac{2-\frac{\sin(4\sqrt{\alpha})}{2\sqrt{\alpha}}}{4\left(2\sqrt{\alpha}+\sin(2\sqrt{\alpha}) \right)^2}-\frac{v}{4},
\end{align*}
where we used the particular choice of $\psi\equiv 1$
and the identity \eqref{eq:r-rough} for $r$ to obtain the previous line.

Then, provided that $\mathfrak{m}^2<\mathfrak{e}^2$, we have
\begin{equation}\label{eq:limit}
    \lim_{\alpha\to 0^+}\sup_{v\in [0,1]}r(v)\partial_ur(v)=-\infty.
\end{equation}
In fact, direct calculations yield \[\lim_{\alpha\to 0^+}\frac{2-\frac{\sin(4\sqrt{\alpha})}{2\sqrt{\alpha}}}{4(2\sqrt{\alpha}+\sin(2\sqrt{\alpha}))^2}=\frac{1}{12},\] and if $\mathfrak{m}^2<\mathfrak{e}^2$, we have
\begin{equation*}
    \lim_{\alpha\to 0^+}\frac{\mathfrak{m}^2}{\mathfrak{e}^2}\frac{1}{2\alpha+\sqrt{\alpha}\sin(2\sqrt{\alpha})}-\frac{1}{4\sqrt{\alpha}\tan \left(\sqrt{\alpha}\right)}=-\infty.
\end{equation*}
Therefore, by choosing $\alpha>0$ sufficiently small we have that $r$ is positive, and given \eqref{eq:limit} we conclude
\begin{equation*}
     \partial_ur(v)<0\quad \text{ for all } v\in [0,1].
\end{equation*}
\end{proof}

\subsubsection*{Construction of smooth gluing initial data}
In order to obtain smooth initial data, we simply smooth out the profile $\mathds{1}_{[0,1]}$, the extension by zero to $C$ of $\psi:C_{[0,1]}\to \R$ given by $\psi\equiv 1$, while maintaining its nonnegativity, its support on $\{(u,v)\in C:0\leq v\leq 1\}$, and its unit integral.
\begin{prop}\label{prop:smooth-data}
    For any $\mathfrak{m}> 0$ and $\mathfrak{e}\neq 0$ such that $\mathfrak{m}^2<\mathfrak{e}^2$, there exist smooth gluing initial data along $C$ for the spherically symmetric massive charged dust system such that the constraints outlined in \cref{subsection:formation-parameters} are satisfied.
\end{prop}
\begin{proof}
In order to create smooth data with the desired properties, let $\psi^\epsilon\in C_c^\infty(C)$ be an approximation of $\mathds{1}_{[0,1]}$ given by
\begin{equation}\label{eq:psi_epsilon}
    \psi^\epsilon(x)=
    \begin{cases}
        1&\epsilon\leq x\leq 1-\epsilon\\
        0&x\in\R\setminus (0,1)
    \end{cases},\quad 0\leq\psi^\epsilon\leq 2,\quad \text{and }\int_0^1\psi^\epsilon(v)dv=1,
\end{equation}
whose support belongs to $\{(u,v)\in C:0\leq v\leq 1\}$. For any $\alpha>0$, by the procedure we previously outlined with the ansatz \eqref{ansatz}, we define $r^\epsilon$ via  \cref{prop:solve-r} by solving the Raychaudhuri equation \eqref{eq:raychaudhuri-ansatz}.
Then, we set $\beta$ as in \cref{prop:beta} so that  $Q(0)=0$ and $Q(1)=\mathrm{sgn}(\mathfrak{e})M$.

Let $\alpha>0$ be sufficiently small so that \cref{prop:rough-data} applies.
Then, for sufficiently small $\epsilon>0$ we shall argue that $r^\epsilon$ and $r$ remain close to each other, where $r$ is provided by \cref{prop:rough-data}.
This will give that $r^\epsilon(0)>0$ for small $\epsilon>0$.
Then we will be left to verify that $\partial_ur^\epsilon(v)<0$ on $[0,1]$ for a sufficiently small $\epsilon$.

More precisely, we show that for any $\delta>0$ there exists $\epsilon>0$ such that $|r^\epsilon(v)-r(v)|\leq \delta$.
Indeed, let $\alpha>0$ be fixed such that $r(0)>0$ and consider the difference $d^\epsilon=r^\epsilon-r$. We note that $\partial_vd^\epsilon(1)=d^\epsilon(1)=0$ and
\begin{equation*}
\partial_v^2d^\epsilon (v)=-\alpha\psi^\epsilon(v)d^\epsilon(v)-\alpha r(v)(\psi^\epsilon(v)-\psi(v)).
\end{equation*}
By integrating and using Fubini, we may write 
\begin{equation*}
    |d^\epsilon|(v)\leq 2\epsilon \alpha M+\int^1_v  \alpha(s-v)\psi^\epsilon(s)|d^\epsilon|(s)ds,
\end{equation*}
\begin{equation*}
    |d^\epsilon|(v)\leq 2\epsilon \alpha M+\int^1_v 2\alpha|d^\epsilon|(s)ds.
\end{equation*}
Then, by a Grönwall-type inequality, we have
\begin{equation*}
    |d^\epsilon(v)|\leq 2\epsilon\alpha M\exp\left(\int_v^1 2\alpha ds\right),
\end{equation*}
which indeed implies the desired result.

Finally, let $\alpha>0$  be such that $r(0)>0$ and $\partial_ur(v)<0$ for every $v\in [0,1]$.
We prove that for any $\delta>0$ there exists $\epsilon>0$ such that
    \begin{equation*}
        |\partial_u r^\epsilon(v)-\partial_ur(v) |<\delta \quad \text{ for all } v\in [0,1].
    \end{equation*}
    Once this is established, since $\alpha$ can be chosen such that $\partial_ur<-C$ for $C>0$, making $\delta<C/2$ and setting $\epsilon=\epsilon(\delta)$ yields that $\partial_ur^\epsilon(v)<-C/2<0$ for every $v\in [0,1]$.

    For clarity, since $\alpha$ is fixed in this part of the argument we omit $\alpha$ from $r$ and $r^\epsilon$. 
    \begin{align*}
        |r^\epsilon\partial_ur^\epsilon-r\partial_ur|&=\Bigg|-\frac{r^\epsilon(0)}{4\alpha}\frac{1}{\int_0^1r^\epsilon\psi^\epsilon}+\frac{r(0)}{4\alpha}\frac{1}{\int_0^1r\psi}\\
        &+\frac{M^2}{4}\int_0^v\frac{\left(\int_0^s(r^\epsilon)^2\psi^\epsilon\right)^2}{(r^\epsilon)^2\left(\int_0^1(r^\epsilon)^2\psi^\epsilon \right)^2}-\frac{\left(\int_0^sr^2\psi\right)^2}{r^2\left(\int_0^1r^2\psi \right)^2}ds+\frac{M^2\mathfrak{m}^2}{4\mathfrak{e}^2\alpha}\left( \frac{\int_0^v(r^\epsilon)^2\psi^\epsilon ds}{\left( \int_0^1(r^\epsilon)^2\psi^\epsilon\right)^2}-\frac{\int_0^vr^2\psi ds}{\left( \int_0^1r^2\psi\right)^2}\right)\Bigg|\\
        &\leq \frac{1}{4\alpha}\left|\frac{r(0)}{\int_0^1r\psi}-\frac{r^\epsilon(0)}{\int_0^1r^\epsilon\psi^\epsilon} \right|+\frac{M^2}{4}\left| \int_0^v\frac{(\int_0^s(r^\epsilon)^2\psi^\epsilon)^2}{(r^\epsilon)^2\left(\int_0^1(r^\epsilon)^2\psi^\epsilon\right)^2}-\frac{(\int_0^sr^2\psi)^2}{r^2\left(\int_0^1r^2\psi\right)^2}ds\right|\\
        &+\frac{M^2\mathfrak{m}^2}{4\mathfrak{e}^2\alpha}\left| \frac{\int_0^v(r^\epsilon)^2\psi^\epsilon ds}{\left( \int_0^1(r^\epsilon)^2\psi^\epsilon\right)^2}-\frac{\int_0^vr^2\psi ds}{\left( \int_0^1r^2\psi\right)^2}\right|.
    \end{align*} 
We now show that the right-hand side of the previous inequality goes to zero as $\epsilon\to 0$.
The first term of the right-hand side equals    \[\frac{1}{4\alpha}\left| \frac{r(0)\int_0^1r^\epsilon\psi^\epsilon-r^\epsilon(0)\int_0^1r\psi}{\left(\int_0^1r^\epsilon\psi^\epsilon\right)\left(\int_0^1r\psi\right)}\right|.\]
Then, using the estimate $|r^\epsilon-r|\leq \delta$ and the defining properties of $\psi^\epsilon$ from \eqref{eq:psi_epsilon}, we can guarantee that the numerator of the fraction converges to zero as $\epsilon\to 0$:
\begin{align*}
    \left|r(0)\int_0^1r^\epsilon\psi^\epsilon-r^\epsilon(0)\int_0^1r\psi\right|&\leq \left|r(0)\int_0^1(r^\epsilon-r)\psi^\epsilon \right|+\left| r(0)\int_0^1r(\psi^\epsilon-\psi)\right|+\left|(r(0)-r^\epsilon(0))\int_0^1r\psi \right|\\
    &\leq M\delta \int_0^1\psi^\epsilon ds+4M^2\epsilon+\delta M\int_0^1\psi ds\\
    &=M\delta  +4M^2\epsilon+\delta M.
\end{align*}
With similar considerations we see that the denominator converges to $\left(\int_0^1r\psi\right)^2$ as $\epsilon\to 0$:
\begin{align*}
    \left|\int_0^1r^\epsilon\psi^\epsilon\int_0^1r\psi-\int_0^1r\psi\int_0^1r\psi\right|&\leq \left|\int_0^1r\psi \right|\left( \int_0^1 |r^\epsilon-r|\psi^\epsilon +r|\psi^\epsilon-\psi|\right)\\
    &\leq M\left(\delta+4M\epsilon \right).
\end{align*}
All in all, as $\epsilon\to 0$, we obtain
\begin{equation*}
    \frac{1}{4\alpha}\left|\frac{r(0)}{\int_0^1r\psi}-\frac{r^\epsilon(0)}{\int_0^1r^\epsilon\psi^\epsilon} \right|\to 0.
\end{equation*}
The remaining two terms can be handled analogously by introducing commutator terms, and applying the estimate $|r^\epsilon-r|<\delta$ for sufficiently small $\epsilon$, the boundedness of $r$, and the fact that $\psi^\epsilon$ approximates $\mathds{1}_{[0,1]}$ in the sense of \eqref{eq:psi_epsilon}.

We have thus shown that $|r^\epsilon(v)\partial_ur^\epsilon(v)-r(v)\partial_ur(v)|\to 0$ uniformly as $\epsilon\to 0$.
Moreover, given that $|r^\epsilon-r|<\delta(\epsilon)$ where $\lim_{\epsilon\to 0}\delta(\epsilon)=0$ and $\sup_{v\in[0,1]}|\partial_ur(v)|<\infty$, we may conclude that $|\partial_ur^\epsilon (v)-\partial_ur(v)|\to 0$ as $\epsilon\to 0$.
\end{proof}

\subsection{Formation of extremal Reissner--Nordström black holes}

\begin{thm}[Gravitational collapse to extremal Reissner--Nordström]\label{thm:main-gluing}
For every $M>0$, $\mathfrak{m}>0$, and $\mathfrak{e}\neq 0$ such that $\mathfrak{m}^2<\mathfrak{e}^2$, there exist spherically symmetric, one-ended Cauchy data for massive charged dust with mass and charge respectively $\mathfrak{m}$ and $\mathfrak{e}$ containing no antitrapped spheres, whose future development:
\begin{enumerate}[label=(\roman*)]
    \item Features a complete null infinity;
    \item Contains a region that at later advanced times is isometric to a portion of the domain of outer communication up to the event horizon of an extremal Reissner--Nordström solution with mass $M$;
    \item Contains a region that is isometric to Minkowski space at earlier advanced times;
    \item Does not contain antitrapped spheres.
\end{enumerate}
\end{thm}
\begin{proof}
    \begin{figure}[!htb]
    \centering
    \def\svgwidth{1\linewidth}
    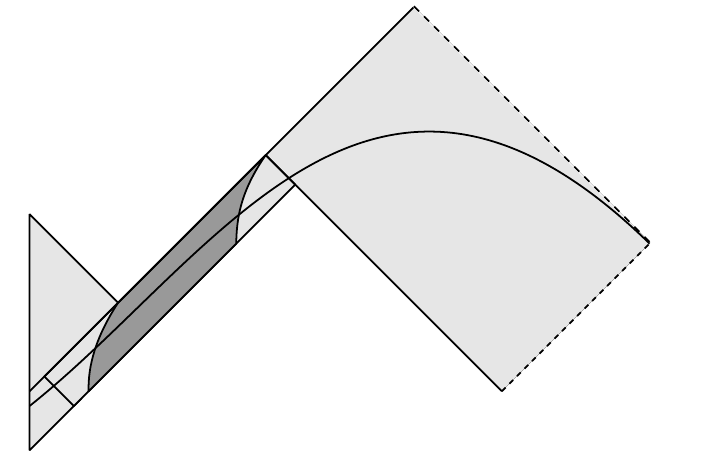
    \caption{Proof of \cref{thm:main-gluing}}
    \label{fig:gluing-scheme}
    \end{figure}
    We impose bifurcate characteristic initial data for massive charged dust in spherical symmetry. We choose the gauge $\Omega^2\vert_C\equiv 1$, and along $C_{[0,1]}=\{u=0\}\times [0,1]_v$ we assign the smooth gluing initial data constructed in \cref{prop:smooth-data}, in which we implicitly construct a profile $\psi$ and constants $\alpha$ and $\beta$, so that $\rho=4\alpha\beta^2 \psi$ and $k^u=\beta^{-1}$. Over the remainder of $C$ we set
    \begin{align*}
        \rho\vert_{C\backslash C_{[0,1]}}&\equiv 0\\
        k^u\vert_{C\backslash C_{[0,1]}}&\equiv \frac{1}{\beta}\\
        Q\vert_{C\cap \{v\leq 0\}}&\equiv 0.
    \end{align*}
 Note that $k^u$ only needs to be prescribed on the support of $\rho$, which is contained in $C_{[0,1]}$. 
    Let $\underline{C}$ be the ingoing cone $\underline{C}\doteq [-1, 0]_u\times \{v=1\}$,
    along which we prescribe extremal Reissner--Nordström data such that $\Omega^2(0,1)=1$, $r(0,1)=M$, $Q(0,1)=\mathrm{sgn}(\mathfrak{e})M$, $\partial_ur (0,1) = \nu_{\mathrm{glue}}$, and $\rho\vert_{\underline{C}}\equiv 0.$

It is crucial to observe that 
\[\rho(0,v)=0,\, m(0,v)=0,\text{ and } Q(0,v)=0,\quad \text{ for every } v\leq 0.\]
Then, we apply the local existence result for thin slabs, \cref{prop:loc-ex-slab}, with initial data over $\mathcal{C}\doteq \{u=0\}\times [-\delta,1]_v\cup [-1,0]_u\times \{v=1\}$ where $\delta>0$ is chosen relative to the initial data so that the (past) characteristic curves starting at $\mathcal{C}$ given by $\gamma'(t)=(k^u(\gamma(t)),k^v(\gamma(t)))$ do not reach $[-\epsilon_\textnormal{slab},0]_u\times \{v=-\delta\}$.

Hence, it follows that the leftmost shaded region of \cref{fig:gluing-scheme} is precisely Minkowski.
Similarly, the rightmost shaded region that lies in the causal future of the ingoing cone $\underline{C}$ is disjoint from the support of the dust, and since the data along $\underline{C}$ are those of an ingoing cone in extremal Reissner--Nordström, the solution extends to the entire shaded region and is isometric to the domain of outer communication of an extremal Reissner--Nordström solution.
We may find a spacelike hypersurface $\Sigma$ starting from the regular center, ending at $i^0$, and completely contained in our existence regions.
Finally, this spacelike hypersurface can be chosen so that it does not contain antitrapped spheres of symmetry: this is evidently true for the portions of $\Sigma$ lying in the Minkowski and extremal Reissner--Nordström exterior regions, and the portion within the local existence region can be chosen sufficiently close to $C_{[0,1]}$, where $\sup_{C_{[0,1]}}\nu<0$, to guarantee that $\nu<0$ along $\Sigma$.
\end{proof}

\subsection{Formation of subextremal Reissner--Nordström black holes}
The procedure carried out in the proof of \cref{thm:main-gluing} allows one to construct initial data for massive charged dust leading to the formation of subextremal Reissner--Nordström black holes as well.
More precisely, we may prove the following theorem:
\begin{thm}[Gravitational collapse to subextremal Reissner--Nordström]\label{thm:main-gluing-subextremal}
For every $M>0$, $\mathfrak{m}> 0$, $\mathfrak{e}\neq 0$, and $0< \theta<1$ such that $\theta^2\frac{\mathfrak{m}^2}{\mathfrak{e}^2}<1$, 
there exist spherically symmetric, one-ended Cauchy data for massive charged dust with mass and charge respectively $\mathfrak{m}> 0$ and $\mathfrak{e}\neq 0$ containing no antitrapped spheres, whose future development:
\begin{enumerate}[label=(\roman*)]
    \item Features a complete null infinity;
    \item Contains a region that is isometric to a subextremal Reissner--Nordström black hole with renormalized Hawking mass $\varpi =M$, area radius $r=\frac{2M}{1+\theta^2}$, and charge $Q=\textnormal{sgn}(\mathfrak{e})\frac{2M\theta}{1+\theta^2}$ at the event horizon at later advanced times;
    \item Contains a region that is isometric to Minkowski space at earlier advanced times;
    \item Does not contain antitrapped spheres.
\end{enumerate}
\end{thm}
\begin{proof}
    We consider the null constraint equations along $C$ in the gauge $\Omega^2\vert_C\equiv 1$.
    Working with the ansatz of \eqref{ansatz}, 
    \cref{prop:solve-r} can be adapted so that for $r_1>0$, $\mathfrak e Q_1 >0$, every $\psi\in C^\infty(C_{[0,1]})$, and sufficiently small $\alpha>0$, the solution $r:C_{[0,1]}\to \R$ to the Raychaudhuri equation \eqref{eq:raychaudhuri-ansatz} with initial data $r(1)=r_1>0$ and $\partial_vr(1)=0$ is such that $r(0)>0$.
    An appropriate choice of $\beta$ fixes $Q(0)=0$ and $Q(1)=Q_1$.
    Then, choose the ``rough'' profile $\psi\equiv 1$ over $C_{[0,1]}$, so that the associated solution $r$ is given explicitly by
    \begin{equation*}
        r(v)=r_1\cos \left( \sqrt{\alpha}(1-v)\right).
    \end{equation*}
    We derive as in \cref{lem:identity-r-partial_u-r},
    \begin{equation*}
        (r\partial_ur)(v)=\frac{\mathfrak{m}^2Q_1^2\int_0^vr^2(s)ds}{4\alpha\mathfrak{e}^2\left(\int_0^1r^2(s)ds\right)^2}-\frac{r(0)}{4\partial_vr(0)}-\frac{v}{4}+\frac{1}{4}\int_0^v\frac{Q_1^2\left(\int_0^{\tilde v}r^2(s)ds\right)^2}{r^2(\tilde v)\left(\int_0^1r^2(s)ds \right)^2}d\tilde v.
    \end{equation*}
    As in the extremal case, we can verify that the last two terms are bounded while the first two can be bounded explicitly by
    \begin{equation*}
        \frac{\mathfrak{m}^2Q_1^2}{\mathfrak{e}^2r_1^2}\frac{1}{2\alpha+\sqrt{\alpha}\sin(2\sqrt{\alpha})}-\frac{1}{4\sqrt{\alpha}\tan (\sqrt{\alpha})}.
    \end{equation*}
    Then, setting $\theta\doteq \frac{|Q_1|}{r_1}$, this quantity
    approaches $-\infty$ as $\alpha\to 0^+$ provided that $\theta^2\mathfrak{m}^2/\mathfrak{e}^2<1$.
    Therefore, we may mollify $\psi$ so that its extension by zero from $C_{[0,1]}$ to $C$ is a smooth profile over $C$ that verifies the null constraint equations.
    For $0< \theta<1$, the parameters at $v=1$ correspond precisely to those of an event horizon sphere in subextremal Reissner--Nordström, and with the help of the local existence results in the appendix we may complete the gravitational collapse picture.
\end{proof}

\appendix
\section{Appendix}
The main result in this appendix will be the proof of \cref{prop:loc-ex-slab}, i.e., local existence of smooth solutions to the spherically symmetric massive charged dust system in thin slabs.
The main steps in the proof will be the following:
\begin{itemize}
    \item Local existence in small rectangles;
    \item A priori estimates for solutions in larger rectangles;
    \item Existence in thin slabs based on a bootstrap argument.
\end{itemize}
\subsection{Local existence in small rectangles}
We consider the following system of equations for functions $\Omega^2, r,Q,k^u,$ and $\rho$, consisting of three PDEs that will be tackled via direct integration:
\begin{align}
     \partial_u \partial_v r&=-\frac{\Omega^2}{2r^2}\left( m -\frac{Q^2}{2r}\right)+ \frac{1}{4}r\Omega^2 \rho\mathfrak m^2;\label{eq:first}\\
     \partial_u \partial_v \log \Omega^2&=\frac{\Omega^2}{r^3}\left(m-\frac{Q^2}{r}\right)    -\frac{1}{2}\Omega^2\rho \mathfrak m^2; \label{eq:wave-Omega2} \\
      \partial_u Q&=-\frac{\Omega^2}{2}\mathfrak e r^2 \rho k^v;
\end{align}
and a pair of first-order quasilinear PDEs, namely the forced Euler and divergence equations, which are handled with characteristics:
\begin{align}
    &\frac{\mathfrak{m}^2}{\Omega^2k^u}\partial_vk^u+k^u\partial_uk^u+(k^u)^2\frac{\partial_u\Omega^2}{\Omega^2}+\frac{\mathfrak e Q k^u}{r^2}=0;\\
    &\partial_u(\rho k^u)+\partial_v(\rho k^v)+\rho k^u\left( \frac{\partial_u\Omega^2}{\Omega^2}+2\frac{\partial_ur}{r}\right)+\rho k^v\left(\frac{\partial_v\Omega^2}{\Omega^2}+2\frac{\partial_vr}{r}\right)=0\label{eq:last}.
\end{align}
The Euler equation will be seen as an equation for $k^u$ and the divergence equation will be interpreted as an equation for the energy density $\rho$.
Note that under the assumption of spherical symmetry, one has the identity \eqref{eq:mass}, which allows us to remove $k^v$ from the divergence equation to see it as an equation involving $k^u$. For clarity and conciseness, at times, we maintain $k^v$ in our expressions.

\begin{prop}[Local existence: small rectangles]\label{prop:local-existence-small-rectangles}
Given $B>0,\ C>0,\ \mathfrak{m}> 0,\ \mathfrak{e}\neq0$,
 there exists $\epsilon=\epsilon(B,C,\mathfrak{m}, \mathfrak{e})>0$ such that given characteristic initial data for massive charged dust, $(\mathring{\Omega}^2,\mathring{r},\mathring{Q},\mathring{k}^u,\mathring{\rho})$  in the sense of \cref{defn:data} over $\mathcal{C}(U_0,U_1,V_0,V_1)$ with $0<U_1-U_0<\epsilon$ and $0<V_1-V_0<\epsilon$ verifying
\begin{equation*}
    \|\mathring{\Omega}^2\|_{C^2(\mathcal{C})}+\|\mathring{r}\|_{C^2(\mathcal{C})}+\|\mathring{Q}\|_{C^1(\mathcal{C})}+\|\mathring{k}^u\|_{C^1(\mathcal{C})}+\|\mathring{\rho}\|_{C^0(\mathcal{C})}\leq B
\end{equation*}
and
\begin{equation*}
    \inf_{\mathcal{C}}\min \{\mathring{\Omega}^2,\mathring{r},\mathring{k}^u\}\geq C>0
\end{equation*}
there exists a unique smooth solution to the massive charged dust system in spherical symmetry over $\mathcal{R}(U_0,U_1,V_0,V_1)$ extending the initial data. 

Moreover, for every $k\in \mathbb{N}$, the norms
\begin{equation*}
\|\Omega^2\|_{C^k(\mathcal{R})},\|r\|_{C^k(\mathcal{R})},\|Q\|_{C^k(\mathcal{R})},\|k^u\|_{C^k(\mathcal{R})},\,\text{and }\|\rho\|_{C^k(\mathcal{R})}
\end{equation*}
are finite and controlled by the corresponding higher-order norms of the initial data over $\mathcal{C}$.
\end{prop}

\cref{prop:local-existence-small-rectangles} will be proved in this section via an iterative procedure:
we let $(r_0,\Omega_0^2, Q_0, k^u_0, \rho_0)$ be given as smooth functions satisfying the compatibility condition on initial data.

We then determine the functions in the $(n+1)$-th step iteratively as follows:
$r_{n+1},\Omega_{n+1}$, and $Q_{n+1}$ are the solutions to
\begin{align}
    \partial_u\partial_vr_{n+1}\label{eq:r-it}&=-\frac{\Omega^2_n}{2r_n^2}\left(m_n-\frac{Q_n^2}{2r_n}\right)+\frac{\mathfrak{m}^2}{4}r_n\Omega^2_n\rho_{n+1},\\
    \partial_u\partial_v\log\Omega^2_{n+1}&=\frac{\Omega^2_n}{r_n^3}\left(m_n-\frac{Q_n^2}{r_n}\right)-\frac{\mathfrak{m}^2}{2}\Omega^2_n\rho_{n+1},\\
    \partial_uQ_{n+1}&=-\frac{\Omega^2_n}{2}\mathfrak{e}r_n^2\rho_{n+1}k^v_n,\label{eq:Q-it}
\end{align}
where $m_n\doteq \frac{r_n}{2}\left(1+4\frac{\partial_ur_n\partial_vr_n}{\Omega^2_n}\right)$.
Furthermore, $k^u_{n+1}$ and $\rho_{n+1}$ will be the solutions to the following two first-order PDEs:
\begin{align}
    &k^u_n\partial_uk^u_{n+1}+\frac{\mathfrak{m}^2}{\Omega^2_nk^u_n}\partial_vk^u_{n+1}+(k^u_n)^2\partial_u \log\Omega^2_n+\frac{\mathfrak e Q_n k^u_n}{r^2_n}=0,\label{eq:iterative-Euler}\\
    &k_n^u\partial_u\rho_{n+1}+\frac{\mathfrak{m}^2}{\Omega_n^2k^u_n}\partial_v\rho_{n+1}+\rho_{n+1}\left(\partial_uk_n^u+\partial_v\left(\frac{\mathfrak{m}^2}{\Omega^2_nk^u_n}\right)+k_n^u\partial_u\log(\Omega^2_nr_n^2)+\frac{\mathfrak{m}^2}{\Omega_n^2k^u_n}\partial_v\log(\Omega^2_nr_n^2)\right)=0\label{eq:rho-it}.
\end{align}
Note that integral curves of the vector field
\begin{equation*}
    X_n=\begin{pmatrix}
        k_n^u\\
        \frac{\mathfrak{m}^2}{\Omega_n^2k_n^u}
    \end{pmatrix}
\end{equation*}
are the characteristic curves for both Euler and divergence equations.
\begin{prop}\label{prop:unif-bounds-appendix}
For any $B>0$, $C>0$, $\mathfrak{m}> 0$, $\mathfrak{e}\neq 0$, and any smooth initial data set $(\mathring{\Omega}^2, \mathring{r}, \mathring{Q},\mathring{\rho}, \mathring{k}^u)$ for the massive charged dust system in spherical symmetry in the sense of \cref{defn:data}  over $\mathcal{C}=\mathcal{C}(U_0,U_1,V_0,V_1)$ with $U_1-U_0\leq \epsilon$ and $V_1-V_0\leq \epsilon$ verifying
\begin{align}
\|\mathring{\Omega}^2\|_{C^2(\mathcal{C})}+\|\mathring{r}\|_{C^2(\mathcal{C})}+\|\mathring{Q}\|_{C^1(\mathcal{C})}+\|\mathring{k}^u\|_{C^1(\mathcal{C})}+\|\mathring{\rho}\|_{C^0(\mathcal{C})}&\leq B,\label{eq:local-ex-data-boundedness}\\
    \inf_{\mathcal{C}}\min \{\mathring{\Omega}^2,\mathring{r},\mathring{k}^u\}\geq 2C>0\label{eq:local-ex-ap-below},
\end{align}
for $0<\epsilon\leq 1$ sufficiently small depending on the constants $C,B,\mathfrak{m},\mathfrak{e}$,
there exist constants $\tilde C_k^\alpha$ and $C_k$ satisfying $0<\tilde C_k^\alpha<C_k<\tilde C_{k+1}^\alpha$ for each $k\in \mathbb{N}$ and $\alpha\in \{\Omega^2,r,Q,k^u,\rho\}$,  such that
 there exists a unique sequence $(\Omega^2_n, r_n, Q_n,\rho_n,k^u_n)_{n\in \mathbb{N}}$ of solutions to the iterative system \eqref{eq:r-it}--\eqref{eq:rho-it} over $\mathcal{R}=\mathcal{R}(U_0,U_1,V_0,V_1)$ satisfying the following uniform estimates for every $(u,v)\in \mathcal{R}$ and $k\in \mathbb{N}$:
\begin{align}
    \Omega^2_n(u,v), r_n(u,v), k^u_n(u,v)&\geq C>0\label{eq:inductive-first}\\
    |\partial^kr_n(u,v)|&\leq \tilde C_{k}^re^{C_{k}(u+v)}\label{eq:inductive-second}\\
    |\partial^k\Omega_n^2(u,v)|&\leq \tilde C_k^{\Omega^2} e^{C_k (u+v)}\label{eq:inductive-third}\\
    |\partial^kQ_n(u,v)|&\leq \tilde C_{k+1}^Qe^{C_{k+1}(u+v)}\label{eq:inductive-fourth}\\
    | \partial^kk^u_n(u,v)|&\leq \tilde C_{k+1}^{k^u}e^{C_{k+1}(u+v)}\label{eq:bootstrap-k}\\
    | \partial^k\rho_n|&\leq \tilde C_{k+2}^\rho e^{C_{k+2} (u+v)}.\label{eq:inductive-last}
\end{align}
\end{prop}
\begin{rk}\label{rem:integral curves}
    Let $X_n$ be the vector field
    \begin{equation*}
        X_n\doteq k^u_n\partial_u +\frac{\mathfrak{m}^2}{\Omega_n^2 k_n^u}\partial_v.
    \end{equation*}
    Then, if estimates \eqref{eq:inductive-first} and \eqref{eq:bootstrap-k} are satisfied for $k=0$, the maximal integral curves of $X_{n}$ are future-directed timelike curves connecting $\mathcal{C}(U_0,U_1,V_0,V_1)$ with the future boundary of $\mathcal{R}(U_0,U_1,V_0,V_1)$.
    In particular, such integral curves cover $\mathcal{R}$.
\end{rk}

\begin{proof}[Proof of \cref{prop:unif-bounds-appendix}] We assume without loss of generality that $U_0=V_0=0$ and argue by induction on $n$. 
First, we choose $(\Omega_0^2,r_0,Q_0,k_0^u)$ as smooth extensions of the initial data satisfying the equations to all orders at the corner. Moreover, we can ensure that the norms in \eqref{eq:local-ex-data-boundedness} (taken over $\mathcal R$ instead of $\mathcal C$) are bounded by a constant depending only on $B,C,\mathfrak m,\mathfrak e$. In addition, we can ensure that $\Omega_0^2,r_0,k_0^u\ge C$ on $\mathcal R$. All of this can be arranged by Borel's lemma.

After that, we define $\rho_0$ by the continuity equation such that the compatibility conditions are preserved by the iteration. We also make sure to choose constants so that  \eqref{eq:inductive-first}--\eqref{eq:inductive-last} hold for the zeroth iterate.
 
We will now continue to prove the estimates for $(\Omega_{n+1}^2,r_{n+1}, Q_{n+1}, \rho_{n+1},k^u_{n+1})$ assuming that  \eqref{eq:inductive-first}--\eqref{eq:inductive-last} hold for the iterates up to $n$.

We denote $\tilde C_k\doteq \max_{\alpha\in I}\tilde C_k^\alpha$, where $I=\{\Omega^2,r,Q,k^u,\rho\}$. We choose $\tilde C_j^\alpha$ and $C_j$ for $j\leq2$ in terms of $B,C,\mathfrak m,\mathfrak e$ and require $2\epsilon C_2\leq1$. For each $k\geq3$, we first choose $\tilde C_k^\alpha$ and then $C_k$, without decreasing $\epsilon$. In the estimates below, after the derivative substitutions and integrations by parts, derivatives of order $k$ of $r,\Omega^2$, order $k-1$ of $Q,k^u$, and order $k-2$ of $\rho$ enter linearly, with coefficients and remaining products controlled by the already chosen constants with indices less than $k$. For $k=2$, we use $e^{C_2(u+v)}\leq e$ (recall that $C_2 (u+v) \leq 2 C_2 \epsilon \leq 1$) to bound the additional factors. Thus, after increasing $C_k$ relative to the previously chosen constants, the constants multiplying $e^{C_k(u+v)}$ can be chosen independently of $C_k$ and $n$.

\paragraph{Upper bounds for $k^u$ and $\rho$ and their derivatives:}
To ease the notation, write
\begin{equation*}
    k^v_n(u,v)\doteq\frac{\mathfrak{m}^2}{\Omega_n^2(u,v)k_n^u(u,v)},\quad g_n(u,v)\doteq(k_n^u)^2\partial_u\log \Omega_n^2+ \frac{\mathfrak{e}Q_nk_n^u}{r_n^2},
\end{equation*}
so that \eqref{eq:iterative-Euler} can be written as
\begin{equation}\label{eq:iterative-Euler-n+1}
    k_{n}^u\partial_uk_{n+1}^u+k^v_{n}\partial_vk_{n+1}^u+g_n=0.
\end{equation}
Since $X_n$ is a smooth vector field throughout $\mathcal{R}$ and the iterative estimates \eqref{eq:inductive-first}--\eqref{eq:inductive-last} are satisfied, it follows that $\mathcal{R}$ is foliated by integral curves of $X_n$ with starting points on $\mathcal{C}$.
We let $k^u_{n+1}$ be the solution to \eqref{eq:iterative-Euler-n+1} with initial data over $\mathcal{C}$.

We claim that the constants $\{\tilde C_k,C_k\}_{k\in \mathbb{N}}$ can be tuned so that
\begin{equation*}
    |\partial^k k_{n+1}^u|(u,v)\leq \tilde C_{k+1} e^{C_{k+1}(u+v)}.
\end{equation*}
Let $\gamma:I\to \mathcal{R}$ be a characteristic curve of \eqref{eq:iterative-Euler-n+1} with $\gamma(0)\in \mathcal{C}$, i.e., an integral curve of $X_n$, along which one has
\begin{equation*}
    \frac{d}{ds}k_{n+1}^u(\gamma(s))=- g_n(\gamma(s)).
\end{equation*}
For every $s\in I$, since $k_n^u(\gamma(s)), k_n^v(\gamma(s))>0$, it follows that $u(\gamma(s))+v(\gamma(s))$ is monotonically increasing along $I$.
Hence, we may parametrize $\gamma$ by $\tau =u+v$ to obtain that along the reparametrized integral curve $\bar \gamma: I_\tau \to \mathcal{R}$, we have
\begin{equation}\label{eq:k^u_n+1}
\frac{d}{d\tau}k_{n+1}^u(\tau)=-\frac{g_n(\tau)}{k_{n}^u(\tau)+k_n^v(\tau)},
\end{equation}
where we write our quantities as functions of $\tau$ to mean composition with $\bar \gamma(\tau)$.

Working with $\tau=u(\bar\gamma(\tau))+v(\bar \gamma(\tau))$ allows us to easily apply our inductive bootstrap assumptions \eqref{eq:inductive-first}--\eqref{eq:inductive-last}.
Integrating \eqref{eq:k^u_n+1}, we obtain
\begin{equation*}
|k_{n+1}^u(\tau)|\leq |k_{n+1}^u(\tau_0)|+\int_{\tau_0}^\tau \frac{|g_n(t)|}{k_{n}^u(t)+k_n^v(t)}dt.
\end{equation*}
Hence, we have for $\tau$ such that $\bar\gamma(\tau)\in \mathcal{R}$
\begin{equation*}
     |k^u_{n+1}(\tau)|\leq B+ \epsilon C(C_1,C).
\end{equation*}
Therefore, for an appropriate choice of $\epsilon$, $\tilde C_1^{k^u} $, and $C_1$ that is independent of $n$ we obtain
\begin{equation*}
    |k_{n+1}^u(u,v)|\leq \tilde C_1^{k^u}e^{C_1(u+v)}.
\end{equation*}
For higher derivatives, we can write
\begin{align*}
    \frac{d}{dt}\left(\partial^\alpha k_{n+1}^u(\gamma(t))\right)&=-\partial^\alpha g_n(\gamma(t))-\sum_{\substack{\beta+\delta=\alpha\\    |\delta|\leq |\alpha|-1}} \tbinom{\alpha}{\beta} \left[ \partial^\beta k^u_n(\gamma(t))\partial_u\partial^\delta k_{n+1}^u(\gamma(t))+ \partial^\beta k_n^v(\gamma(t))\partial_v\partial^\delta k_{n+1}^u(\gamma(t))\right].
\end{align*}
Therefore, this gives rise to a system of ODEs. 
After passing to coordinates $\tau= \gamma^u(t)+\gamma^v(t)$, we can write
\begin{align*}
    \frac{d}{d\tau}\partial^\alpha k_{n+1}^u(\tau)=& \frac{1}{k^u_n(\tau)+k_n^v(\tau)}\Bigg(-\partial^\alpha g_n(\gamma(t)) \\ & -\sum_{\substack{\beta+\delta=\alpha\\    |\delta|\leq |\alpha|-1}} \tbinom{\alpha}{\beta} \left[ \partial^\beta k^u_n(\gamma(t))\partial_u\partial^\delta k_{n+1}^u(\gamma(t))+ \partial^\beta k_n^v(\gamma(t))\partial_v\partial^\delta k_{n+1}^u(\gamma(t))\right]\Bigg).
\end{align*}
Observe that for $|\alpha|=k$, the constants $\tilde C_{k+1}$ and $C_{k+1}$ can be chosen, independently of $n$, so that
\begin{equation*}
    \frac{|\partial^\alpha g_n(u,v)|}{|k_n^u(u,v)+k_n^v(u,v)|}\leq C(\tilde C_{k+1}^Q, \tilde C_{k+1}^{k^u}, \tilde C_{k+1}^{\Omega^2},C)e^{C_{k+1}(u+v)}.
\end{equation*}

We now prove the desired estimates for $k$-th order derivatives of $k_{n+1}^u$ by induction on $k$.
The zeroth-order estimate has already been established.
We assume that 
\[ |\partial^\lambda k^u_{n+1}(u,v)|\leq \tilde C_k^{k^u}e^{C_k(u+v)},\quad |\lambda|\leq k-1.\]

Let $D_k$ be an upper bound for $\sup_{\mathcal C}\sum_{|\alpha|=k}|\partial^\alpha k_{n+1}^u|$ which is independent of $n$. This bound can be obtained from the tangential initial derivatives and \eqref{eq:iterative-Euler}: on each initial cone, we solve for the transverse derivative and differentiate inductively. The coefficients and forcing terms involved are controlled by $\tilde C_j$ and $C_j$ with $j\leq k$.

The coefficients of the order-$k$ derivatives in the commutator are controlled by the first derivatives of $X_n$. We denote their bound by $K_k=C(k,\tilde C_2,C,\mathfrak m,\mathfrak e)$, which is, as above, independent of $n$. By integrating along the characteristics and summing over multi-indices $\alpha$ with $|\alpha|=k$, we obtain
\begin{align*}
    \sum_{|\alpha|=k}\left|\partial^\alpha k_{n+1}^u(\tau)\right|&\leq D_k+ \int_{\tau_0}^\tau \left(C(\tilde C_{k+1})e^{C_{k+1}t}+K_k\sum_{ |\alpha|=k}|\partial^\alpha k_{n+1}^u(t)|\right)dt\\
    &\leq D_k+ \frac{C(\tilde C_{k+1})}{C_{k+1}}e^{C_{k+1}\tau}+ K_k\int_{\tau_0}^\tau \sum_{ |\alpha|=k}|\partial^\alpha k_{n+1}^u(t)|dt.
\end{align*}
Then, by applying Grönwall's inequality and choosing $C_{k+1}\geq2K_k$, we obtain
\begin{align*}
    \sum_{|\alpha|=k}|\partial^\alpha k_{n+1}^u(\tau)|
    &\leq D_ke^{K_k(\tau-\tau_0)}+\frac{C(\tilde C_{k+1})}{C_{k+1}-K_k}e^{C_{k+1}\tau}\\
    &\leq \left(D_k+\frac{2C(\tilde C_{k+1})}{C_{k+1}}\right)e^{C_{k+1}\tau}.
\end{align*}
Therefore, by choosing $\tilde C_{k+1}^{k^u}\geq2D_k$ and then $C_{k+1}$ sufficiently large in terms of $\tilde C_{k+1}^\alpha$ and the previously chosen constants, we obtain
\begin{equation*}
    \sum_{|\alpha|=k}|\partial^\alpha k_{n+1}^u(\tau)|\leq \tilde C_{k+1}^{k^u}e^{C_{k+1}\tau}.
\end{equation*}
We may also derive the uniform lower bound for $k_{n+1}^u>C$ with similar considerations.
Lastly, the smoothness of $k^u_{n+1}$ rests crucially on constraint (iii) of \cref{defn:data} for the initial data, since pure $u$-derivatives of $\mathring{k}^u$ are explicitly defined on $[U_0,U_1]\times \{V_0\}$ while mixed and pure $v$-derivatives of $\mathring{k}^u$ are implicitly defined by differentiating \eqref{eq:iterative-Euler} in $v$. Similarly, along $\{U_0\}\times [V_0,V_1]$, $v$-derivatives of $\mathring{k}^u$ are explicitly defined  while mixed and pure $u$-derivatives are defined implicitly through \eqref{eq:iterative-Euler}.
Constraint (iii) of \cref{defn:data} guarantees that such explicit and implicit definitions agree at $(U_0,V_0)$. Then, a Grönwall-based argument similar to the one above can be made to guarantee that $k^u_{n+1}$ is smooth on $\mathcal{R}$.

We derive analogous inductive estimates for $\rho_{n+1}$, highlighting where slight differences in the estimates occur.
We rewrite \eqref{eq:rho-it} in the form
\begin{equation*}
    k^u_n\partial_u\rho_{n+1}+ k^v_n\partial_v \rho_{n+1}+ \rho_{n+1} h_n=0,
\end{equation*}
and construct $\rho_{n+1}$ with initial data over $\mathcal{C}$.

The forcing term $h_n$ of this equation includes first-order derivatives of $k_n^u$, which are generally controlled by $\tilde C_{2}e^{C_{2}(u+v)}$, and as before for $\epsilon$ sufficiently small in terms of low-order constants we prove the uniform estimate
\begin{equation*}
    |\rho_{n+1}(u,v)|\leq \tilde C_2^\rho e^{C_2(u+v)}.
\end{equation*}

Later in this proof, it will be important to compare $\tilde C_k^r, \tilde C_k^{\Omega^2}$, and $\tilde C_k^\rho$.
In fact, for a sufficiently small $C'>0$, we can arrange that $\tilde C_k^\rho\leq C' \min (\tilde C_k^r,\tilde C_k^{\Omega^2},\tilde C_k^{k^u},\tilde C_k^Q)$ by first choosing $\tilde C_k^\rho$ and then the constants on the right-hand side.
We suppose that the estimates for derivatives up to order $k-1$ hold.
As in the case of $k^u$, for $|\alpha|=k$, along the integral curves of $X_n$ parametrized by $u+v$, we have
\begin{align*}
    \frac{d}{d\tau}\partial^\alpha \rho_{n+1}(\tau)=&\frac{1}{k^u_n(\tau)+k_n^v(\tau)}\Bigg( -\partial^\alpha \left( \rho_{n+1} h_n(\tau)\right)\\
    &-\sum_{\substack{\beta+\delta=\alpha\\
    |\delta|\leq |\alpha|-1}}\tbinom{\alpha}{\beta}\left[ \partial^\beta k^u_n(\tau)\partial_u\partial^\delta \rho_{n+1}(\tau)+ \partial^\beta k_n^v(\tau)\partial_v\partial^\delta \rho_{n+1}(\tau) \right]\Bigg).
\end{align*}
Let $D_k^\rho$ be an $n$-independent bound for $\sup_{\mathcal C}\sum_{|\alpha|=k}|\partial^\alpha\rho_{n+1}|$. As above, we obtain this bound from the tangential initial derivatives and \eqref{eq:rho-it}, using the estimates involving $\tilde C_j$ and $C_j$ with $j\leq k+1$. At this point we enlarge $K_k$ to also account for $  \sup_{n} \|h_n /(k_n^u + k_n^v)\|_{C^0}$. Then, by integrating, summing over $|\alpha|=k$, and applying Grönwall's inequality with $C_{k+2}\geq2K_k$, we derive
\begin{equation*}
    \sum_{|\alpha|=k}|\partial^\alpha\rho_{n+1}|(\tau)\leq \left(D_k^\rho+\frac{2C(\tilde C_{k+2})}{C_{k+2}}\right)e^{C_{k+2}\tau }.
\end{equation*}
Then, for $\tilde C_{k+2}^\rho\geq2D_k^\rho$ and $C_{k+2}$ sufficiently large in terms of $\tilde C_{k+2}^\alpha$ and the previously chosen constants, we obtain the desired estimate
\begin{equation}\label{eq:rho-r-interplay-2}
    \sum_{|\alpha|=k}|\partial^\alpha\rho_{n+1}|\leq \tilde C_{k+2}^\rho e^{C_{k+2}\tau },
\end{equation}
while retaining the choice
\begin{equation}\label{eq:rho-r-interplay}
    \tilde C_{k+2}^\rho\leq C' \min (\tilde C_{k+2}^r,\tilde C_{k+2}^{\Omega^2},\tilde C_{k+2}^{k^u},\tilde C_{k+2}^Q).
\end{equation}

\paragraph{Upper bounds for derivatives of $r$ and $\Omega^2$:} 
Recall that $r_{n+1}$ satisfies
\begin{equation*}
    \partial_u\partial_vr_{n+1}=-\frac{\Omega^2_n}{2r_n^2}\left(\frac{r_n}{2}+\frac{2r_n\partial_ur_n\partial_vr_n}{\Omega_n^2}-\frac{Q_n^2}{2r_n}\right)+\frac{\mathfrak{m}^2}{4}r_n\Omega^2_n\rho_{n+1}.
\end{equation*}
We prove that
\begin{equation}\label{eq:iteration-r-goal}
    |\partial^k r_{n+1}(u,v)|\leq \tilde C_k^re^{C_k(u+v)}.
\end{equation}
The cases $k=0,1$ follow by direct integration. For $k\geq2$ and mixed derivatives, by differentiating the equation by $\partial^{k-2}$ we obtain
\begin{equation*}
     \partial^{k-2}\partial_u\partial_vr_{n+1} =\partial^{k-2}\left[-\frac{\Omega^2_n}{2r_n^2}\left(\frac{r_n}{2}+\frac{2r_n\partial_ur_n\partial_vr_n}{\Omega_n^2}-\frac{Q_n^2}{2r_n}\right)\right]+\partial^{k-2}\left(\frac{\mathfrak{m}^2}{4}r_n\Omega_n^2\rho_{n+1}\right).
\end{equation*}
The only term involving $k-2$ derivatives of $\rho_{n+1}$ is $\frac{\mathfrak m^2}{4}r_n\Omega_n^2\partial^{k-2}\rho_{n+1}$. All remaining terms are controlled by $\tilde C_{k-1}$ and $C_{k-1}$. Thus, the inductive estimates give
\begin{equation*}
    |\partial^{k-2}\partial_u\partial_vr_{n+1}|\leq C(k,\tilde C_{k-1})e^{C(k,C_{k-1})(u+v)}+C(C_1)\tilde C_k^\rho e^{C_k(u+v)}.
\end{equation*}
We first choose $C'$ sufficiently small, then $\tilde C_k^r$ sufficiently large relative to the previously chosen constants, and finally $C_k$ sufficiently large relative to $C_{k-1}$. In view of \eqref{eq:rho-r-interplay}, it follows that
\begin{equation*}
    |\partial^{k-2}\partial_u\partial_vr_{n+1}|\leq \tilde C_k^re^{C_k(u+v)}.
\end{equation*}
For pure derivatives, a different argument is needed.
Observe that
\begin{equation*}
    \partial^k_u\partial_vr_{n+1}=\partial_u^{k-1}\left( -\frac{\Omega_n^2}{2r_n^2}\left(m_n-\frac{Q_n^2}{2r_n}\right)+\frac{\mathfrak{m}^2}{4}r_n\Omega_n^2\rho_{n+1}\right).
\end{equation*}
Due to the presence of the $\rho_{n+1}$ term on the right-hand side, we cannot close the estimate of $\partial_u^k r_{n+1}$ by direct integration in $v$.
To get around this, we use the equation \eqref{eq:rho-it} to trade a $u$-derivative of $\rho_{n+1}$.

To simplify the notation, let $F_1\doteq -\frac{\Omega_n^2}{2r^2_n}\left(m_n-\frac{Q_n^2}{2r_n}\right)$.
Then,
\begin{equation}\label{eq:r-pure-derivative}
    \partial_u^k\partial_vr_{n+1}=\partial_u^{k-1}F_1+\frac{\mathfrak{m}^2}{4}\sum_{l\leq k-2} \tbinom{k-1}{l}\partial_u^{k-1-l}(r_n\Omega_n^2)\partial_u^l\rho_{n+1}+\frac{\mathfrak{m}^2}{4}r_n\Omega_n^2\partial_u^{k-1}\rho_{n+1}.
\end{equation}
The first two terms above can be controlled directly, but the last term contains $k-1$ derivatives of $\rho_{n+1}$, whose inductive bound involves $\tilde C_{k+1}^\rho$ and $C_{k+1}$.
To deal with such a term, we trade a $u$-derivative of $\rho_{n+1}$ using \eqref{eq:rho-it} by writing
\begin{equation}\label{eq:rho-derivative-trade}
  \partial_u \rho_{n+1} = - \frac{k^v_n}{k^u_n}\partial_v \rho_{n+1} - \frac{h_n}{k_n^u} \rho_{n+1}.
\end{equation}
For simplicity, let the second term in the identity above be $F_2$.
Then, we may rewrite
\begin{equation*}
    \frac{\mathfrak{m}^2}{4}r_n\Omega_n^2\partial_u^{k-1}\rho_{n+1}=\frac{\mathfrak{m}^2}{4}r_n\Omega_n^2\partial_u^{k-2}\left(-\frac{k_n^v}{k_n^u}\partial_v\rho_{n+1}+F_2\right).
\end{equation*}
Upon integrating \eqref{eq:r-pure-derivative} in $v$ using the identity above and integrating by parts in $v$, the only term that requires special attention to derive \eqref{eq:iteration-r-goal} is the boundary term that arises after we integrate by parts, since smallness of $\epsilon$ relative to $C_1$ cannot be leveraged.

By choosing $C_k$ much larger than $C_{k-1}$, and using the relative smallness of $\tilde C_k^\rho$ from \eqref{eq:rho-r-interplay}, as well as the largeness of $\tilde C_k^r$ relative to the initial data and the previously chosen constants, we have
\begin{align}\label{eq:IBP-boundary}
    \left|\left[\frac{\mathfrak{m}^2}{4}r_n\Omega_n^2\partial_u^{k-2}\left(-\frac{k_n^v}{k_n^u}\rho_{n+1}\right)\right]^v_0\right|&\leq (\textnormal{data})+C(k,\tilde C_{k-1})e^{C(k,C_{k-1})(u+v)}\nonumber\\
    &\quad+C(C_1)\tilde C_k^\rho e^{C_k(u+v)}\nonumber\\
    &\ll \tilde C_k^re^{C_k(u+v)}.
\end{align}

The remaining integrals are bounded by $C(\tilde C_k)C_k^{-1}e^{C_k(u+v)}$. Thus, increasing $C_k$ yields \eqref{eq:iteration-r-goal} for pure $u$-derivatives. Pure $v$-derivatives are estimated analogously.
 
Derivatives of $\Omega_{n+1}^2$ can be controlled in a completely analogous fashion.

\paragraph{Lower bounds for $\Omega^2$ and $r$:}
By integration, $r_{n+1}$ verifies
\begin{equation*}
    r_{n+1}= \mathring{r}(u,0)+ \mathring{r}(0,v)- \mathring{r}(0,0)+ \int_0^v \int_0^u -\frac{\Omega_n^2}{2r_n^2}\left(m_n-\frac{Q_n^2}{2r_n}\right)+ \frac{\mathfrak{m}^2}{4}r_n\Omega_n^2\rho_{n+1}d\tilde ud\tilde v.
\end{equation*}
Then, by \eqref{eq:local-ex-ap-below}, the fundamental theorem of calculus, and the assumption that $\tilde C_{k} <C_k< \tilde C_{k+1}$, we have
\begin{align*}
    r_{n+1}(u,v)&\geq 2C-\epsilon B-\int_0^v \int_0^u \left|\frac{\Omega_n^2}{2r_n^2}\left(m_n-\frac{Q^2_n}{2r_n}\right)\right|+\left| \frac{\mathfrak{m}^2}{4}r_n\Omega_n^2\rho_{n+1}\right|d\tilde u d\tilde v\\
    &\geq 2C-\epsilon B-\int_0^v\int_0^uC(C_2, C,\mathfrak{m})d\tilde u d\tilde v\\
    &\geq 2C-\epsilon B-\epsilon^2 C(C_2, C, \mathfrak{m}).
\end{align*}
We may choose $\epsilon$ sufficiently small such that 
\begin{equation*}
    r_{n+1}(u,v)\geq C>0.
\end{equation*}
Similarly,  we may derive for $\epsilon$ sufficiently small
\begin{equation*}
    \Omega^2_{n+1}(u,v)\geq C>0.
\end{equation*}

\paragraph{Upper bound for derivatives of $Q$:}
In view of our iteration scheme, we have that the Maxwell equation \eqref{eq:Q-it} and the continuity equation \eqref{eq:rho-it} guarantee that
\[ \partial_u \left( \partial_v Q_{n+1} - \frac{\mathfrak e}{2} \Omega^2_n  r_n^2 k_n^u \rho_{n+1} \right) =0 .\]
The quantity in the parentheses vanishes on the initial data, and we therefore have 
\[  \partial_v Q_{n+1} = \frac{\mathfrak e}{2} \Omega^2_n  r_n^2 k_n^u \rho_{n+1}\]
throughout. Together with \eqref{eq:Q-it}, this yields
\begin{equation}\label{eq:maxwell-v-deduced}
    k_n^u \partial_u Q_{n+1} + k_n^v \partial_v Q_{n+1} = 0.
\end{equation}
Thus, a $C^0$ upper bound on $Q_{n+1}$ propagates from the data along the characteristics of $(k_n^u, k_n^v)$, and the derivative bounds for $Q_{n+1}$ follow by differentiating the Maxwell equations. 

\end{proof}

The proof of \cref{prop:local-existence-small-rectangles} follows by proving that the sequence created in \cref{prop:unif-bounds-appendix} converges to a solution of the massive charged dust system extending the initial data.
\begin{proof}[Proof of \cref{prop:local-existence-small-rectangles}]
    Let $(\Omega_n^2, r_n, Q_n, k^u_n,\rho_n)$ be the sequence provided by \cref{prop:unif-bounds-appendix} and set
    \begin{align*}
    \Delta \Gamma_n&\doteq \Gamma_n-\Gamma_{n-1},\quad \text{where } \Gamma\in \{\Omega^2, r, Q,k^u,\rho\},\\
        \|\Delta_n\|&\doteq \|\Delta\Omega^2_n\|_{C^1(\mathcal{R})}+\|\Delta r_n\|_{C^1(\mathcal{R})}+\|\Delta Q_n\|_{C^0(\mathcal{R})}+\|\Delta k^u_n\|_{C^0(\mathcal{R})}.
    \end{align*}
    We establish by induction on $n$ that
\begin{equation}\label{eq:loc-ex-cauchy}
    \|\Delta_{n+1}\|
    \lesssim \epsilon 
        \|\Delta_n\|,
    \qquad n\geq1,
\end{equation}
where the implicit constant will only depend on $B,C, \mathfrak m, \mathfrak e$. Throughout the following proof, all implicit constants are also only allowed to depend on $B,C, \mathfrak m, \mathfrak e$. 

We begin by estimating $\Delta Q_{n+1}$. From \eqref{eq:Q-it} and \eqref{eq:maxwell-v-deduced}, we have
\[ (k_n^u \partial_u + k_n^v \partial_v ) \Delta Q_{n+1}  = -(k_n^u - k_{n-1}^u)\partial_u Q_n - (k_n^v - k_{n-1}^v)\partial_v Q_n.\]
By the uniform $C^1$ bounds on $Q_n$, we can integrate this along the characteristics to infer that 
\[\| \Delta Q_{n+1} \|_{C^0(\mathcal R)} \lesssim \epsilon \| \Delta_n\|.\]

Next, we will estimate $\Delta k_{n+1}^u$. From \eqref{eq:iterative-Euler}, we have
\[ (k_n^u \partial_u + k_n^v \partial_v ) \Delta k^u_{n+1}  = -(g_n - g_{n-1}) - \Delta k_n^u \partial_u k_n^u - \Delta k_n^v  \partial_v k_n^u.\]
As before, we can bound the right-hand side by $\lesssim \| \Delta_n\|$ so that integrating along the characteristics yields 
\[ \|\Delta k_{n+1}^u \|_{C^0(\mathcal R) } \lesssim \epsilon \|\Delta_n\|. \]

In order to estimate $\Delta r_{n+1}$, we write \eqref{eq:r-it} schematically as
    \begin{equation}\label{eq:loc-ex-geom-r}
        \partial_u\partial_vr_{n+1}=R_{n+1},
    \end{equation}
    where $R_{n+1}=R(\Omega_n^2, r_n, \partial_ur_n, \partial_vr_n, Q_n, \rho_{n+1})$.
    By the fundamental theorem of calculus, the terms in $R_{n+1} - R_{n}$ independent of the density difference are bounded pointwise by $\lesssim \| \Delta_n\|$. 
    For the terms in $R_{n+1}-R_{n}$ involving the density difference, we replace the density difference using the Maxwell equation by the $\partial_v Q$ difference and write these terms as
    \[ \frac{\mathfrak m^2}{2\mathfrak e r_n k_n^u} \partial_v\left( Q_{n+1}-Q_n\right).\]
This then allows us to estimate $\partial_u \Delta r_{n+1}$ using integration by parts. Analogously, we estimate $\partial_v \Delta r_{n+1}$ and finally also $\Delta r_{n+1}$. Overall, this yields
\[ 
\| \Delta r_{n+1} \|_{C^1(\mathcal R)}\lesssim \epsilon \| \Delta_n \|.
\]
Analogously, we also have
    \begin{equation*}
        \| \Delta \Omega^2_{n+1}\|_{C^1(\mathcal{R})}\lesssim \epsilon \| \Delta_n \|.
    \end{equation*}

Overall, we have established that 
\[ \|\Delta_{n+1} \| \lesssim \epsilon \| \Delta_n\|,\]
and thus by choosing $\epsilon$ small we ensure that 
\[ \|\Delta_{n+1} \| \leq \frac 12  \| \Delta_n\|.\]
We conclude that $r_n$ and $\Omega_n$ converge in $C^1(\mathcal R)$ while $k_n^u$ and $Q_n$ converge in $C^0(\mathcal R)$. Moreover, since $r_n$ and $\Omega_n^2$ are uniformly in $C^3(\mathcal{R})$, and $k_n^u$ and $Q_n$ are uniformly in $C^2(\mathcal{R})$, the sequence $(\Omega^2_n, r_n, Q_n, k^u_n)$ converges up to passing to a subsequence in $C^2(\mathcal R)\times C^2(\mathcal R)\times C^1(\mathcal R)\times C^1(\mathcal R)$. However, by uniqueness of limits, we conclude that $(\Omega^2_n, r_n, Q_n, k^u_n)$ converges in $C^2(\mathcal R)\times C^2(\mathcal R)\times C^1(\mathcal R)\times C^1(\mathcal R)$. The identity 
\[ \rho_{n+1} = 2 \frac{\partial_v Q_{n+1}}{\mathfrak e \Omega^2_n r_n^2 k_n^u}\] also gives convergence for $\rho_{n+1}$ in $C^0(\mathcal R)$. Analogously, we obtain convergence in $C^k(\mathcal R)$. Passing to the limit in the iteration equations gives a smooth solution extending the initial data. Similar estimates also establish uniqueness. 
    
\bigskip

    Finally, passing to the limit in 
    \[ \partial_v Q_{n+1} = \frac{\mathfrak e}{2} \Omega^2_n r_n^2\rho_{n+1} k_n^u\]
    yields \eqref{eq:maxwell-v}. It remains to verify the Raychaudhuri equations \eqref{eq:ray-u} and \eqref{eq:ray-v}. A direct computation gives
    \begin{align*}
        \partial_v\left(r\partial_u^2r-r\partial_ur\partial_u\log\Omega^2+\frac{1}{4}r^2\Omega^4\rho (k^v)^2\right)&=0,\\
        \partial_u\left(r\partial_v^2r-r\partial_vr\partial_v\log \Omega^2 +\frac{1}{4}r^2\Omega^4 \rho (k^u)^2\right)&=0.
    \end{align*}
    Since the Raychaudhuri equations are satisfied initially, we obtain from the above equations that they are satisfied throughout $\mathcal R$. This completes the proof.
\end{proof}
\begin{rk}
    In this proof, we used (as a soft statement) the uniform bounds in $C^3(\mathcal R)$ and $C^2(\mathcal R)$ to obtain subsequential convergence. If only $C^2(\mathcal R)$ and $C^1(\mathcal R)$ are available, the above proof actually establishes equicontinuity, and an application of Arzelà--Ascoli yields convergence in $C^2(\mathcal R)$ and $C^1(\mathcal R)$, respectively. 
\end{rk}
\begin{rk}
    The above proof uses that $\mathfrak e\neq0$ to write $\rho$ in terms of $Q$. To treat the case $\mathfrak e =0$, we may instead replace $Q$ by the particle number $P$, defined up to a constant by $ \partial_u P = \frac{1}{\mathfrak e} \partial_u Q=-\frac{\Omega^2}{2}r^2 \rho k^v$ and similarly for $\partial_v P$. The same proof then applies using $P$ instead of $Q$. 
\end{rk}
\subsection{A priori estimates}

\begin{lem}[Spacetime estimate]\label{lem:spacetime-estimate}
    If $(\Omega^2, r, Q, k^u,\rho)$ is a smooth solution to the spherically symmetric massive charged dust system with particle mass and charge parameters respectively $\mathfrak{m}>0$ and $\mathfrak{e}\neq 0$ over $\mathcal{R}'=\mathcal{R}(U_0,U_1,V_0,V_1)\setminus(U_1,V_1)$ with $U_1-U_0\leq C_0$ and $V_1-V_0\leq C_0$ for some $C_0>0$ satisfying:
    \begin{itemize}
        \item Initial data estimates over $\mathcal{C}=\mathcal{C}(U_0,U_1,V_0,V_1)$
        \begin{equation}\label{eq:bootstrap-data}
        \|\log \Omega^2\|_{C^2(\mathcal{C})}+\|\log r\|_{C^2(\mathcal{C})}+\|Q\|_{C^1(\mathcal{C})}+\| \log k^u\|_{C^1(\mathcal{C})}+\|\rho\|_{C^0(\mathcal{C})}\leq C_0,
    \end{equation}
    \item And spacetime estimates 
    \begin{align}
        &\iint_{\mathcal{R}'}\Omega^2 \leq C_0,\label{eq:bootstrap-Omega}\\
        &\sup_{\mathcal{R}'}|\log r|\leq C_0,\label{eq:bootstrap-r}\\
        &\sup_{\mathcal{R}'} \rho \leq C_0,\label{eq:bootstrap-rho}\\
        & \sup_{\mathcal{R}'}\left||\nabla k|^2\right|\leq C_0\label{eq:bootstrap-nabla-ku},
    \end{align}
    where $\nabla k$ is the covariant derivative of $k$ and $|\nabla k|^2\doteq g^{\mu \nu}g_{\alpha\beta}(\nabla_\mu k^\alpha)(\nabla_\nu k^\beta)$.
    \end{itemize}
    Then, there exists a constant $C_*=C_*(\mathfrak{m},\mathfrak{e}, C_0)$ such that 
    \begin{equation}
        \|\log\Omega^2\|_{C^2(\mathcal{R}')}+\|\log r\|_{C^2(\mathcal{R}')}+\|Q\|_{C^1(\mathcal{R}')}+\|\log k^u\|_{C^1(\mathcal{R}')}+\|\rho\|_{C^0(\mathcal{R}')}\leq C_*.\label{eq:spacetime-conclusion}
    \end{equation}
    Moreover, there exists a function $\epsilon_\textnormal{est}(C_0,\mathfrak{m},\mathfrak{e})>0$ such that if 
    \begin{equation}
       U_1-U_0\leq C_0\quad \text{and}\quad V_1-V_0\leq \epsilon_\textnormal{est}(C_0,\mathfrak{m}, \mathfrak{e})
    \end{equation}
    (resp. $V_1-V_0\leq C_0$ and $U_1-U_0\leq \epsilon_\textnormal{est}(C_0,\mathfrak{m}, \mathfrak{e})$), the initial data estimates \eqref{eq:bootstrap-data}, and the spacetime estimates \eqref{eq:bootstrap-Omega}--\eqref{eq:bootstrap-rho} hold, that is, without the estimate for $|\nabla k|^2$, \eqref{eq:spacetime-conclusion} holds.
\end{lem}
\begin{proof}
Most steps in the proof of Lemma 3.16 of \cite{kehle_extremal_2024} carry over from Einstein--Maxwell--Vlasov to massive charged dust. The main difference is that $\partial_vk^u$ satisfies a Riccati equation and we control this derivative using \eqref{eq:bootstrap-nabla-ku} or the smallness of one coordinate interval. We use the same notation as \cite{kehle_extremal_2024} and write $f\lesssim 1$ if $f\leq C(\mathfrak{m},\mathfrak{e},C_0)$ for some function $C$ of $\mathfrak{m}$, $\mathfrak{e}$, and $C_0$.

From the definite signs in Maxwell's equations \eqref{eq:maxwell-u} and \eqref{eq:maxwell-v} and bounds on the initial data \eqref{eq:bootstrap-data}, it follows that
\begin{equation}
    \label{eq:C^0-Q-bootstrap} \|Q\|_{C^0(\mathcal{R}')}\leq C_0\lesssim 1. 
\end{equation}
We rewrite equation \eqref{eq:partial_upartial_vr} as
\begin{equation*}    \mathfrak{m}^2r^2\Omega^2\rho=2\partial_u\partial_v(r^2)+\Omega^2\left(1-\frac{Q^2}{r^2}\right)
\end{equation*}
and integrate it over $\mathcal{R}'$. By applying \eqref{eq:C^0-Q-bootstrap} together with \eqref{eq:bootstrap-data}, \eqref{eq:bootstrap-Omega}, and \eqref{eq:bootstrap-r}, we obtain 
\begin{equation}\label{eq:bootstrap-rho-term}
    \iint_{\mathcal{R}'}\mathfrak{m}^2r^2\Omega^2\rho\lesssim 1.
\end{equation}

Next, we prove a series of estimates that allow us to derive \begin{equation}\label{eq:bootstrap-hawking}
    \iint_{\mathcal{R}'}|\Omega^2m|\lesssim 1.
\end{equation} 
By integrating \eqref{eq:partial(rpartial r)} in the $u$-direction and applying estimates \eqref{eq:bootstrap-Omega} and \eqref{eq:bootstrap-r}, we have for every $(u,v)\in \mathcal{R}'$
\begin{align*}
    |\partial_vr|(u,v)&\lesssim 1+\int_{U_0}^{U_1}\left(\Omega^2(\tilde u,v)+\mathfrak{m}^2r^2(\tilde u,v)\Omega^2(\tilde u,v)\rho(\tilde u,v)\right)d\tilde u.
\end{align*}
Integration in the $v$-direction together with estimates \eqref{eq:bootstrap-Omega} and \eqref{eq:bootstrap-rho-term} yields
\begin{equation}\label{eq:bootstrap-aux-intv}
    \int_{V_0}^{V_1}\sup_{u\in[U_0,U_1]}|\partial_vr(u,v)|dv\lesssim 1.
\end{equation}
By the monotonicity of the Raychaudhuri equation \eqref{eq:ray-u}, we conclude $\frac{\partial_ur}{\Omega^2}$ is monotonically decreasing along $[U_0,U_1]\times \{v\}$, so $\partial_ur$ can change sign at most once, from which we can derive that
\begin{equation} \label{eq:bootstrap-aux-intu}
    \sup_{v\in [V_0,V_1]}\int_{U_0}^{U_1}|\partial_ur|(u,v)du\lesssim 1.
\end{equation}
Thus, from the definition of the Hawking mass and assumptions \eqref{eq:bootstrap-Omega} and \eqref{eq:bootstrap-r}, it follows that
\begin{align*}
    \iint_{\mathcal{R}'}|\Omega^2 m|&=\iint_{\mathcal{R}'}\left|\frac{\Omega^2r}{2}+2r\partial_ur\partial_vr\right|\\
    &\lesssim 1+\left(\int_{V_0}^{V_1}\sup_{u\in[U_0,U_1]}|\partial_vr(u,v)|dv\right)\left(\sup_{v\in [V_0,V_1]}\int_{U_0}^{U_1}|\partial_ur|(u,v)du\right).
\end{align*}
Then, \eqref{eq:bootstrap-aux-intv} and \eqref{eq:bootstrap-aux-intu} yield \eqref{eq:bootstrap-hawking}.

Integrating equation \eqref{eq:partial_upartial_vOmega} and subsequently applying estimates \eqref{eq:bootstrap-rho-term} and \eqref{eq:bootstrap-hawking}, we get
\begin{align}\label{eq:bootstrap-logOmega}
    \|\log\Omega^2\|_{C^0(\mathcal{R}')}\lesssim 1.
\end{align}

Moving towards the derivation of pointwise estimates of $k^u$, we consider $\bar \gamma:I\to \mathcal{R}'$ to be the reparametrization of the integral curves of \eqref{eq:euler-spherical-symmetry} by the $u$-coordinate.
Along $\bar \gamma(u)$ we have
\begin{equation}
    \frac{d}{du}k^u(\bar\gamma(u))=-k^u(\bar\gamma(u))\partial_u\log\Omega^2(\bar\gamma(u))-\frac{\mathfrak{e}Q(\bar\gamma(u))}{r^2(\bar\gamma(u))},
\end{equation}
where the parametrization by the $u$-coordinate was used to remove the quadratic $k^u$-terms.
Solving this ODE with integrating factors with $\bar \gamma(u_0)\in \mathcal{C}$, we have
\[k^u(u,v(u))=e^{-\int_{u_0}^u\partial_u\log \Omega^2(t,v(t))dt}\left(k^u(u_0,v(u_0))-\mathfrak{e}\int_{u_0}^ue^{\int_{u_0}^s\partial_u\log\Omega^2(t,v(t))dt}\frac{Q(s,v(s))}{r^2(s,v(s))}ds\right).\]
By the fundamental theorem of calculus, we have
\begin{align*}
\left|\int_{u_0}^s\partial_u\log\Omega^2(t,v(t))dt\right|&\leq \int_{u_0}^s\int_{v(u_0)}^{v(t)}\left|\partial_u\partial_v\log\Omega^2(t,w)\right|dwdt+\left|\int_{u_0}^s\partial_u\log\Omega^2(t,v(u_0))dt\right|\\
&\leq \iint_{\mathcal{R}'}\left|\partial_u\partial_v\log\Omega^2(t,w)\right|dwdt+|\log\Omega^2(s,v(u_0))-\log\Omega^2(u_0,v(u_0))|.
\end{align*}
Using \eqref{eq:bootstrap-logOmega}, we may directly estimate  
\[|\log\Omega^2(s,v(u_0))-\log\Omega^2(u_0,v(u_0))|\lesssim 1,\] 
and with \eqref{eq:partial_upartial_vOmega} we have
\begin{align*}
    \iint_{\mathcal{R}'}\left|\partial_u\partial_v\log\Omega^2(t,w)\right|dwdt&=\iint_{\mathcal{R}'}\left|\frac{\Omega^2}{r^3}\left(m-\frac{Q^2}{r}\right)-\frac{\mathfrak{m}^2}{2}\Omega^2\rho \right|dwdt \lesssim 1,
\end{align*}
where the estimate above follows from the bounds \eqref{eq:bootstrap-r}, \eqref{eq:C^0-Q-bootstrap}, \eqref{eq:bootstrap-rho-term}, and \eqref{eq:bootstrap-hawking}.
Altogether, we have
\[\left|\int_{u_0}^s\partial_u\log\Omega^2(t,v(t))dt\right|\lesssim 1,\]
which, when combined with the estimates for $Q$ and $r$, respectively \eqref{eq:C^0-Q-bootstrap} and \eqref{eq:bootstrap-r}, yields
\begin{equation*}
    \|k^u\|_{C^0(\mathcal{R}')}\lesssim 1.
\end{equation*}
Note as well that $k^v=\frac{\mathfrak{m}^2}{\Omega^2 k^u}$ verifies \eqref{eq:euler-spherical-symmetry-kv}, so the steps above yield
\begin{equation*}\label{eq:k^v-C^0}
    \|k^v\|_{C^0(\mathcal{R}')}\lesssim 1,
\end{equation*}
which, combined with \eqref{eq:bootstrap-logOmega}, gives the lower bound $k^u\gtrsim 1$, hence
\begin{equation}\label{eq:k^u-C^0}
    \|\log k^u\|_{C^0(\mathcal{R}')}\lesssim 1.
\end{equation}

By the bootstrap assumptions \eqref{eq:bootstrap-r} and \eqref{eq:bootstrap-rho}, estimates \eqref{eq:bootstrap-logOmega} and \eqref{eq:k^u-C^0}, and Maxwell's equations \eqref{eq:maxwell-u} and \eqref{eq:maxwell-v}, it follows that
\begin{equation}\label{eq:Q-C^1}
    \|Q\|_{C^1(\mathcal{R}')}\lesssim 1.
\end{equation}
By integrating \eqref{eq:partial(rpartial r)}, and combining the estimate for $Q$ with \eqref{eq:bootstrap-r},\eqref{eq:bootstrap-logOmega},  and \eqref{eq:bootstrap-rho}, we obtain
\begin{equation}\label{eq:r-C^1}
    \|\log r\|_{C^1(\mathcal{R}')}\lesssim 1.
\end{equation}
This estimate, in turn, when combined with \eqref{eq:bootstrap-logOmega} yields
\begin{equation*}
\|m\|_{C^0(\mathcal{R}')}\lesssim 1.
\end{equation*}
Consequently, upon integrating \eqref{eq:partial_upartial_vOmega} and \eqref{eq:partial_upartial_vr} and applying estimates \eqref{eq:bootstrap-logOmega}, \eqref{eq:bootstrap-rho}, \eqref{eq:bootstrap-r}, and \eqref{eq:C^0-Q-bootstrap} together with the bound for the Hawking mass, we obtain
\begin{align}
&\|\log\Omega^2\|_{C^1(\mathcal{R}')},\, \|\partial_u\partial_v\log\Omega^2\|_{C^0(\mathcal{R}')}\lesssim 1\label{eq:Omega-C^1-C^2}\\
&\|\partial_u\partial_vr\|_{C^0(\mathcal{R}')}\lesssim 1.
\end{align}
We can combine these estimates with the Raychaudhuri equations \eqref{eq:ray-u} and \eqref{eq:ray-v} to obtain 
\begin{equation*}
\|\log r\|_{C^2(\mathcal{R}')}\lesssim 1.
\end{equation*}

In order to control derivatives of $k^u$, we must make distinctions between the first and the second parts of the statement.
For the first part, we assume \eqref{eq:bootstrap-nabla-ku}.
By direct computation, we have
\begin{align*}
|\nabla k|^2
&=-4\left(\partial_uk^u\partial_vk^u\frac{k^v}{k^u}\right)-4k^v\partial_vk^u\Gamma^u_{uu}+\sum_{A\in \{\theta,\phi\}}(k^u\Gamma^A_{Au}+k^v\Gamma^A_{Av})^2,
\end{align*}
where $\Gamma^A_{Au}=\partial_u\log r$, $\Gamma^A_{Av}=\partial_v\log r$, $\Gamma^u_{uu}=\partial_u\log \Omega^2$, and $\Gamma^v_{vv}=\partial_v\log \Omega^2$. Using  \eqref{eq:euler-spherical-symmetry}, we can write this as 
\[ 
|\nabla k|^2 + \left( \frac{\mathfrak e Q  }{r^2}\right)^2 = \left( 2 \frac{k^v}{k^u} \partial_v k^u + \frac{\mathfrak e Q}{r^2}\right)^2  + 2 \left( \frac{k^u \partial_u r + k^v \partial_v r}{r}\right)^2.\]
In particular, this gives
\[ \|\partial_vk^u\|_{C^0(\mathcal{R}')}\lesssim 1\]
and using \eqref{eq:euler-spherical-symmetry} we conclude that
\begin{equation}\label{eq:k^u-C^1}\|\log k^u\|_{C^1(\mathcal{R}')}\lesssim 1.\end{equation}
Then, by commuting the wave equation \eqref{eq:wave-Omega2} with $\partial_u$, trading $\partial_u\rho$ derivative using \eqref{eq:rho-derivative-trade} and integrating by parts to $v$-derivatives of $\rho$, we obtain
\[\|\partial_u^2\log \Omega^2\|_{C^0(\mathcal{R}')}\lesssim 1,\]
and, similarly,
\[\|\partial_v^2\log \Omega^2\|_{C^0(\mathcal{R}')}\lesssim 1.\]

For the second part of the statement, we no longer assume control of $|\nabla k|$, but we impose that $V_1-V_0\leq C_0$ and $U_1-U_0\leq \epsilon(C_0,\mathfrak{m}, \mathfrak{e})$, where the choice of $\epsilon$ will soon be evident.
Differentiating \eqref{eq:euler-spherical-symmetry} in $v$, we obtain
\begin{equation}\label{eq:partial-euler}
\begin{split}
    k^u\partial_u\partial_vk^u+k^v\partial_v\partial_vk^u&=(\partial_vk^u)\left( -2k^u\partial_u\log\Omega^2-\frac{\mathfrak{e}Q}{r^2}-(\partial_uk^u+\partial_vk^v)\right)\\
    &+\left(-k^u\partial_v\left(\frac{\mathfrak{e}Q}{r^2}\right)-(k^u)^2\partial_u\partial_v\log\Omega^2\right).
\end{split}
\end{equation}
 By unveiling the $\partial_uk^u+\partial_vk^v$ term with \eqref{eq:euler-spherical-symmetry}, we can write \eqref{eq:partial-euler} as 
 \begin{equation*}
     \begin{split}
         (k^u\partial_u+k^v\partial_v)(\partial_vk^u)&=(\partial_vk^u)^2\left(\frac{2k^v}{k^u}\right)\\
         &+\partial_vk^u\left( -k^u\partial_u\log\Omega^2+k^v\partial_v\log\Omega^2\right)\\
         &-k^u\partial_v\left(\frac{\mathfrak{e}Q}{r^2}\right)-(k^u)^2  \partial_u\partial_v\log\Omega^2.
     \end{split}
 \end{equation*}
Let $\bar \gamma:[u_0,U]\to \mathcal{R}'$ be as before, which are the characteristic curves for the first-order PDE above, so that
 \begin{equation*}
     \begin{split}
         \frac{d}{du}(\partial_vk^u(u,v(u)))&=(\partial_vk^u)^2\left(\frac{2k^v}{(k^u)^2}\right)(u,v(u))\\
         &+\partial_vk^u\left( -\partial_u\log\Omega^2+\frac{k^v}{k^u}\partial_v\log\Omega^2\right)(u,v(u))\\
         &-\partial_v\left(\frac{\mathfrak{e}Q}{r^2}\right)(u,v(u))-k^u\partial_u\partial_v\log\Omega^2(u,v(u)).
     \end{split}
 \end{equation*}
 From \eqref{eq:bootstrap-r}, \eqref{eq:C^0-Q-bootstrap}, \eqref{eq:k^u-C^0}, and \eqref{eq:Omega-C^1-C^2} all quantities in the equation above except for the $v$-derivatives of $k^u$ are already controlled.
 By a simple bootstrap argument, there exists $\epsilon$ depending only on $\|\partial_vk^u\|_{C^0(\mathcal{C})}\lesssim 1$ and $C_0, \mathfrak{m}, \mathfrak{e}$ for which the solution exists and is bounded by a constant depending on $\|\partial_vk^u\|_{C^0(\mathcal{C})}$ and $C_0, \mathfrak{m}, \mathfrak{e}$.
 
 Then, for $\epsilon=\epsilon(C_0,\mathfrak{m}, \mathfrak{e})$ it follows that 
 \[\|\partial_vk^u\|_{C^0(\mathcal{R}')}\lesssim 1.\]
Using this estimate, together with the Euler equation \eqref{eq:euler-spherical-symmetry} as well as estimates \eqref{eq:k^u-C^0}, \eqref{eq:Omega-C^1-C^2}, \eqref{eq:Q-C^1}, and \eqref{eq:bootstrap-r}, we conclude that
\[\|\log k^u\|_{C^1(\mathcal{R}')}\lesssim 1.\]
Then, pure second-order derivatives of $\Omega^2$ can be derived as in the previous case and the proof is complete.
\end{proof}
 \subsection{Extension principle}
\begin{prop}[Extension principle]\label{prop:extension}
    Let $(\Omega^2,r,Q, k^u, \rho)$ be a solution to the spherically symmetric massive charged dust system with particle mass and charge parameters respectively $\mathfrak{m}>0$ and $\mathfrak{e}\neq 0$ defined over an open set $\mathcal{Q}\subset \R_{u\times v}^2$. 
    If $\mathcal{Q}\supset\mathcal{R}'=\mathcal{R}(U_0,U_1,V_0,V_1)\setminus (U_1,V_1)$, and  $\mathcal{R}'$ has finite Lorentzian volume, i.e.,
    \[\iint_{\mathcal{R}'}\Omega^2<\infty,\]
    the area radius is bounded from above and away from zero, i.e., 
    \[\sup_{\mathcal{R}'}|\log r|<\infty,\]
    the dust has bounded energy density over $\mathcal{R}'$, i.e.,
    \[\sup_{\mathcal{R}'}\rho<\infty,\]
    and $\left||\nabla k|^2\right|$ is bounded over $\mathcal{R}'$, i.e.,
    \[\sup_{\mathcal{R}'}\left||\nabla k|^2\right|<\infty,\]
    then the restriction of the solution to $\mathcal R'$ extends smoothly to a neighborhood of $(U_1,V_1)$.
\end{prop}
\begin{proof}
    We argue as in the proof of Proposition 3.15 of \cite{kehle_extremal_2024}.
    Let
    \[B=\|\log\Omega^2\|_{C^2(\mathcal{R}')}+\|\log r\|_{C^2(\mathcal{R}')}+ \|Q\|_{C^1(\mathcal{R}')}+\|\log k^u\|_{C^1(\mathcal{R}')}+\|\rho\|_{C^0(\mathcal{R}')},\]
    and observe that \cref{lem:spacetime-estimate} guarantees that $B$ is finite.
    Then, let $\epsilon_{\textnormal{loc}}=\epsilon_{\textnormal{loc}}(C(B),e^{-2B},\mathfrak m,\mathfrak e)$ be as in \cref{prop:local-existence-small-rectangles}, where $C(B)$ is sufficiently large.

    Let $\tilde U\in [U_0,U_1)$ and $\tilde V\in [V_0,V_1)$ be such that $U_1-\tilde U, V_1-\tilde V<\epsilon_\textnormal{loc}$.
    Then, by the openness of $\mathcal{Q}$ and smoothness of the solution in $\mathcal{Q}$, there exist $U_2>U_1$ and $V_2>V_1$ such that over $\Tilde{\mathcal{C}}=\mathcal{C}(\tilde U,U_2, \tilde V, V_2)$
    \[\|\log\Omega^2\|_{C^2(\Tilde{\mathcal{C}})}+\|\log r\|_{C^2(\Tilde{\mathcal{C}})}+ \|Q\|_{C^1(\Tilde{\mathcal{C}})}+\|\log k^u\|_{C^1(\Tilde{\mathcal{C}})}+\|\rho\|_{C^0(\Tilde{\mathcal{C}})}\leq 2B.\]
    Then, by \cref{prop:local-existence-small-rectangles} the solution extends smoothly to
    $\mathcal{R}(\tilde U, U_2, \tilde V, V_2)$, which contains $(U_1,V_1)$.
    
\end{proof}

\subsection{Local existence in characteristic slabs}
\begin{prop}[Local existence: characteristic slabs]\label{prop:local-existence-slab}
Given $B>0$, $\mathfrak{m}>0$, $\mathfrak{e}\neq 0$, and a smooth initial data set $(\mathring{\Omega}^2,\mathring{r},\mathring{Q},\mathring{k}^u,\mathring{\rho})$ for spherically symmetric massive charged dust in the sense of \cref{defn:data} prescribed on $\mathcal{C}(U_0,U_1,V_0,V_1)$ verifying 
\begin{equation*}
    \|\log\mathring{\Omega}^2\|_{C^2(\mathcal{C})}+\|\log\mathring{r}\|_{C^2(\mathcal{C})}+\|\mathring{Q}\|_{C^1(\mathcal{C})}+\|\log \mathring{k}^u\|_{C^1(\mathcal{C})}+\|\mathring{\rho}\|_{C^0(\mathcal{C})}\leq B,
\end{equation*}
there exists $\epsilon=\epsilon(B,\mathfrak{m},\mathfrak{e}, U_1-U_0,V_1-V_0)>0$ and a unique smooth solution to the massive charged dust system over $\mathcal{R}(U_0,U_0+\epsilon,V_0,V_1)\cup \mathcal{R}(U_0,U_1,V_0,V_0+\epsilon)$ extending the initial data.
\end{prop}
\begin{proof}
    We adapt the proof of Proposition 3.17 of \cite{kehle_extremal_2024} and prove this local existence result with a bootstrap argument.
    We will prove existence in the slab $\mathcal{R}(U_0, U_0+ \epsilon_\textnormal{slab},V_0,V_1)$.

    We let $C_0=24B +\max\{U_1-U_0,V_1-V_0\}$, take $C_*=C_*(C_0,\mathfrak m,\mathfrak e)\geq C_0$ as in \cref{lem:spacetime-estimate}, and choose $\epsilon_\textnormal{slab}$ sufficiently small such that
    \begin{equation}\label{eq:epsilon-slab-smallness}
    \epsilon_\textnormal{slab}< \min \left\{\epsilon_\textnormal{loc}(C(B),e^{-B},\mathfrak{m}, \mathfrak{e}), \epsilon_\textnormal{loc}(C(C_*), e^{-C_*}, \mathfrak{m}, \mathfrak{e}),\epsilon_\textnormal{est}(C_0,\mathfrak{m},\mathfrak{e}), U_1-U_0, V_1-V_0\right\},
    \end{equation}
    where $\epsilon_\textnormal{loc}$ is as in \cref{prop:local-existence-small-rectangles}, and $C(B)$ and $C(C_*)$ are sufficiently large.

    We let $\mathcal{A}\subset [V_0,V_1]$ be the subset of $\tilde V$ such that the solution exists on $\mathcal{R}=\mathcal{R}(U_0,U_0+\epsilon_\textnormal{slab}, V_0,\tilde V)$,
    and the estimate below is verified:
    \begin{equation*}
        \| \log \Omega^2\|_{C^0(\mathcal{R})}+\|\log r\|_{C^0(\mathcal{R})}+\|\rho\|_{C^0(\mathcal{R})}\leq C_0.
    \end{equation*}
    We show that $\mathcal{A}=[V_0,V_1]$, for sufficiently small $\epsilon_\textnormal{slab}$.
    Non-emptiness of $\mathcal{A}$ follows from \cref{prop:local-existence-small-rectangles} for data on $\mathcal{C}(U_0, U_0+\delta,V_0,V_0+ \delta)$ for any $\delta\leq \epsilon_\textnormal{slab}\leq \epsilon_\textnormal{loc}(C(B),e^{-B},\mathfrak{m}, \mathfrak{e})$.
    In order to prove openness, let $\tilde V\in \mathcal{A}$.
    Then, by the second statement of \cref{lem:spacetime-estimate} applied to the domain $\mathcal{R}_{\tilde V}=\mathcal{R}(U_0,U_0+\epsilon_\textnormal{slab}, V_0,\tilde V)$ for $\epsilon_\textnormal{slab}\leq \epsilon_\textnormal{est}(C_0,\mathfrak{m},\mathfrak{e})$, and the fundamental theorem of calculus, it follows that 
    \begin{equation*}
        \|\log \Omega^2\|_{C^0(\mathcal{R}_{\tilde V})}\leq 3B+\epsilon_\textnormal{slab}(V_1-V_0)C_*\leq\frac{C_0}{6},
    \end{equation*}
    for sufficiently small $\epsilon_\textnormal{slab}$.
    Similarly, we have that $\|\log r\|_{C^0(\mathcal{R}_{\tilde V})}\leq C_0/6$. Along characteristic curves of $\rho$ \emph{parametrized by their $u$-coordinate}, we have
    \begin{equation*}
        \frac{d}{du}\rho(\bar \gamma(u))= - \frac{\rho}{k^u}\left(\partial_uk^u+\partial_v\left(\frac{\mathfrak{m}^2}{\Omega^2k^u}\right)+k^u\partial_u\log(\Omega^2r^2)+\frac{\mathfrak{m}^2}{\Omega^2k^u}\partial_v\log(\Omega^2r^2)\right)(\bar \gamma(u)).
    \end{equation*}
    By Grönwall's inequality, we have for  $\epsilon_\textnormal{slab}$ sufficiently small 
    \begin{equation*}
        \|\rho\|_{C^0(\mathcal{R}_{\tilde V})}\leq B\exp \left(\epsilon_\textnormal{slab} C(C_*)\right)\leq \frac{C_0}{6}.
    \end{equation*}
    Therefore, we have improved
    \begin{equation*}
        \|\log \Omega^2\|_{C^0(\mathcal{R}_{\tilde V})}+\|\log r\|_{C^0(\mathcal{R}_{\tilde V})}+ \|\rho\|_{C^0(\mathcal{R}_{\tilde V})}\leq \frac{C_0}{2}.
    \end{equation*}
    Moreover, \cref{lem:spacetime-estimate} also yields
    \begin{equation*}
        \inf_{\mathcal{R}_{\tilde V}} \{\Omega^2, r, k^u\}\geq e^{-C_*(C_0,\mathfrak{m}, \mathfrak{e})}.
    \end{equation*}
    Using \eqref{eq:spacetime-conclusion}, we may apply \cref{prop:local-existence-small-rectangles} again, with data on $\mathcal{C}(U_0,U_0+\epsilon_\textnormal{slab}, \tilde V, \tilde V+\delta )$ for sufficiently small $\delta\leq \epsilon_\textnormal{slab}\leq \epsilon_\textnormal{loc}(C(C_*), e^{-C_*}, \mathfrak{m},\mathfrak{e})$ to guarantee that $\tilde V+\delta\in \mathcal{A}$. 
    Closedness of $\mathcal{A}\subseteq [V_0,V_1]$ follows from the continuity of the bootstrap assumptions, and it follows that $\mathcal{A}=[V_0,V_1]$.
    This proves the result over $\mathcal{R}(U_0,U_0+\epsilon_\textnormal{slab},V_0,V_1)$ and an analogous argument holds for $\mathcal{R}(U_0,U_1,V_0,V_0+\epsilon_\textnormal{slab})$.
\end{proof}
\printbibliography[heading=bibintoc] 

@article {R24,
    AUTHOR = {Reall, Harvey S.},
     TITLE = {Third law of black hole mechanics for supersymmetric black
              holes and a quasilocal mass-charge inequality},
   JOURNAL = {Phys. Rev. D},
  FJOURNAL = {Physical Review D},
    VOLUME = {110},
      YEAR = {2024},
    NUMBER = {12},
     PAGES = {Paper No. 124059, 15},
      ISSN = {2470-0010,2470-0029},
   MRCLASS = {83C22 (83C40 83C57 83E05)},
  MRNUMBER = {4857489},
       DOI = {10.1103/physrevd.110.124059},
       URL = {https://doi.org/10.1103/physrevd.110.124059},
}

@article{kehle_extremal_2024,
	title = {Extremal black hole formation as a critical phenomenon},
	url = {http://arxiv.org/abs/2402.10190},
	doi = {10.48550/arXiv.2402.10190},
	urldate = {2024-12-26},
	publisher = {arXiv},
	author = {Kehle, Christoph and Unger, Ryan},
	month = feb,
	year = {2024},
	note = {arXiv:2402.10190 [gr-qc]},
}

@ARTICLE{kehle_gravitational_2024,
  title         = "Gravitational collapse to extremal black holes and the third law of black hole thermodynamics",
  author        = "Kehle, Christoph and Unger, Ryan",
  month         =  Jan,
  year          =  2025,
    JOURNAL = {J. Eur. Math. Soc. (JEMS)},
  note          = {Published online first},
  doi           = {10.4171/JEMS/1591}
}

@article {BCH73,
    AUTHOR = {Bardeen, J. M. and Carter, B. and Hawking, S. W.},
     TITLE = {The four laws of black hole mechanics},
   JOURNAL = {Comm. Math. Phys.},
  FJOURNAL = {Communications in Mathematical Physics},
    VOLUME = {31},
      YEAR = {1973},
     PAGES = {161--170},
      ISSN = {0010-3616,1432-0916},
   MRCLASS = {83.35},
  MRNUMBER = {334798},
MRREVIEWER = {W.\ B.\ Bonnor},
       URL = {http://projecteuclid.org/euclid.cmp/1103858973},
}

@article {GH82,
    AUTHOR = {Gibbons, G. W. and Hull, C. M.},
     TITLE = {A {B}ogomolny bound for general relativity and solitons in
              {$N=2$}\ supergravity},
   JOURNAL = {Phys. Lett. B},
  FJOURNAL = {Physics Letters. B. Particle Physics, Nuclear Physics and
              Cosmology},
    VOLUME = {109},
      YEAR = {1982},
    NUMBER = {3},
     PAGES = {190--194},
      ISSN = {0370-2693,1873-2445},
   MRCLASS = {83C30 (53A99 83E50)},
  MRNUMBER = {644079},
MRREVIEWER = {M.\ J.\ Perry},
       DOI = {10.1016/0370-2693(82)90751-1},
       URL = {https://doi.org/10.1016/0370-2693(82)90751-1},
}

@article {GHHP83,
    AUTHOR = {Gibbons, G. W. and Hawking, S. W. and Horowitz, Gary T. and
              Perry, Malcolm J.},
     TITLE = {Positive mass theorems for black holes},
   JOURNAL = {Comm. Math. Phys.},
  FJOURNAL = {Communications in Mathematical Physics},
    VOLUME = {88},
      YEAR = {1983},
    NUMBER = {3},
     PAGES = {295--308},
      ISSN = {0010-3616,1432-0916},
   MRCLASS = {83C30 (53C80 58E30)},
  MRNUMBER = {701918},
MRREVIEWER = {Petr\ H\'aj\'i\v cek},
       URL = {http://projecteuclid.org/euclid.cmp/1103922377},
}

@article{AKU26a,
      title={The moduli space of dynamical spherically symmetric black hole spacetimes and the extremal threshold}, 
      author={Yannis Angelopoulos and Christoph Kehle and Ryan Unger},
      year={2026},
      eprint={2603.10378},
      archivePrefix={arXiv},
      url={https://arxiv.org/abs/2603.10378}, 
}

@article {MR25,
    AUTHOR = {McSharry, Aidan M. and Reall, Harvey S.},
     TITLE = {Supersymmetric black holes and the third law of black hole
              mechanics},
   JOURNAL = {Phys. Rev. D},
  FJOURNAL = {Physical Review D},
    VOLUME = {112},
      YEAR = {2025},
    NUMBER = {10},
     PAGES = {Paper No. 104009, 18},
      ISSN = {2470-0010,2470-0029},
   MRCLASS = {83C57 (83C22)},
  MRNUMBER = {5006045},
MRREVIEWER = {Paulo\ Moniz},
       DOI = {10.1103/s44z-rbzx},
       URL = {https://doi.org/10.1103/s44z-rbzx},
}

@article {GRS25,
    AUTHOR = {Gadioux, Maxime and Reall, Harvey S. and Santos, Jorge E.},
     TITLE = {Formation of extremal {R}eissner-{N}ordstr\"om black holes:
              insights from numerics},
   JOURNAL = {Phys. Rev. D},
  FJOURNAL = {Physical Review D},
    VOLUME = {113},
      YEAR = {2026},
    NUMBER = {8},
     PAGES = {Paper No. 084001, 20},
      ISSN = {2470-0010,2470-0029},
   MRCLASS = {83-08 (83C05 83C57)},
  MRNUMBER = {5093306},
       DOI = {10.1103/k4dn-j3s6},
       URL = {https://doi.org/10.1103/k4dn-j3s6},
}

@article {CGRS26,
    AUTHOR = {Crump, John R. V. and Gadioux, Maxime and Reall, Harvey S. and
              Santos, Jorge E.},
     TITLE = {Violation of the third law of black hole mechanics in vacuum
              gravity},
   JOURNAL = {Phys. Rev. Lett.},
  FJOURNAL = {Physical Review Letters},
    VOLUME = {136},
      YEAR = {2026},
    NUMBER = {17},
     PAGES = {Paper No. 171405, 5},
      ISSN = {0031-9007,1079-7114},
   MRCLASS = {83-08 (83C57 83E15)},
  MRNUMBER = {5073547},
       DOI = {10.1103/gbg1-pjgq},
       URL = {https://doi.org/10.1103/gbg1-pjgq},
}

@article{TW26,
  author        = {Turiaci, Gustavo J. and Wu, Chih-Hung},
  title         = {Collapse to extremality: The third law of black hole thermodynamics in quantum gravity},
  year          = {2026},
  eprint        = {2609.26875},
  archivePrefix = {arXiv},
  primaryClass  = {hep-th},
  doi           = {10.48550/arXiv.2609.26875},
  url           = {https://arxiv.org/abs/2609.26875},
}

@article{HP26a,
  author        = {Hod, Shahar and Piran, Tsvi},
  title         = {The third law of black hole thermodynamics: Quantum versus classical considerations},
  year          = {2026},
  eprint        = {2609.16127},
  archivePrefix = {arXiv},
  primaryClass  = {gr-qc},
  doi           = {10.48550/arXiv.2609.16127},
  url           = {https://arxiv.org/abs/2609.16127},
}

@article{HP26b,
  author        = {Hod, Shahar and Piran, Tsvi},
  title         = {The third law of black hole thermodynamics and the mass-to-charge ratio of scalar fields},
  year          = {2026},
  eprint        = {2609.30170},
  archivePrefix = {arXiv},
  primaryClass  = {gr-qc},
  doi           = {10.48550/arXiv.2609.30170},
  url           = {https://arxiv.org/abs/2609.30170},
}

@article{S26,
  author        = {Schneider, Berend},
  title         = {Scalar charge bounds for extremal black hole formation},
  year          = {2026},
  eprint        = {2608.23355},
  archivePrefix = {arXiv},
  primaryClass  = {gr-qc},
  doi           = {10.48550/arXiv.2608.23355},
  url           = {https://arxiv.org/abs/2608.23355},
}

@article{L26,
  author        = {Lee, Junwoo},
  title         = {Flexible numerical characteristic gluing to extremal {Reissner--Nordstr{\"o}m} black holes},
  year          = {2026},
  eprint        = {2609.22518},
  archivePrefix = {arXiv},
  primaryClass  = {gr-qc},
  doi           = {10.48550/arXiv.2609.22518},
  url           = {https://arxiv.org/abs/2609.22518},
}

@article{MRS26,
  author        = {McSharry, Aidan M. and Reall, Harvey S. and Santos, Jorge E.},
  title         = {The {BTZ} black hole, the {Third Law} and gravitational collapse},
  year          = {2026},
  eprint        = {2609.25218},
  archivePrefix = {arXiv},
  primaryClass  = {gr-qc},
  doi           = {10.48550/arXiv.2609.25218},
  url           = {https://arxiv.org/abs/2609.25218},
}

@article{G26,
  author        = {Gralla, Samuel E.},
  title         = {Can black holes evaporate past extremality?},
  journal       = {Phys. Rev. D},
  volume        = {113},
  number        = {6},
  pages         = {064012},
  year          = {2026},
  doi           = {10.1103/jkj8-9lty},
  eprint        = {2510.18839},
  archivePrefix = {arXiv},
  primaryClass  = {gr-qc},
  url           = {https://arxiv.org/abs/2510.18839},
}

@article{East26,
  author        = {East, William E.},
  title         = {Gravitational collapse in the vicinity of the extremal black hole critical point},
  journal       = {Phys. Rev. Lett.},
  volume        = {136},
  pages         = {151401},
  year          = {2026},
  doi           = {10.1103/2myd-cfwh},
  eprint        = {2511.20567},
  archivePrefix = {arXiv},
  primaryClass  = {gr-qc},
  url           = {https://doi.org/10.1103/2myd-cfwh},
}

@article{MGLG26,
  author        = {Mädler, Thomas and Gannouji, Radouane and Liebling, Steven L. and Gallo, Emanuel},
  title         = {Near-Extremal Black-Hole Formation Observed from Null Infinity},
  year          = {2026},
  eprint        = {2610.23486},
  archivePrefix = {arXiv},
  primaryClass  = {gr-qc},
  url           = {https://arxiv.org/abs/2610.23486},
}

@article{MGM26,
  author        = {Mittal, Satwik and Gundlach, Carsten and Martel, Laetitia},
  title         = {Critical and extremal gravitational collapse of a spherical charged scalar field in {$4+1$} spacetime dimensions},
  year          = {2026},
  eprint        = {2609.17207},
  archivePrefix = {arXiv},
  primaryClass  = {gr-qc},
  url           = {https://arxiv.org/abs/2609.17207},
}

@article{TdM26,
      title={Gravitational collapse to extremal black holes with $\Lambda>0$: counterexamples to the third law without charge}, 
      author={Tapia del Moral, Mónica},
      year={2026},
      eprint={2611.34542},
      archivePrefix={arXiv},
      primaryClass={gr-qc},
      url={https://arxiv.org/abs/2611.34542}, 
}

@article {Israel86,
    AUTHOR = {Israel, W.},
     TITLE = {Third law of black-hole dynamics: a formulation and proof},
   JOURNAL = {Phys. Rev. Lett.},
  FJOURNAL = {Physical Review Letters},
    VOLUME = {57},
      YEAR = {1986},
    NUMBER = {4},
     PAGES = {397--399},
      ISSN = {0031-9007},
   MRCLASS = {83C47},
  MRNUMBER = {850679},
MRREVIEWER = {Asghar\ Qadir},
       DOI = {10.1103/PhysRevLett.57.397},
       URL = {https://doi.org/10.1103/PhysRevLett.57.397},
}

@incollection {Israel92,
    AUTHOR = {Israel, Werner},
     TITLE = {Thermodynamics and internal dynamics of black holes: some
              recent developments},
 BOOKTITLE = {Black hole physics ({E}rice, 1991)},
    SERIES = {NATO Adv. Sci. Inst. Ser. C: Math. Phys. Sci.},
    VOLUME = {364},
     PAGES = {147--183},
 PUBLISHER = {Kluwer Acad. Publ., Dordrecht},
      YEAR = {1992},
      ISBN = {0-7923-1679-7},
   MRCLASS = {83C57 (83C75)},
  MRNUMBER = {1196466},
}

@article {ChoquetBruhat-Friedrich2006,
    AUTHOR = {Choquet-Bruhat, Yvonne and Friedrich, Helmut},
     TITLE = {Motion of isolated bodies},
   JOURNAL = {Classical Quantum Gravity},
  FJOURNAL = {Classical and Quantum Gravity},
    VOLUME = {23},
      YEAR = {2006},
    NUMBER = {20},
     PAGES = {5941--5949},
      ISSN = {0264-9381,1361-6382},
   MRCLASS = {83C05 (83C22)},
  MRNUMBER = {2270110},
MRREVIEWER = {Piotr\ T.\ Chru\'sciel},
       DOI = {10.1088/0264-9381/23/20/015},
       URL = {https://doi.org/10.1088/0264-9381/23/20/015},
}

@article {Ori90,
    AUTHOR = {Ori, Amos},
     TITLE = {The general solution for spherical charged dust},
   JOURNAL = {Classical Quantum Gravity},
  FJOURNAL = {Classical and Quantum Gravity},
    VOLUME = {7},
      YEAR = {1990},
    NUMBER = {6},
     PAGES = {985--998},
      ISSN = {0264-9381,1361-6382},
   MRCLASS = {83C22 (83C55)},
  MRNUMBER = {1053318},
MRREVIEWER = {Nora\ Bret\'on B\'aez},
       DOI = {10.1088/0264-9381/7/6/008},
       URL = {https://doi.org/10.1088/0264-9381/7/6/008},
}

@article {Ori91,
    AUTHOR = {Ori, Amos},
     TITLE = {Charged null fluid and the weak energy condition},
   JOURNAL = {Classical Quantum Gravity},
  FJOURNAL = {Classical and Quantum Gravity},
    VOLUME = {8},
      YEAR = {1991},
    NUMBER = {8},
     PAGES = {1559--1575},
      ISSN = {0264-9381,1361-6382},
   MRCLASS = {83C22 (83C55)},
  MRNUMBER = {1122252},
       DOI = {10.1088/0264-9381/8/8/019},
       URL = {https://doi.org/10.1088/0264-9381/8/8/019},
}

@article{Bick26,
  author        = {Bick, David},
  title         = {Timelike bounce hypersurfaces in charged null dust collapse},
  year          = {2026},
  eprint        = {2602.15786},
  archivePrefix = {arXiv},
  primaryClass  = {gr-qc},
  doi           = {10.48550/arXiv.2602.15786},
  url           = {https://arxiv.org/abs/2602.15786},
}

@article{Vickers1973,
author = {Vickers, P. A.},
journal = {Annales de l'I.H.P. Physique théorique},
number = {2},
pages = {137-145},
publisher = {Gauthier-Villars},
title = {Charged dust spheres in general relativity},
url = {http://eudml.org/doc/75770},
volume = {18},
year = {1973},
}

@article {Daf25,
    AUTHOR = {Dafermos, Mihalis},
     TITLE = {The stability problem for extremal black holes},
   JOURNAL = {Gen. Relativity Gravitation},
  FJOURNAL = {General Relativity and Gravitation},
    VOLUME = {57},
      YEAR = {2025},
    NUMBER = {3},
     PAGES = {Paper No. 60, 20},
      ISSN = {0001-7701,1572-9532},
   MRCLASS = {83C57 (83C05)},
  MRNUMBER = {4880678},
       DOI = {10.1007/s10714-025-03394-1},
       URL = {https://doi.org/10.1007/s10714-025-03394-1},
}

@article{C26,
  author        = {Czimek, Stefan},
  title         = {Characteristic gluing to extremal {Kerr} horizons and the third law of black hole thermodynamics in vacuum},
  year          = {2026},
  eprint        = {2610.35836},
  archivePrefix = {arXiv},
  primaryClass  = {math.AP},
  url           = {https://arxiv.org/abs/2610.35836},
}

@article {ACRa,
    AUTHOR = {Aretakis, Stefanos and Czimek, Stefan and Rodnianski, Igor},
     TITLE = {The characteristic gluing problem for the {E}instein equations
              and applications},
   JOURNAL = {Duke Math. J.},
  FJOURNAL = {Duke Mathematical Journal},
    VOLUME = {174},
      YEAR = {2025},
    NUMBER = {2},
     PAGES = {355--402},
      ISSN = {0012-7094,1547-7398},
   MRCLASS = {35Q76 (83C05 83C40)},
  MRNUMBER = {4871723},
MRREVIEWER = {Dimitar\ Angelov\ Kolev},
       DOI = {10.1215/00127094-2024-0030},
       URL = {https://doi.org/10.1215/00127094-2024-0030},
}

@article {ACRb,
    AUTHOR = {Aretakis, Stefanos and Czimek, Stefan and Rodnianski, Igor},
     TITLE = {The characteristic gluing problem for the {E}instein vacuum
              equations: linear and nonlinear analysis},
   JOURNAL = {Ann. Henri Poincar\'e},
  FJOURNAL = {Annales Henri Poincar\'e. A Journal of Theoretical and
              Mathematical Physics},
    VOLUME = {25},
      YEAR = {2024},
    NUMBER = {6},
     PAGES = {3081--3205},
      ISSN = {1424-0637,1424-0661},
   MRCLASS = {83C05 (35Q76 35Q83 53C80)},
  MRNUMBER = {4746085},
MRREVIEWER = {Ay\c se\ H\"umeyra\ Bilge},
       DOI = {10.1007/s00023-023-01394-y},
       URL = {https://doi.org/10.1007/s00023-023-01394-y},
}

@article {ACRc,
    AUTHOR = {Aretakis, Stefanos and Czimek, Stefan and Rodnianski, Igor},
     TITLE = {Characteristic gluing to the {K}err family and application to
              spacelike gluing},
   JOURNAL = {Comm. Math. Phys.},
  FJOURNAL = {Communications in Mathematical Physics},
    VOLUME = {403},
      YEAR = {2023},
    NUMBER = {1},
     PAGES = {275--327},
      ISSN = {0010-3616,1432-0916},
   MRCLASS = {83C05 (35Q83 53C80)},
  MRNUMBER = {4645717},
MRREVIEWER = {Ay\c se\ H\"umeyra\ Bilge},
       DOI = {10.1007/s00220-023-04800-y},
       URL = {https://doi.org/10.1007/s00220-023-04800-y},
}

@article {Chr93,
    AUTHOR = {Christodoulou, Demetrios},
     TITLE = {Bounded variation solutions of the spherically symmetric
              {E}instein-scalar field equations},
   JOURNAL = {Comm. Pure Appl. Math.},
  FJOURNAL = {Communications on Pure and Applied Mathematics},
    VOLUME = {46},
      YEAR = {1993},
    NUMBER = {8},
     PAGES = {1131--1220},
      ISSN = {0010-3640,1097-0312},
   MRCLASS = {35Q75 (58F40 83C05)},
  MRNUMBER = {1225895},
MRREVIEWER = {Philippe-A.\ Dionne},
       DOI = {10.1002/cpa.3160460803},
       URL = {https://doi.org/10.1002/cpa.3160460803},
}

@article {Kom13,
    AUTHOR = {Kommemi, Jonathan},
     TITLE = {The global structure of spherically symmetric charged scalar
              field spacetimes},
   JOURNAL = {Comm. Math. Phys.},
  FJOURNAL = {Communications in Mathematical Physics},
    VOLUME = {323},
      YEAR = {2013},
    NUMBER = {1},
     PAGES = {35--106},
      ISSN = {0010-3616,1432-0916},
   MRCLASS = {83C75 (83C10)},
  MRNUMBER = {3085662},
MRREVIEWER = {Deborah\ A.\ Konkowski},
       DOI = {10.1007/s00220-013-1759-1},
       URL = {https://doi.org/10.1007/s00220-013-1759-1},
}

@article {Chr84,
    AUTHOR = {Christodoulou, Demetrios},
     TITLE = {Violation of cosmic censorship in the gravitational collapse
              of a dust cloud},
   JOURNAL = {Comm. Math. Phys.},
  FJOURNAL = {Communications in Mathematical Physics},
    VOLUME = {93},
      YEAR = {1984},
    NUMBER = {2},
     PAGES = {171--195},
      ISSN = {0010-3616,1432-0916},
   MRCLASS = {83C75},
  MRNUMBER = {742192},
MRREVIEWER = {Petr\ H\'aj\'i\v cek},
       URL = {http://projecteuclid.org/euclid.cmp/1103941053},
}

@article {Hayward98,
    AUTHOR = {Hayward, Sean A.},
     TITLE = {Unified first law of black-hole dynamics and relativistic
              thermodynamics},
   JOURNAL = {Classical Quantum Gravity},
  FJOURNAL = {Classical and Quantum Gravity},
    VOLUME = {15},
      YEAR = {1998},
    NUMBER = {10},
     PAGES = {3147--3162},
      ISSN = {0264-9381,1361-6382},
   MRCLASS = {83C57 (83C45)},
  MRNUMBER = {1662380},
MRREVIEWER = {J\'anos\ K\'ann\'ar},
       DOI = {10.1088/0264-9381/15/10/017},
       URL = {https://doi.org/10.1088/0264-9381/15/10/017},
}

@article {DR16,
    AUTHOR = {Dafermos, Mihalis and Rendall, Alan D.},
     TITLE = {Strong cosmic censorship for surface-symmetric cosmological
              spacetimes with collisionless matter},
   JOURNAL = {Comm. Pure Appl. Math.},
  FJOURNAL = {Communications on Pure and Applied Mathematics},
    VOLUME = {69},
      YEAR = {2016},
    NUMBER = {5},
     PAGES = {815--908},
      ISSN = {0010-3640,1097-0312},
   MRCLASS = {83C75 (81T20)},
  MRNUMBER = {3481283},
MRREVIEWER = {Roberto\ Giamb\`o},
       DOI = {10.1002/cpa.21628},
       URL = {https://doi.org/10.1002/cpa.21628},
}

@article {PI89,
    AUTHOR = {Poisson, E. and Israel, W.},
     TITLE = {Inner-horizon instability and mass inflation in black holes},
   JOURNAL = {Phys. Rev. Lett.},
  FJOURNAL = {Physical Review Letters},
    VOLUME = {63},
      YEAR = {1989},
    NUMBER = {16},
     PAGES = {1663--1666},
      ISSN = {0031-9007},
   MRCLASS = {83C57},
  MRNUMBER = {1018317},
       DOI = {10.1103/PhysRevLett.63.1663},
       URL = {https://doi.org/10.1103/PhysRevLett.63.1663},
}

@article {LMRT13,
    AUTHOR = {Lucietti, James and Murata, Keiju and Reall, Harvey S. and
              Tanahashi, Norihiro},
     TITLE = {On the horizon instability of an extreme
              {R}eissner-{N}ordstr\"om black hole},
   JOURNAL = {J. High Energy Phys.},
  FJOURNAL = {Journal of High Energy Physics},
      YEAR = {2013},
    NUMBER = {3},
     PAGES = {035, front matter+43},
      ISSN = {1126-6708,1029-8479},
   MRCLASS = {83C57},
  MRNUMBER = {3046736},
       DOI = {10.1007/JHEP03(2013)035},
       URL = {https://doi.org/10.1007/JHEP03(2013)035},
}

@article{Smi26,
      title={Shell crossing and the dynamical formation of thin shells in the collapse of self-gravitating relativistic dust}, 
      author={Matt Smith},
      year={2026},
      eprint={2611.22970},
      archivePrefix={arXiv},
      primaryClass={gr-qc},
      url={https://arxiv.org/abs/2611.22970}, 
}

@article{LR26,
      title={Quantum critical collapse to an extremal black hole}, 
      author={Hugo Lange and Harvey S. Reall},
      year={2026},
      eprint={2611.33264},
      archivePrefix={arXiv},
      primaryClass={hep-th},
      url={https://arxiv.org/abs/2611.33264}, 
}

@article{Lee26,
      title={A Sharp Threshold for Extremal Characteristic Gluing}, 
      author={Junwoo Lee},
      year={2026},
      eprint={2612.41294},
      archivePrefix={arXiv},
      primaryClass={gr-qc},
      url={https://arxiv.org/abs/2612.41294}, 
}
\end{document}